\documentclass[fleqn,usenatbib]{mnras}

\usepackage{newtxtext,newtxmath}
\usepackage[T1]{fontenc}

\DeclareRobustCommand{\VAN}[3]{#2}
\let\VANthebibliography\thebibliography
\def\thebibliography{\DeclareRobustCommand{\VAN}[3]{##3}\VANthebibliography}

\usepackage{graphicx}	% Including figure files
\usepackage{amsmath}	% Advanced maths commands
\usepackage{multirow}
\usepackage{afterpage}
\usepackage{comment}

\usepackage{ulem}

\makeatletter
\newcommand{\appendixcaption}[1]{%
  \def\@captype{#1}%
  \expandafter\let\expandafter\@makecaption\csname SFB@make#1caption\endcsname
  \caption
}
\makeatother

\title[Origin of X-ray time delay in TDEs]{Dynamical outflow for the origin of X-ray time delay in tidal disruption events}

\author[Yiyang Lin et al.]{
Yiyang Lin,$^{1,2}$
Erlin Qiao,$^{1,2}$\thanks{E-mail: qiaoel@nao.cas.cn}
Jifeng Liu,$^{1,2}$
and Meng Guo$^{3,4}$
\\
$^{1}$National Astronomical Observatories, Chinese Academy of Sciences, Beijing, 100101, China\\
$^{2}$School of Astronomy and Space Sciences, University of Chinese Academy of Sciences, 19A Yuquan Road, Beijing 100049, China\\
$^{3}$Key Laboratory of Computing Power Network and Information Security, Ministry of Education, Shandong Computer Science Center (National\\ 
Supercomputing Center in Jinan), Qilu University of Technology (Shandong Academy of Sciences), Jinan, Shandong 250013, China\\
$^{4}$Jinan Institute of Supercomputing Technology, Jinan, Shandong 250103, China
}

\date{Accepted XXX. Received YYY; in original form ZZZ}

\pubyear{\the\year{}}

\begin{document}
\label{firstpage}
\pagerange{\pageref{firstpage}--\pageref{lastpage}}
\maketitle

\begin{abstract}
X-ray time delay (compared with the optical emission) is commonly observed in tidal disruption events (TDEs). 
Two main models, i.e., delayed accretion following debris circularization and the reprocessing of X-rays by an optically thick outflow have been proposed to explain the observed X-ray time delay.
In the `reprocessing' model, the delayed X-ray emission is caused by the gradual decrease of the outflow to be optically thin with decreasing mass accretion rate, leading to the X-ray emission penetrating the outflow to be observed. 
%---------------------------------------------------------------
In this paper, we try to explain the X-ray time delay in the framework of the `reprocessing' model. Specifically, we perform a radiation hydrodynamic simulation of super-Eddington accretion flow in a TDE environment by injecting mass with the form of $\dot M_{\rm inject}\propto t^{-5/3}$ at the circularization radius, and then calculate the X-ray and optical light curves with a simple new method. In the simulation, we take BH mass $M_{\rm BH}=10^{6.5}M_{\odot}$, and the corresponding initial mass injecting rate $\dot m_{\rm ini,inject}$ (defined as $\dot m_{\rm ini, inject}=\dot M_{\rm ini, inject}/\dot M_{\rm Edd}$) is derived to $23.8$ according to the standard calculations. 
%-------------------------------------------------------------
We find that the X-ray time delays range from $\sim 0$ to $\sim 100$ days for viewing angles from $0^{\circ}$ to $90^{\circ}$, which is consistent with part of the observations, while the longer delays ($>100$ days) observed in some TDEs cannot be reproduced by our current results. Finally, we argue that $\dot m_{\rm ini, inject}$ is a key parameter for controlling the properties of the accretion inflow and outflow and consequently for the X-ray time delay, which will be tested in detail in the future. 

\end{abstract}


%%%%%%%%%%%%%%%%%%%%%%%%%%%%%%%%%%%%%%%%%%%%%%%%%%

%%%%%%%%%%%%%%%%% BODY OF PAPER %%%%%%%%%%%%%%%%%%

\section{Introduction}

Tidal disruption events (TDEs) occur when a star passes sufficiently close to a supermassive black hole (SMBH) \citep{Hills1975}.
After the disruption, roughly half of the stellar debris becomes gravitationally bound and returns back to the black hole (BH). 
The fallback rate of the stellar debris is expected to be initially super-Eddington for a typical BH mass of $10^{6-7}M_{\odot}$, and decays with a form of `$t^{-5/3}$' assuming a flat orbital energy distribution among the bound debris \citep[][for review]{Rees1988,Evans&Kochanek1989,Phinney1989,Rossi2021}.
It is suggested that this debris will first be circularized by stream-stream collisions, and then be accreted onto the BH. The accretion is expected to be super-Eddington which can produce strong outflows, consequently producing corresponding observational signals \citep{Roth2016,Metzger&Stone2016,Dai2018,Qiao2025}.

Over the past decade, an increasing number of TDEs have been discovered through optical surveys such as Zwicky Transient Facility (ZTF) and All-Sky Automated Survey for SuperNovae (ASAS-SN). Many of these TDEs have also been detected in the following X-ray observations \citep[for review]{Velzen2020,Hammerstein2023,Guolo2024,Guo2025,Gezari2021}. 
A significant observational feature of these multiwavelength observations is that, in most TDEs with both optical and X-ray detections, the X-ray emission appears to be delayed relative to the optical emission by tens to hundreds of days \citep{Jonker2020,Lu2022,Guolo2024,Guo2025}. 
The study of the origin of this X-ray delay is one of the key questions in understanding the evolution of the dynamics and radiation of the debris in TDEs.

Two main theoretical scenarios have been proposed to explain the delayed X-ray emission in TDEs, i.e. the delayed accretion scenario and the reprocessing scenario.
In the delayed accretion scenario, the stellar debris requires a period of time to circularize and form an accretion disk. 
In the circularization processes, the orbital energy is dissipated primarily through stream–stream collisions at large radii, producing optical/UV emission.
Then, a compact inner disk is formed, producing the observed soft X-ray emissions.
In this picture, the X-ray delay time reflects the circularization timescale of the fallback debris \citep{Piran2015,Shiokawa2015,Jiang2016,Steinberg2024,Huang2025}.
Alternatively, in the reprocessing scenario, X-rays are produced near the BH and are reprocessed into the optical/UV band by an optically thick outflow or envelope \citep{Ulmer1999,Metzger&Stone2016,Dai2018,Qiao2025,Parkinson2025}.
In this picture, the X-ray time delay is determined by the evolution of the outflow or envelope from optically thick to optically thin \citep{Metzger&Stone2016,Wevers2019,Velzen2021,Lu2022}.
The geometry, density and radiation of the outflow of super-Eddington accretion is viewing angle dependent \citep{Dai2018}, and will change with different mass accretion rates \citep{Thomsen2022}.

In this paper, we focus on the reprocessing model for the X-ray time delay in TDEs.
To precisely study the X-ray time delay in TDEs, we need to trace the continuous evolution of the geometry, density, and radiation temperature of the outflow.
Specifically, we perform a two-dimensional radiation hydrodynamics simulation of super-Eddington accretion flows in TDEs by continuously injecting gas at the circularization radius with a mass injection rate following the canonical `$t^{-5/3}$' fallback law.
This allows us to directly trace the response of the inflow and outflow to the continuously declining mass injection.
We calculate the emergent spectra with a simplified method and obtain the optical and X-ray light curves of the simulation data with a high time resolution of $\Delta t \sim 1$ day for different viewing angles. We find that the X-ray time delay from the simulation results can partly match the X-ray delay time range observed in TDEs.
This paper is organized as follows. In Section \ref{sec:2}, we describe the simulation setup. In Section \ref{sec:3}, we present our results, containing both the features of the dynamical evolution of the accretion flow, the emergent spectra, as well as the corresponding optical and X-ray light curves. We then compare the X-ray delay time from our simulations with the observations. In Section \ref{sec:4}, we summarize our results and give some discussions.

\section{Simulation Setup} \label{sec:2}

We performed a two-dimensional axisymmetric viscous radiation hydrodynamic (RHD) simulation of the accretion flow in a TDE environment using the Athena++ code \citep{Stone2020,Athena21}. In the simulation, we adopt spherical coordinates ($r$, $\theta$, $\phi$). The equations of hydrodynamics coupled with the time-dependent radiative transfer equations we solved can refer to equation (1) and (2) (combining equations (3) , (4) and (5)) in \citet{Qiao2025}. 
We start the simulation by injecting a continuous mass rate at the circularization radius.
The mass injection rate is assumed to be $\dot M_{\rm inject}=\dot M_{\rm fb}(t) =\frac{1}{3}\frac{M_*}{t_{\rm fb}}{(1+\frac{t}{t_{\rm fb}})}^{-5/3}$, where $\dot M_{\rm fb}(t)$ is the fallback rate, $t_{\rm fb} \approx 73.4{\rm days} {(\frac{M_{\rm BH}}{{10^{6.5}}{M_{\odot}}})^\frac{1}{2}} {(\frac{M_{*}}{{M_{\odot}}})^{-1}} {(\frac{R_{*}}{{R_{\odot}}})^\frac{3}{2}}$ is the fallback timescale, $M_{*}$ and $R_{*}$ are the mass and the radius of the disrupted star. The circularization radius $R_{\rm c}$ is derived to be $2R_{\rm t}$ according to angular momentum conservation.
%------------------------
In this paper, we fix the BH mass $M_{\rm BH}=10^{6.5}M_{\odot}$.
The disrupted star is presumed to be a solar-like main sequence star with mass $M_*=M_{\odot}$ and stellar radius $R_*=R_{\odot}$. 
%{\red We set the metallicity $Z=Z_{\odot}$ where $Z_{\odot}$ is the solar metallicity, and adopt an equation of state for an ideal gas with adiabatic index $\gamma=5/3$.}
We assume that the star moves on a parabolic orbit around the central BH with pericenter $R_{\rm p}$ equaling the disruption radius $R_{\rm t}$.
%----------
In this case, the fallback timescale $t_{\rm fb}$ is calculated to be 
$73.4$ day, and the circularization radius is calculated to be $R_{\rm c}=22R_{\rm S}$ (with $R_{\rm S} \equiv 2GM_{\rm BH}/c^2$ being the Schwarzschild radius).
The initial mass injecting rate $\frac{1}{3}\frac{M_*}{t_{\rm fb}}$ is calculated to be $\sim 23.8\dot M_{\rm Edd}$, where $\dot M_{\rm Edd}$ is the Eddington accretion rate, defined as $\dot M_{\rm Edd} = 1.39\times10^{18} M_{\rm BH}/M_{\rm \odot} \rm \ g s^{-1}$. In this paper, we only take into account the $r\phi$ component of the stress tensor, and fix the viscosity parameter $\alpha=0.1$ as in \citet{Qiao2025}.
%{\red since our focus is on the long-term accretion evolution after circularization rather than the complex debris circularization process itself}.
The injection debris is assumed to be Keplerian and have an internal energy of 1\% of the local gravitational energy following the prescription adopted by \citet{Bu2022} and \citet{Qiao2025}.
%and therefore the initial gas temperature of the injection debris is $\sim 10^9$ K}.

In the simulation, we inject gas uniformly in the region $20R_{\rm S} \leqslant r \leqslant 24R_{\rm S}$ and $\frac{9}{20}\pi \leqslant \theta \leqslant \frac{11}{20}\pi$.
%{\red and the characteristic density of the injected material at the first output is $\sim 10^{-10} \rm \ g cm^{-3}$}. 
Our simulation has a computational domain with $2R_{\rm S} \leqslant r \leqslant 10^5 R_{\rm S}$ in the radial direction and $0 \leqslant \theta \leqslant \pi$ in the $\theta$ direction with resolution $N_r \times N_{\theta} = 768 \times 256$. 
Specifically, in the region $2R_{\rm S} \leqslant r \leqslant 3R_{\rm S}$, we set 16 uniformly spaced cells. We set 240 logarithmically spaced cells in the region $3R_{\rm S} \leqslant r \leqslant 50R_{\rm S}$. In the region $50R_{\rm S} \leqslant r \leqslant 200R_{\rm S}$, we set 128 logarithmically spaced cells, and in the region $200R_{\rm S} \leqslant r \leqslant 93405R_{\rm S}$, we set 380 logarithmically spaced cells. Finally, in the region $93405R_{\rm S} \leqslant r \leqslant 10^5 R_{\rm S}$, we set 4 uniformly spaced cells. In the $\theta$ direction, we set 256 non-uniformly spaced cells. The size of the cells is set to be smaller close to the mid-plane and the distribution of the cells is symmetric to the mid-plane.
Our grid setup follows that adopted by \citet{Bu2022} and \citet{Qiao2025}.
%{\red The computational domain is initially filled with a low-density background gas. Its density is set to be $2.95 \times 10^{-18}$ $\rm g cm^{-3}$ within $500R_{\rm S}$ and decreases as $2.95 \times 10^{-18} \ (500R_{\rm S}/r)^2 \rm \ g cm^{-3}$ at larger radii.}
At the inner and outer radial boundaries, we adopt outflow boundary conditions, while at $\theta =0$ and at $\theta = \pi$ we adopt reflecting boundary conditions. The pseudo-Newtonian potential is used to mimic the effects of general relativity around a Schwarzschild BH, i.e.,

\begin{equation}
\centering
\phi=-\frac{GM_{\rm BH}}{r-R_{\rm S}},
\label{eq:1}
\end{equation}

\noindent where $G$ is the gravitational constant and $r$ is the distance to the central BH. 

\section{Results} \label{sec:3}
\subsection{The evolution of $\dot M_{\rm in}$ and configuration of the accretion flow} \label{subsec:3.1}

The mass inflow rate is believed to be one of the most important quantities to determine the structure of the accretion flow in BH accretion systems.
We define the mass inflow rate $\dot M_{\rm in}$ as follows,

\begin{equation}
\dot M_{\rm in}(r)=2\pi {r}^2 \int_{0}^{\pi} \rho \ {\rm min}(v_{\rm r},0) \ {\rm sin}\theta \ d\theta.
\label{eq:2}
\end{equation}

\begin{figure}
    \centering
    \includegraphics[width=0.45\textwidth]{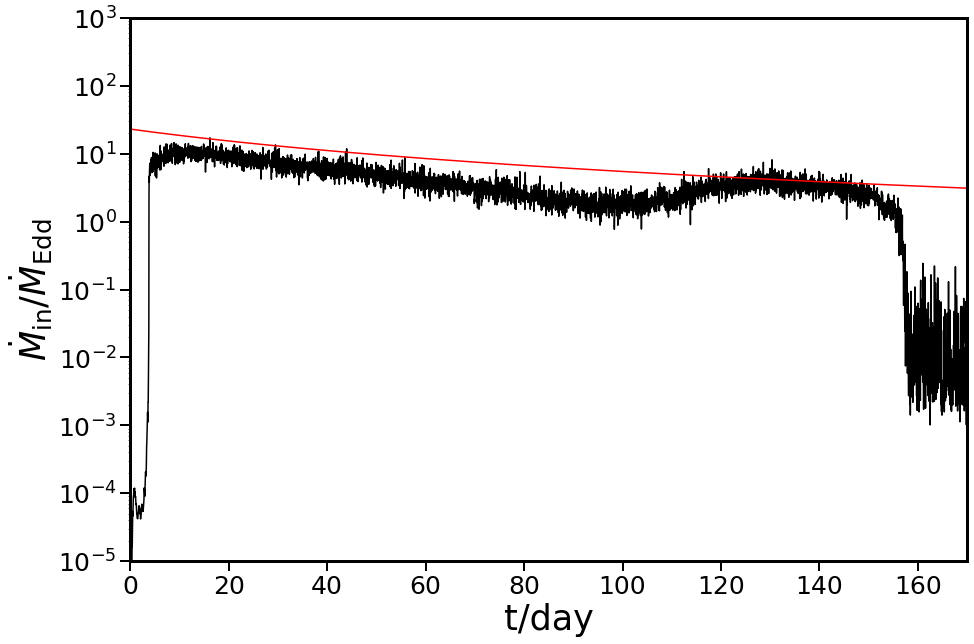}
    \caption{$\dot M_{\rm in}/\dot M_{\rm Edd}$ as a function of $t$ until $\sim 170$ day at $r=2R_{\rm S}$. The red solid line indicates the mass injection rate at the circularization radius $R_{\rm c}$, which has a form of $\dot M_{\rm inject}(t) = 23.8\dot M_{\rm Edd}(1+t/73.4\rm day)^{-5/3}$ as used in the simulation.}
    \label{fig:1}
\end{figure}

\noindent In Fig. \ref{fig:1}, we show the scaled mass inflow rate $\dot M_{\rm in}/\dot M_{\rm Edd}$ as a function of time $t$ until $t=170$ day at the inner boundary $r=2R_{\rm S}$. 
It can be seen that there is a rapid increase in the first $\sim3$ days during which the injected gas evolves from the mass injection radius $R_{\rm c}$ to the central BH. Then, $\dot{M}_{\rm in}$ remains super-Eddington for about 154 days. During this phase, $\dot{M}_{\rm in}$ decreases gradually until $t\sim100$ day, then increases
around $t\sim100$–$130$ day, and slightly decreases again until $t\sim157$ day. 
The increase in $\dot{M}_{\rm in}$ around $t\sim100$–$130$ days is caused by the accumulation of outflow material in the outer region to supply the accretion additionally, which subsequently contributes to the mass inflow.
At $t\sim157$ day, $\dot{M}_{\rm in}$ drops significantly, and the accretion flow drops into the thin disk phase due to the radiation pressure instability as predicted by early theoretical analyses and one-dimensional calculations of the time-dependent accretion disc for the mass accretion rate around $\dot M_{\rm Edd}$ \citep{Nayakshin2000,Janiuk2002,Shen2014,Lu2022,Piro2025,Guo2026}.
The red line in Fig. \ref{fig:1} represents the mass injection rate $\dot M_{\rm inject}$ at the mass injection radius $R_{\rm c}$.

\begin{figure*}
    \centering
    \includegraphics[width=0.32\textwidth]{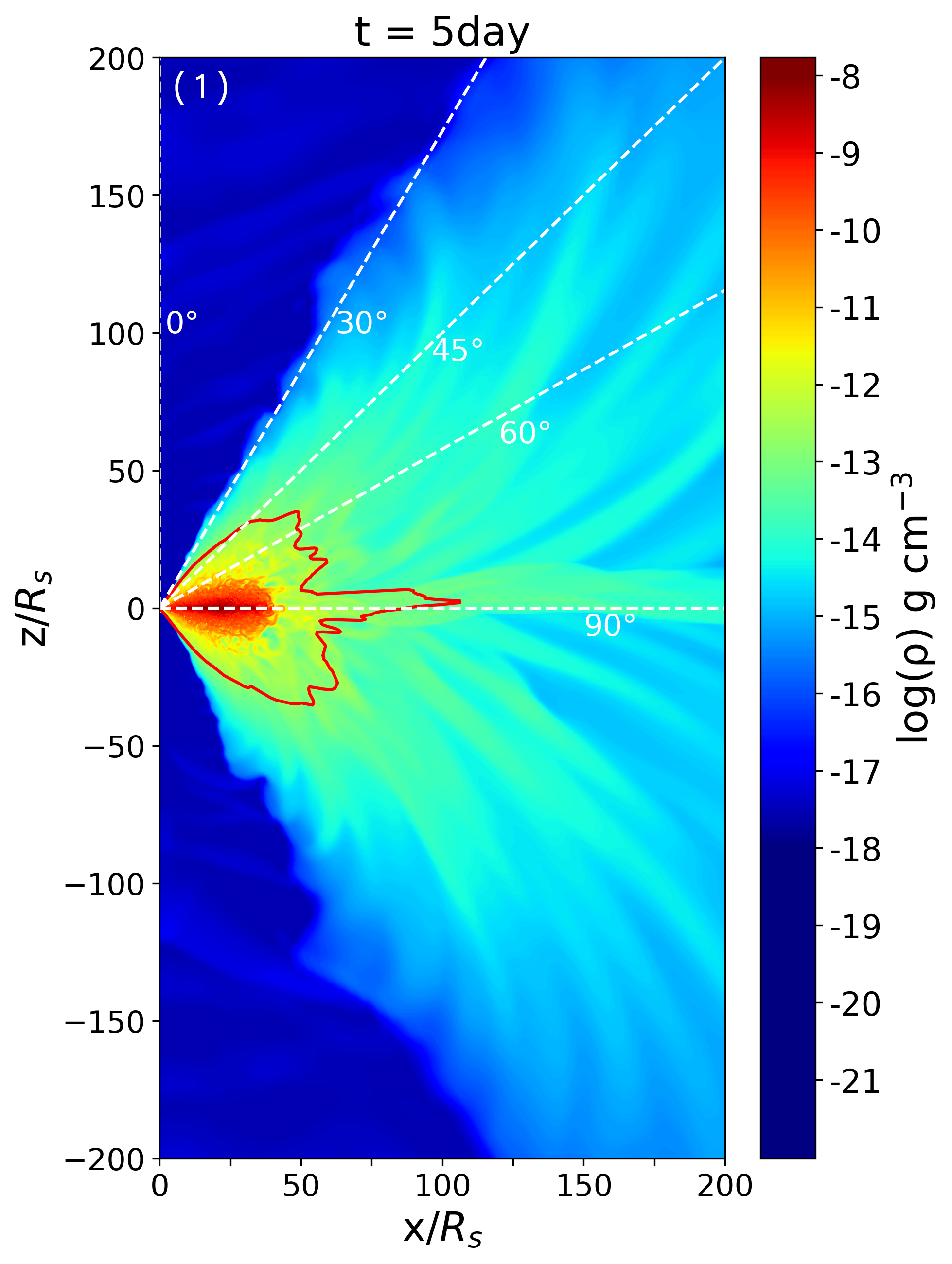}
    \hspace{0.001\textwidth}
    \includegraphics[width=0.32\textwidth]{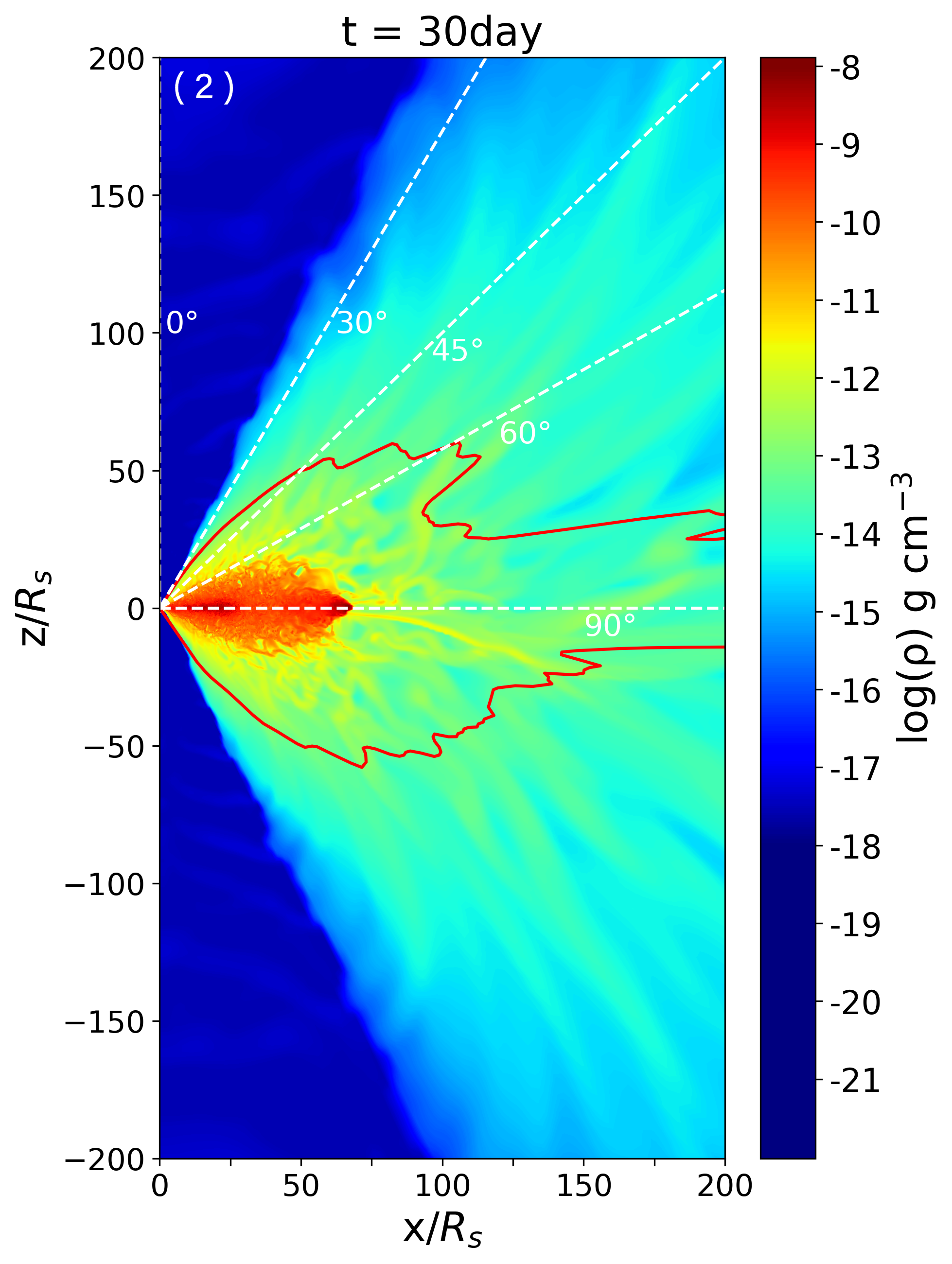}
    \hspace{0.001\textwidth}
    \includegraphics[width=0.32\textwidth]{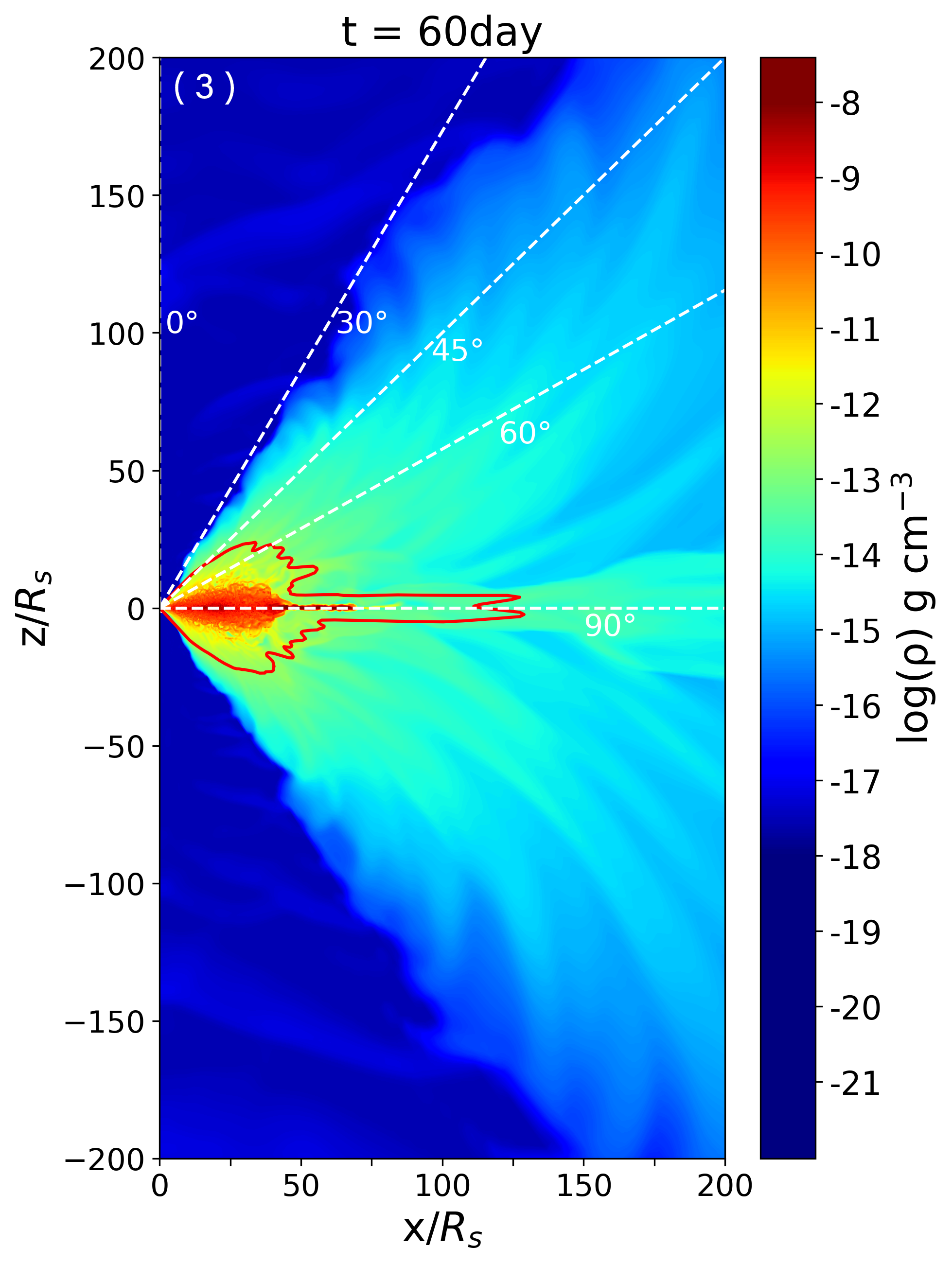}
    \hfill
    \includegraphics[width=0.32\textwidth]{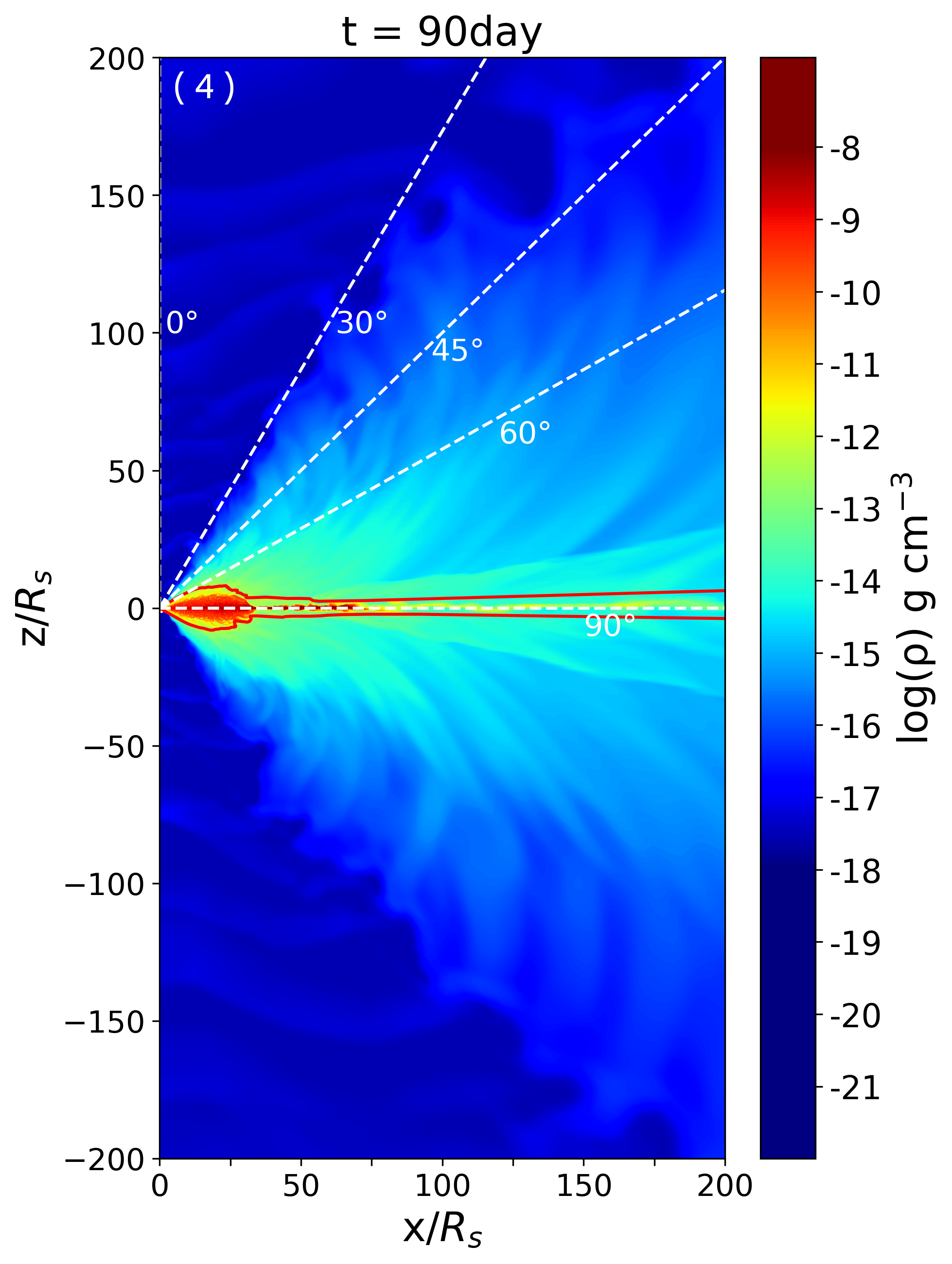}
    \hspace{0.001\textwidth}
    \includegraphics[width=0.32\textwidth]{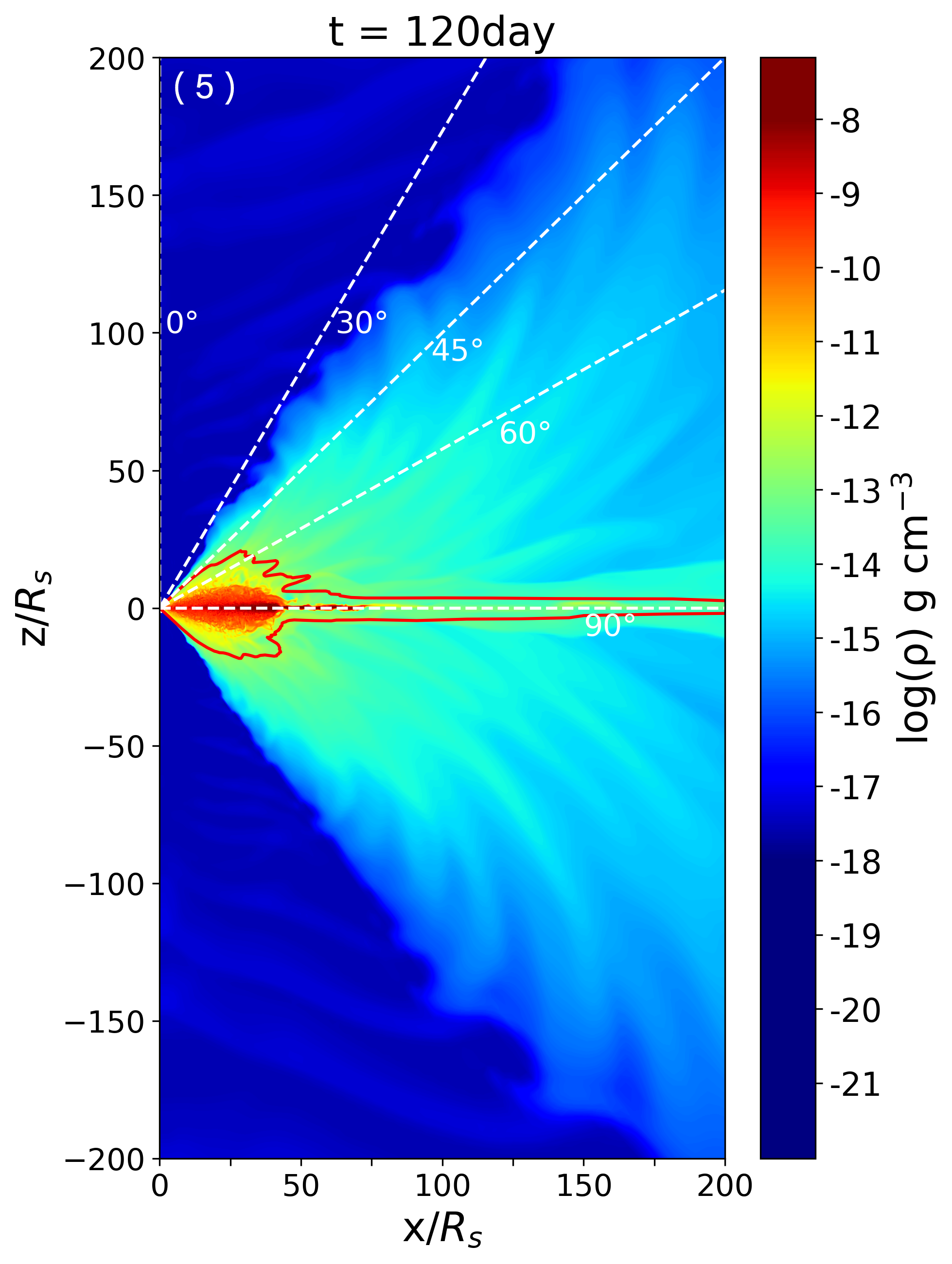}
    \hspace{0.001\textwidth}
    \includegraphics[width=0.32\textwidth]{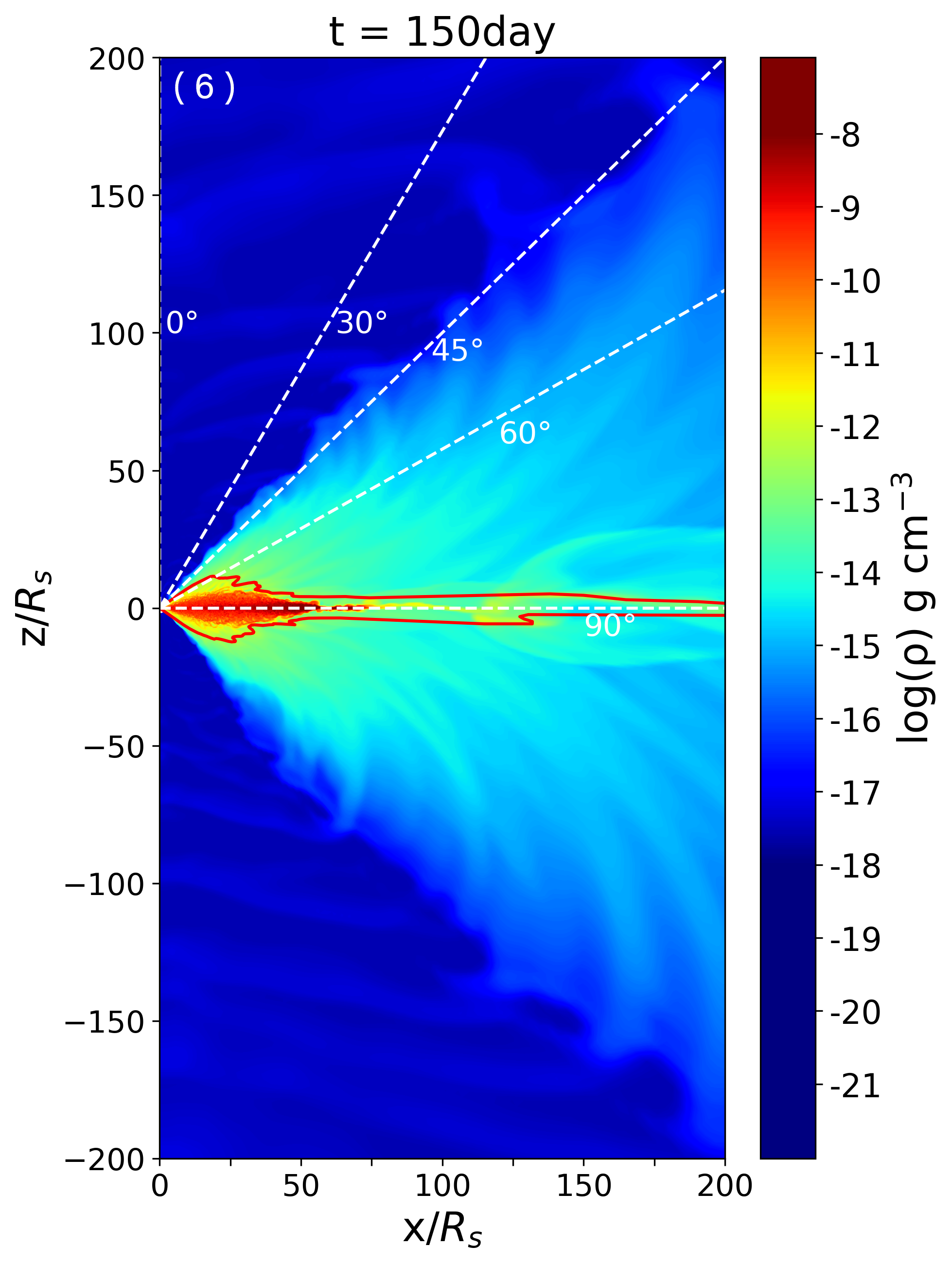}
    \caption{Snapshots of gas density (in $r-\theta$ plane) at $t=5,30,60,90,120,150$ day since the injection of matter at the circularization radius. The red thick line indicates the photosphere of electron scattering in radial direction. The white dashed line indicates different viewing angles at $\theta=0^{\circ},30^{\circ},45^{\circ},60^{\circ},90^{\circ}$.}
    \label{fig:2}
\end{figure*}

In Fig. \ref{fig:2}, we show snapshots of the gas density at $t=5, 30, 60, 90, 120$ and $150$ day since the injection of matter at the circularization radius $R_{\rm c}$, respectively. In each snapshot, the red thick lines indicate the photosphere of electron scattering calculated in the radial direction. The radius of the photosphere $R_{\rm ph}$ for each $\theta$ is calculated by setting the electron scattering optical depth $\tau_{{\rm es},r} = -\int_{\infty}^{R_{\rm ph}}0.34\rho {\rm d}r=1$, where $\rho$ is the gas density.
As we can see, at $t=5$ day, the photosphere is relatively small, which corresponds to the time when the injected gas just reaches the central BH. At $t=30$ day, the photosphere becomes larger since the stable super-Eddington accretion begins. This can be understood as that a higher mass inflow rate will produce a stronger outflow. At $t=60$ and $90$ day, the photosphere continuously shrinks, and slightly expands at $t=120$ day, then shrinks again at $t=150$ day. The evolution of the photosphere is nearly consistent with the evolution of the mass inflow rate in the simulation.

In each snapshot, the white dashed lines indicate different viewing angles of $\theta=0^{\circ},30^{\circ},45^{\circ},60^{\circ}$ and $90^{\circ}$, respectively. As we can see, with the evolution of time, the properties of the accretion flow as seen by an observer at a fixed viewing angle will change with time. For example, for an observer at viewing angle $\theta=60^{\circ}$, the inner X-ray emitting region is obscured by the optically thick outflow at $t=5,30$ and $60$ day. At $t=90$ day, the mass inflow rate decreases and the photosphere shrinks, the observer can directly see the inner X-ray emitting region.
When the mass inflow rate slightly increases at $t=120$ day, the inner X-ray emitting region is obscured again by the optically thick outflow for the observer. At $t=150$ day, the mass inflow rate decreases and the photosphere shrinks again, making the observer able to see the inner X-ray emitting region again.
However, we notice that the photosphere plotted in Fig. \ref{fig:2} cannot represent the true photosphere observed by an observer at a fixed viewing angle. It only provides an indication of the strength of the outflow. We calculate the photosphere as seen from different viewing angles in Section \ref{subsubsec:3.2.1}.

\subsection{Multi-band light curves and X-ray delay} \label{subsec:3.2}

\subsubsection{Photosphere and emergent spectrum as seen from different viewing angles} \label{subsubsec:3.2.1}

We consider viewing angles of $\theta = 0^{\circ},30^{\circ},45^{\circ},60^{\circ}$ and $90^{\circ}$ for the photosphere. To determine the location of the photosphere for a fixed $\theta$, we take a series of parallel lines of sight and search for the location $l_{\rm ph}$ to make the integral $\tau_{{\rm es},l} = -\int_{\infty}^{l_{\rm ph}}0.34\rho {\rm d}l$ to be unity, where $\rho$ is the gas density and ${\rm d}l$ is the path element along the corresponding line of sight. The photosphere is defined by the location where $\tau_{{\rm es},l}=1$, so $l_{\rm ph}$ is the photosphere as seen from different viewing angles.

\begin{figure*}
    \centering
    \includegraphics[width=0.45\textwidth]{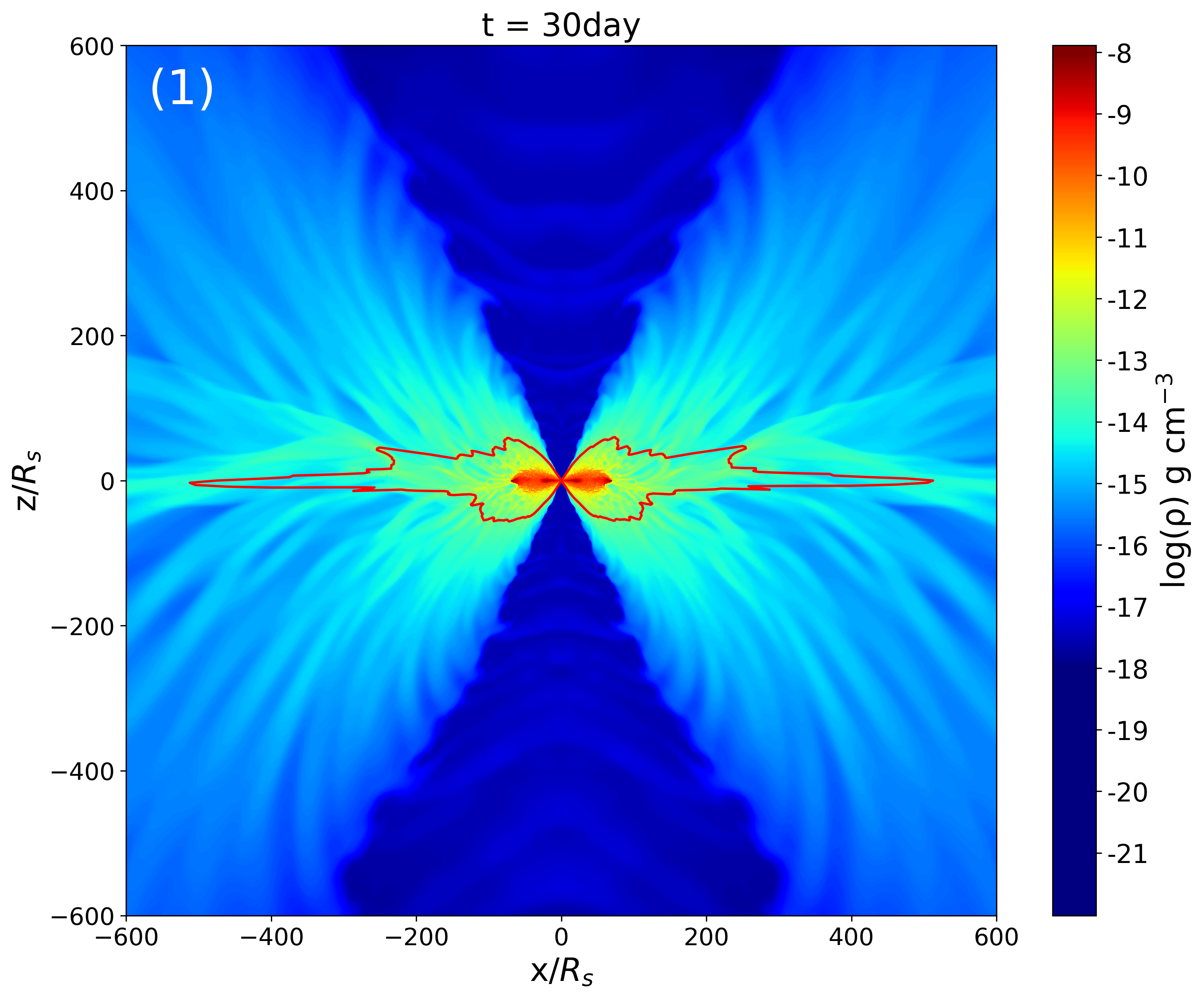}
    \hspace{0.001\textwidth}
    \includegraphics[width=0.45\textwidth]{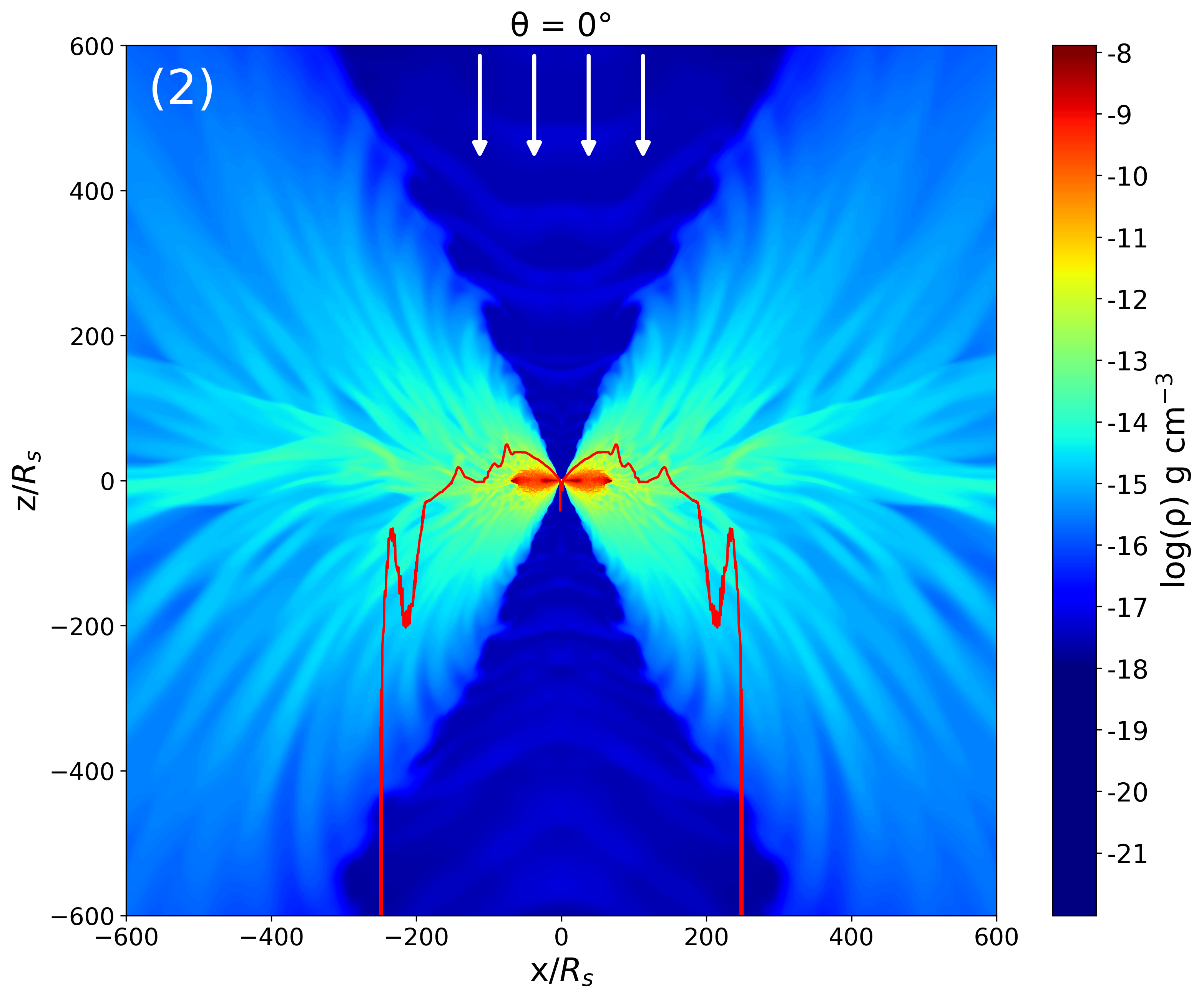}
    \hfill
    \includegraphics[width=0.45\textwidth]{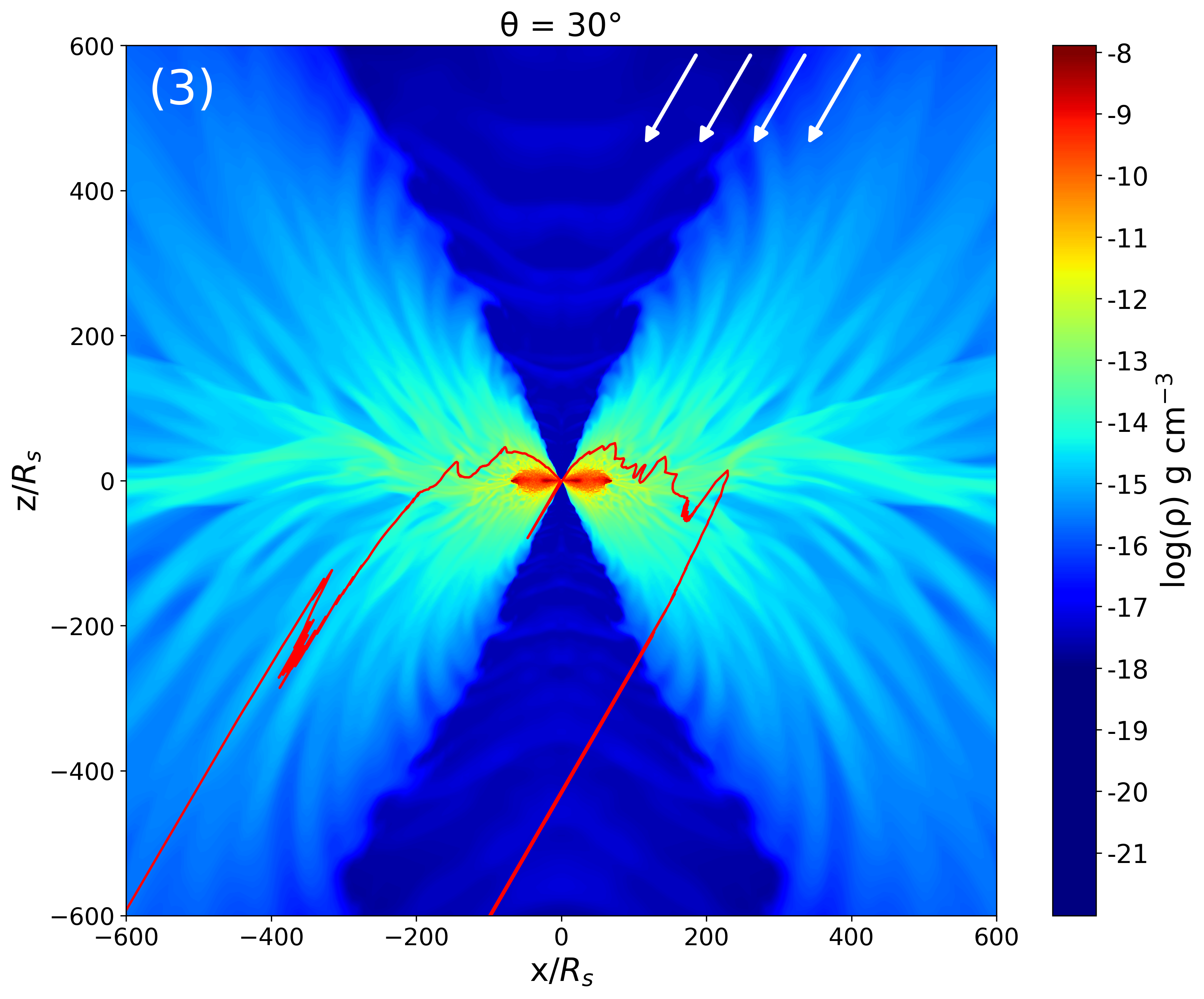}
    \hspace{0.001\textwidth}
    \includegraphics[width=0.45\textwidth]{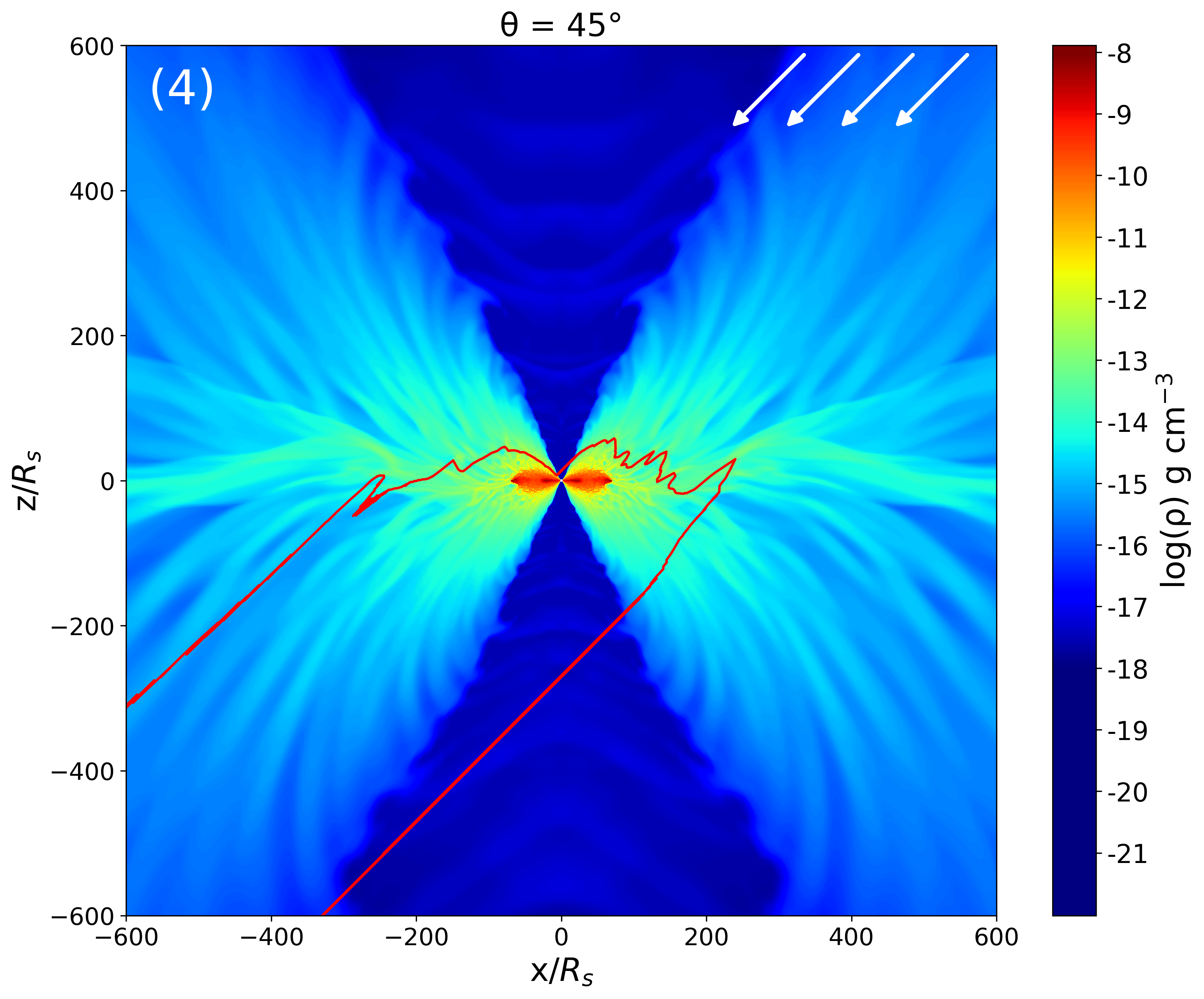}
    \hfill
    \includegraphics[width=0.45\textwidth]{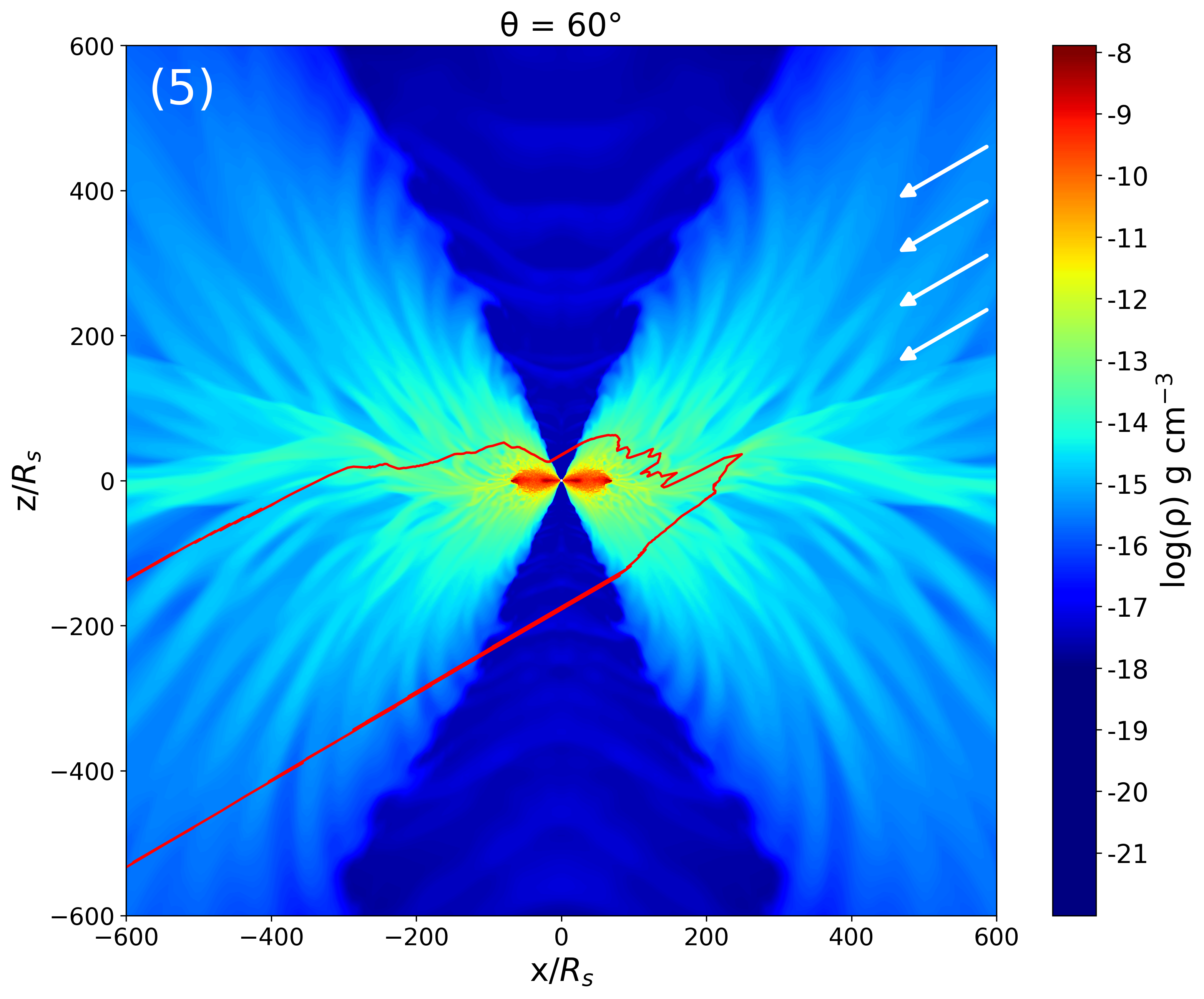}
    \hspace{0.001\textwidth}
    \includegraphics[width=0.45\textwidth]{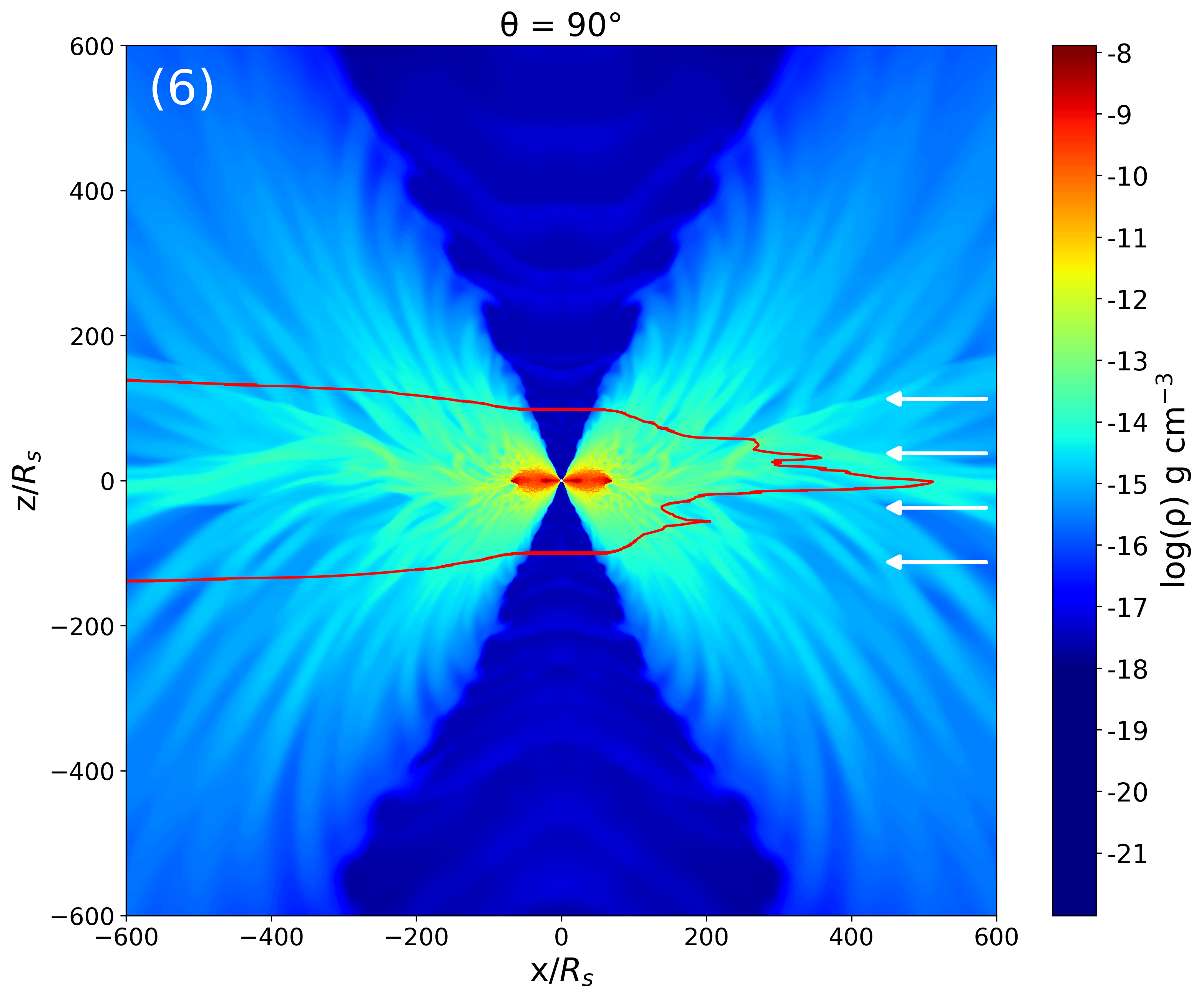}
    \caption{Snapshots of gas density (in $r-\theta$ plane) at $t=30$ day since the injection of matter at the circularization radius. The red thick line indicates the photosphere of electron scattering. Panel (1): photosphere calculated in radial direction as in the panel (2) of Fig. \ref {fig:2}; Panel (2): photosphere as seen from viewing angle $\theta=0^{\circ}$; Panel (3): photosphere as seen from viewing angle $\theta=30^{\circ}$; Panel (4): photosphere as seen from viewing angle $\theta=45^{\circ}$; Panel (5): photosphere as seen from viewing angle $\theta=60^{\circ}$; Panel (6): photosphere as seen from viewing angle $\theta=90^{\circ}$;}
    \label{fig:3}
\end{figure*}

In Fig. \ref{fig:3}, we plot the snapshot of gas density at $t=30$ day since the injection of matter at the circularization radius for an example. In each panel, the photosphere is added, and one can see the red thick lines for clarity. Specifically, in panel (1), we plot the photosphere calculated in radial direction as in the panel (2) of Fig. \ref{fig:2}, while in panel (2), (3), (4), (5) and (6), we plot the photosphere as seen from viewing angles of $\theta = 0^{\circ},30^{\circ},45^{\circ},60^{\circ}$ and $90^{\circ}$, respectively. We plot the line of sight with white arrows in panel (2), (3), (4), (5) and (6) for clarity.
It can be seen that the photosphere as seen from different angles are different from the photosphere calculated in radial direction in panel (1). In general, the photosphere calculated in radial direction can intrinsically reflect the spatial density distribution of the outflow, while the photosphere as seen from different viewing angles can better reflect what the observers see. Thus, the latter is more easily to compare with observations.

\begin{figure*}
    \centering
    \includegraphics[width=0.45\textwidth]{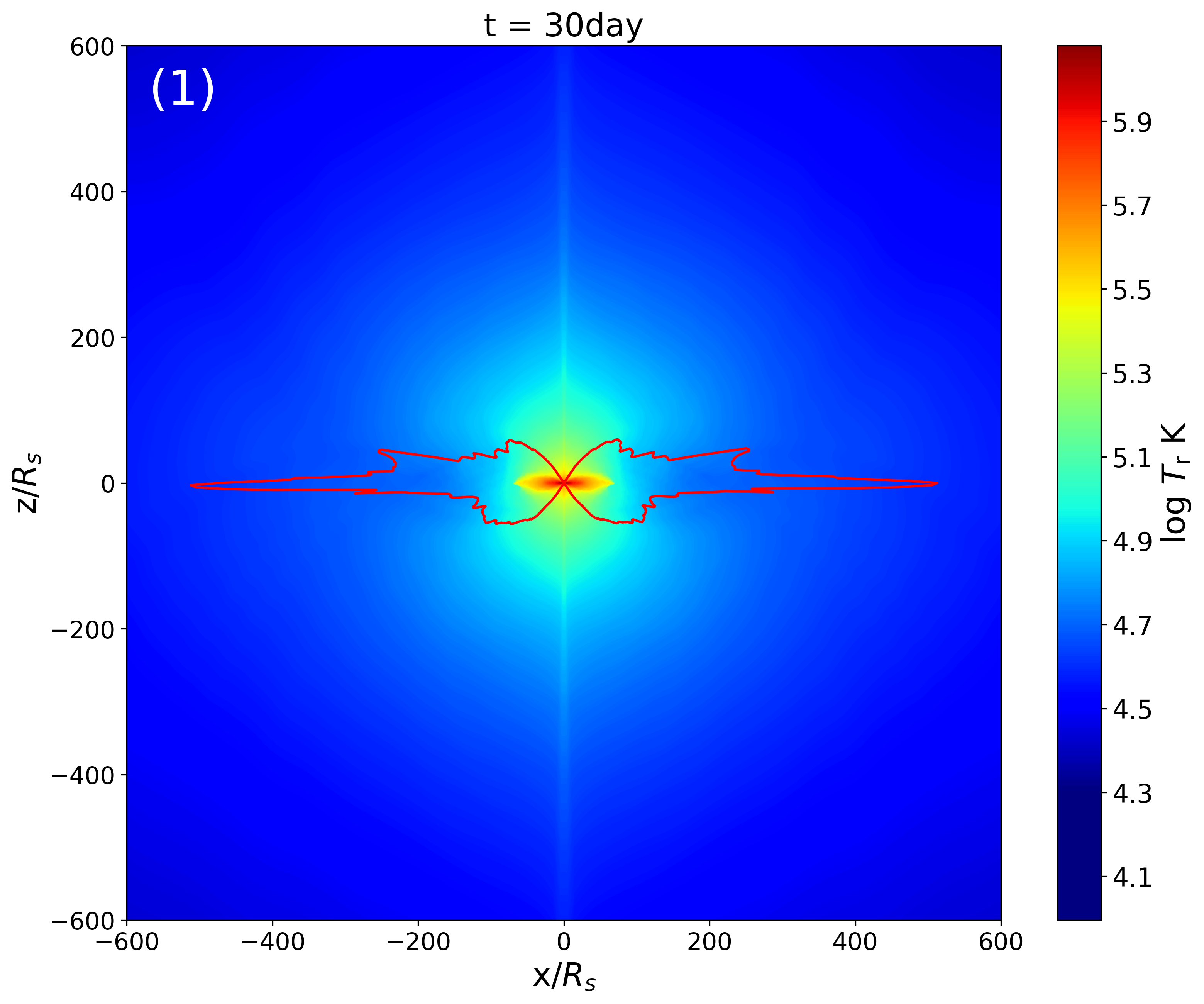}
    \hspace{0.001\textwidth}
    \includegraphics[width=0.45\textwidth]{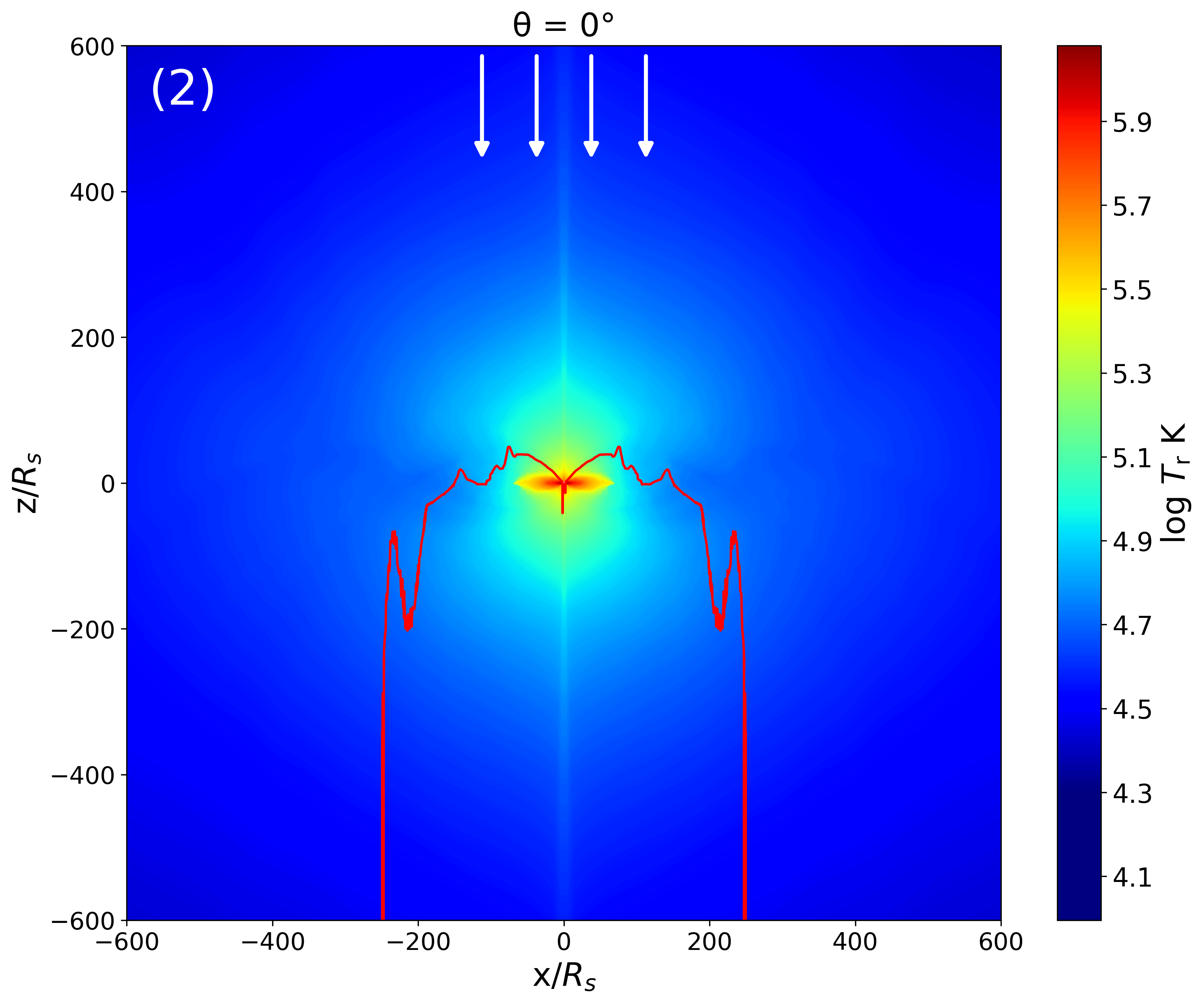}
    \hfill
    \includegraphics[width=0.45\textwidth]{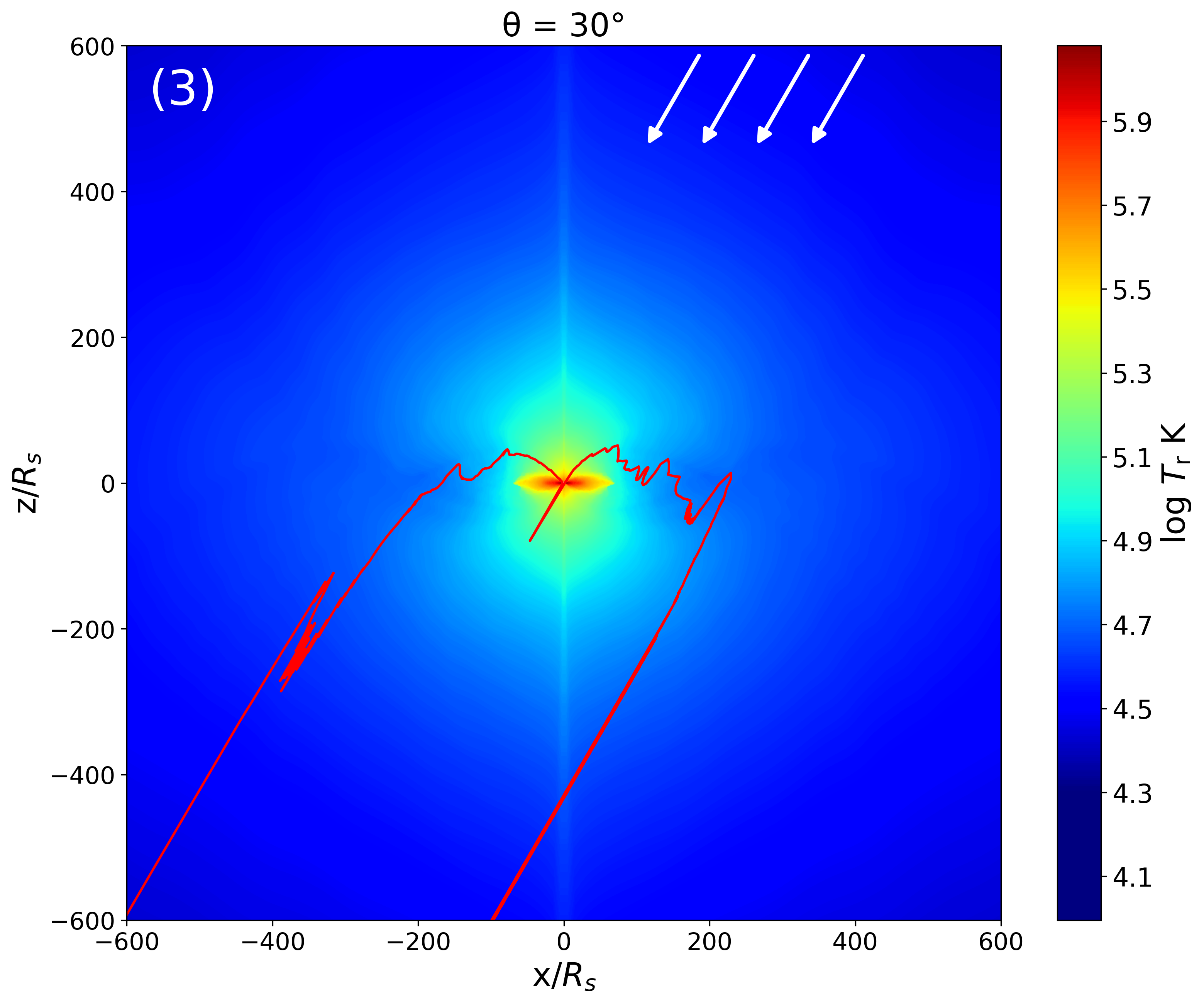}
    \hspace{0.001\textwidth}
    \includegraphics[width=0.45\textwidth]{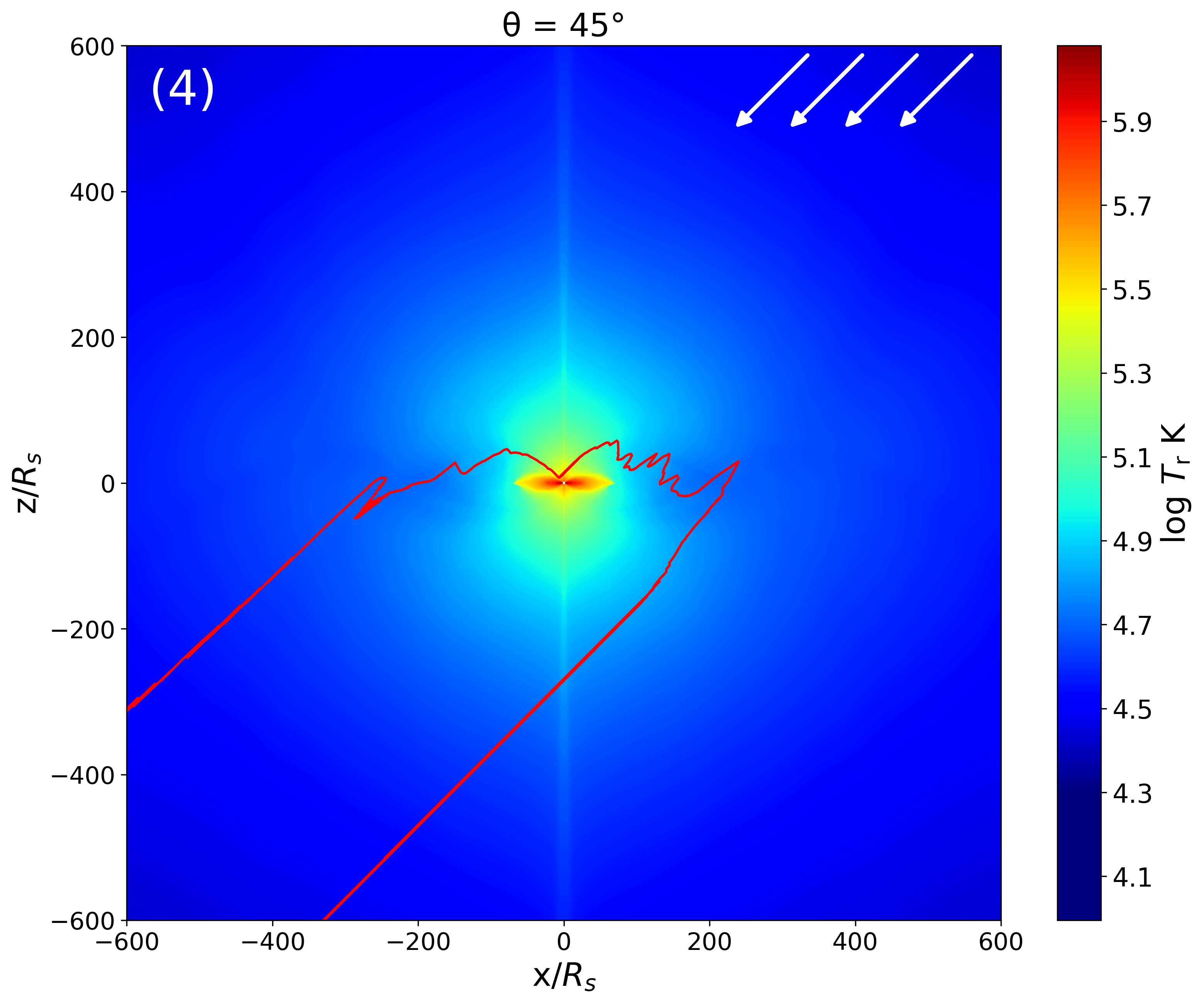}
    \hfill
    \includegraphics[width=0.45\textwidth]{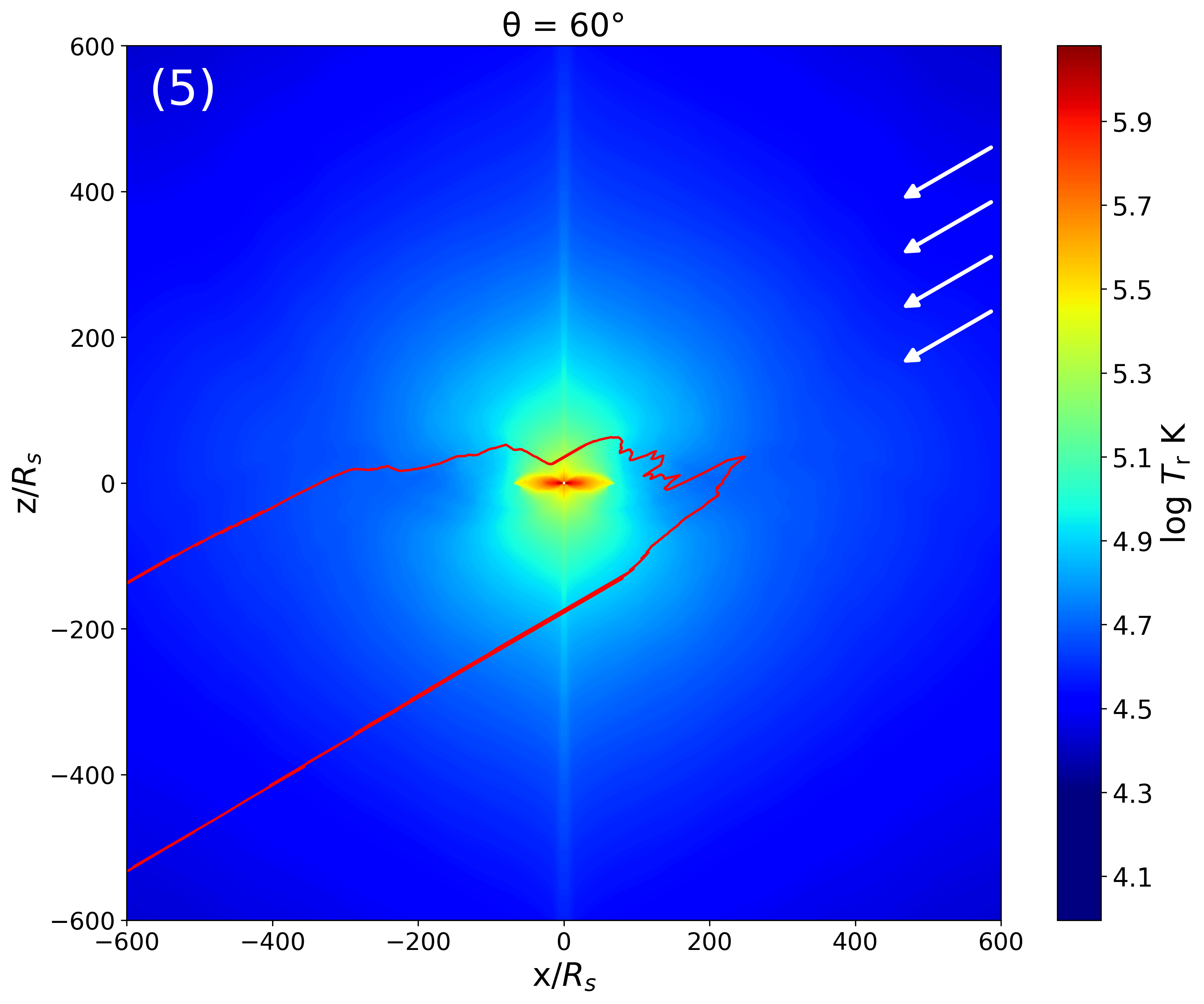}
    \hspace{0.001\textwidth}
    \includegraphics[width=0.45\textwidth]{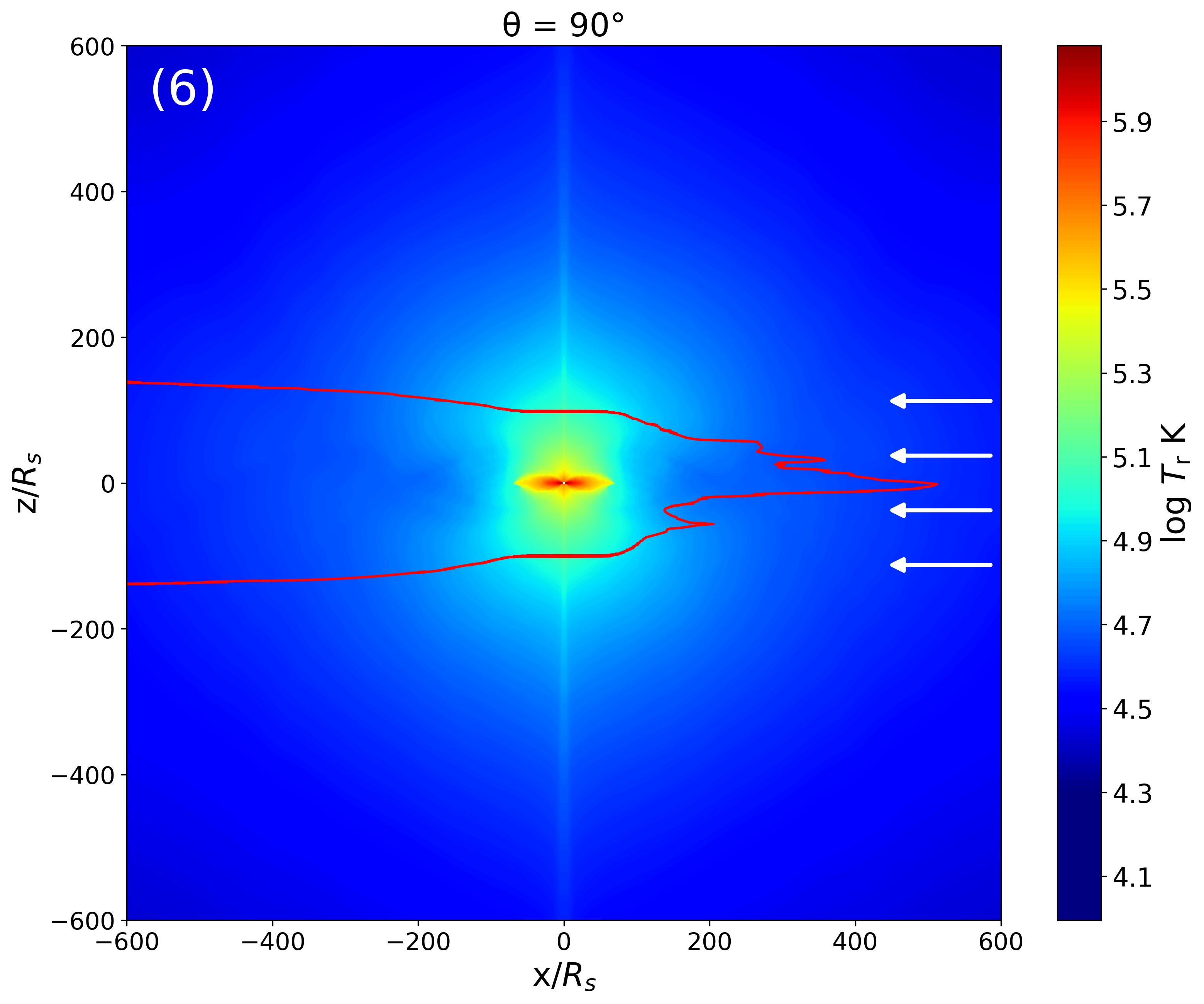}
    \caption{Snapshots of radiation temperature (in $r-\theta$ plane) at $t=30$ day since the injection of matter at the circularization radius. The red thick line indicates the photosphere of electron scattering. Panel (1): photosphere calculated in radial direction as in the panel (2) of Fig. \ref {fig:2}; Panel (2): photosphere as seen from viewing angle $\theta=0^{\circ}$; Panel (3): photosphere as seen from viewing angle $\theta=30^{\circ}$; Panel (4): photosphere as seen from viewing angle $\theta=45^{\circ}$; Panel (5): photosphere as seen from viewing angle $\theta=60^{\circ}$; Panel (6): photosphere as seen from viewing angle $\theta=90^{\circ}$;}
    \label{fig:4}
\end{figure*}

In Fig. \ref{fig:4}, we plot the snapshot of radiation temperature at $t=30$ day since the injection of matter at the circularization radius for an example. In each panel, the photosphere is added, one can see the red thick lines for clarity. The photosphere is as same as that in Fig. \ref{fig:3}. It can be seen that the distribution of the radiation temperature on the photosphere is strongly related to the viewing angles.
In general, for smaller viewing angles, e.g., $\theta=0^{\circ}$ and $30^{\circ}$, the radiation temperature on the photosphere ranges from $\sim 10^{6}$ K to $\sim 10^{4}$ K, with the radiation temperature of $\sim 10^{6}$ K from the inner hot region and the radiation temperature of $\sim 10^{4}$ K from the outer cool region. For these cases, we can simultaneously see the X-ray and optical emission. 
With the increase of $\theta$, the distribution of the radiation temperature on the photosphere changes. Especially, the radiation temperature from the inner hotter region decreases, resulting in the corresponding decreases of the X-ray emission for $\theta=45^{\circ}$ and $60^{\circ}$.
With the increase of $\theta$ to $90^{\circ}$, it can be seen that the range of the radiation temperature on the photosphere is from $\sim 10^{5.2}$ K to $\sim 10^{4}$ K. However, the surface area of the photosphere as seen from $\theta=90^{\circ}$ is dominated by radiation with temperature of $\sim 10^{4}$ K. In this case, we nearly cannot see the X-rays.

\begin{figure}
    \centering
    \includegraphics[width=0.45\textwidth]{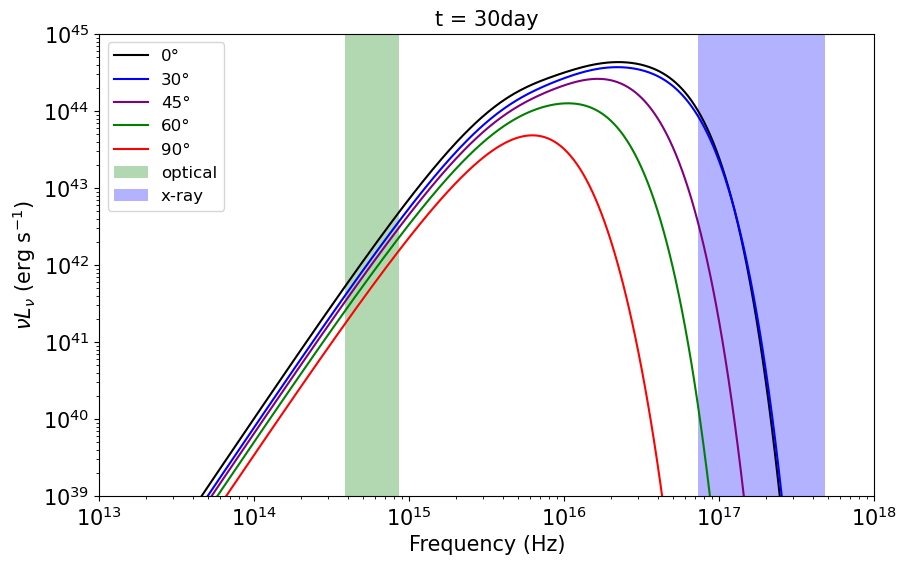}
    \caption{Emergent spectra as seen from different viewing angles of $\theta=0^{\circ},30^{\circ},45^{\circ},60^{\circ}$ and $90^{\circ}$, at $t=30$ day since the injection of matter at the circularization radius. The purple shaded region indicates X-ray band of $0.3-2\,{\rm keV}$ and the green shaded region indicates optical band of $3500-7800\mathring{\rm A}$.}
    \label{fig:5}
\end{figure}

Once the photosphere is determined, we can simply calculate the emergent spectrum by integrating the emission from the surface of the photosphere. The local emission is assumed to be blackbody and the blackbody temperature is set to be the radiation temperature obtained from the simulation.
In Fig. \ref{fig:5}, we show the emergent spectra at $t=30$ day as seen from different viewing angles, i.e. $\theta = 0^{\circ},30^{\circ},45^{\circ},60^{\circ}$ and $90^{\circ}$, respectively. The green shaded region indicates optical band of $3500-7800\mathring{\rm A}$ and the purple shaded region indicates X-ray band of $0.3-2\,{\rm keV}$. 
%As we can see, at $t=30$ day, both the optical and X-ray luminosity decrease with increasing $\theta$, which is consistent with the emergent spectra shown in \citet{Qiao2025} with precise Monte Carlo radiation transfer calculations.
As we can see, at $t=30$ day, both the optical and X-ray luminosity decrease with increasing $\theta$. In particular, the X-ray luminosities at $\theta=0^\circ$ and $30^\circ$ are comparable. This is consistent with the emergent spectra shown in \citet{Qiao2025} with precise Monte Carlo radiation transfer calculations.
In Fig. \ref{fig:4-1}, we show the emergent spectra at $t=5,30,60,90,120$ and $150$ day for comparison. We notice that in the optical band, the luminosity decreases with increasing $\theta$ in all the six time we choose, while in the X-ray band there have some exceptions. 
%As we can see, at $t=8$ day, the X-ray luminosity at $\theta=30^{\circ}$ is higher than that of $\theta=0^{\circ}$. At $t=90$ and $150$ day, the X-ray luminosity at $\theta=45^{\circ}$ is higher than that of $\theta=30^{\circ}$. 
As we can see, at $t=120$ day, the X-ray luminosity at $\theta=30^{\circ}$ is higher than that of $\theta=0^{\circ}$. At $150$ day, the X-ray luminosity at $\theta=45^{\circ}$ is higher than that of $\theta=30^{\circ}$.
These are caused by the variation of the obstruction of the X-ray emitting region by the outflow in the simulations.

\subsubsection{X-ray/optical Light curves and the X-ray time delay} \label{subsubsec:3.2.2}

With the method presented in Section \ref{subsubsec:3.2.1}, we calculate the emergent spectra for a series of time from $t=0$ day to $t=170$ day with an interval $\sim 1$ day. We fit the optical band emission, i.e. $3500-7800\mathring{\rm A}$, with a single blackbody to calculate the optical blackbody luminosity $L_{\rm O,BB}$. We integrate the X-ray band emission, i.e. $0.3-2\,{\rm keV}$, to calculate X-ray luminosity $L_{\rm X}$.

\begin{figure*}
    \centering
    \includegraphics[width=0.45\textwidth]{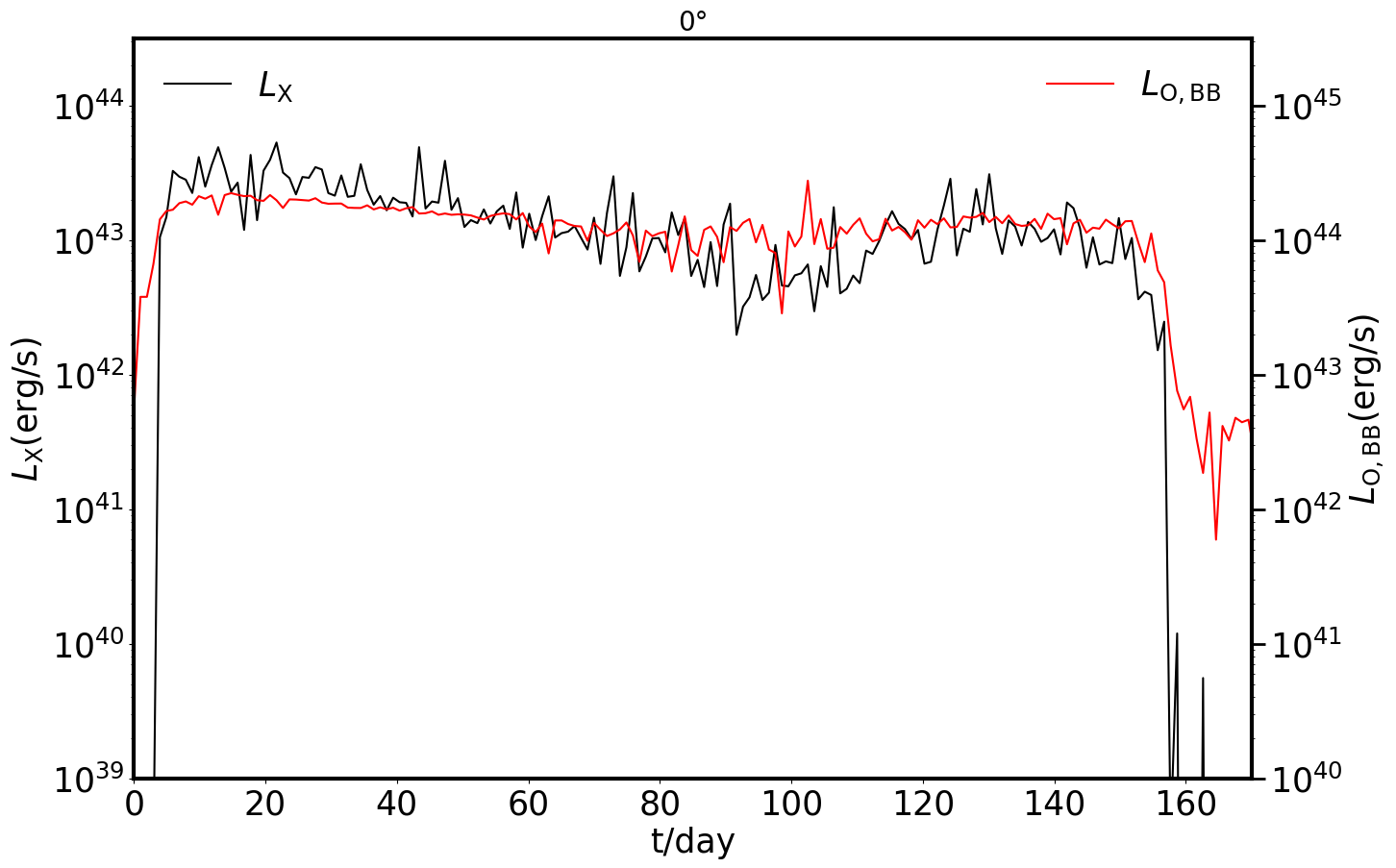}
    \hspace{0.001\textwidth}
    \includegraphics[width=0.45\textwidth]{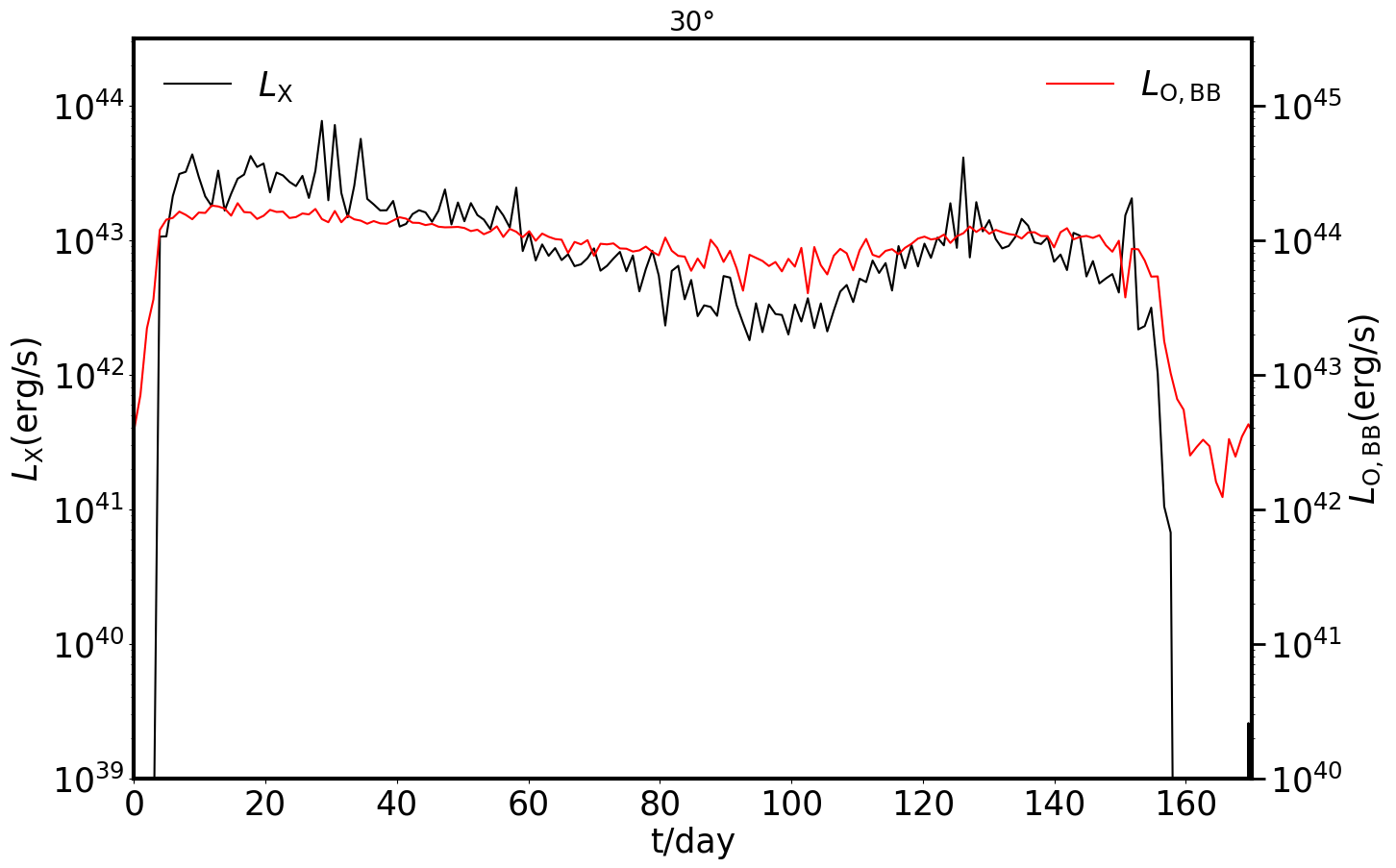}
    \hfill
    \includegraphics[width=0.45\textwidth]{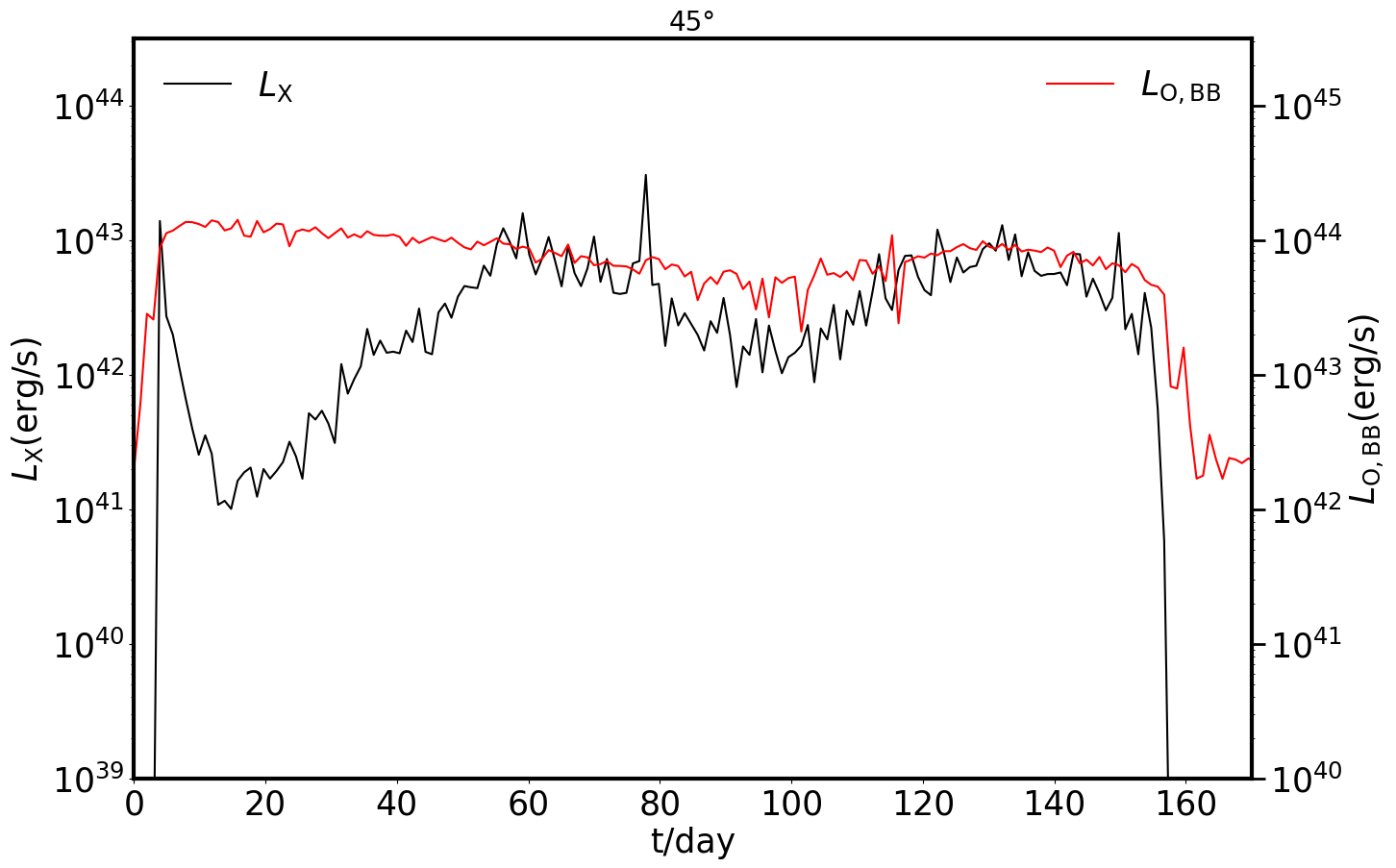}
    \hspace{0.001\textwidth}
    \includegraphics[width=0.45\textwidth]{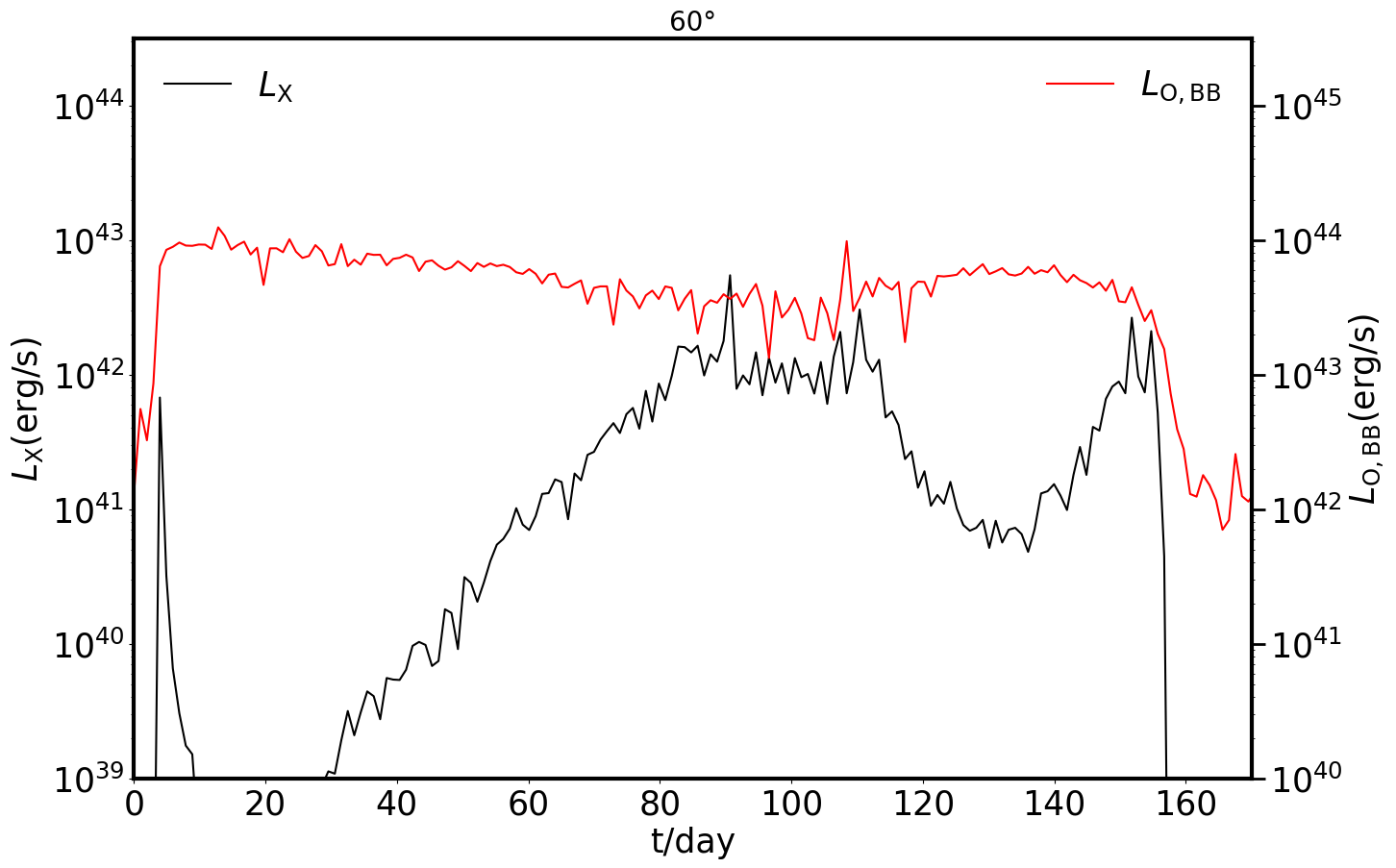}
    \hfill
    \includegraphics[width=0.45\textwidth]{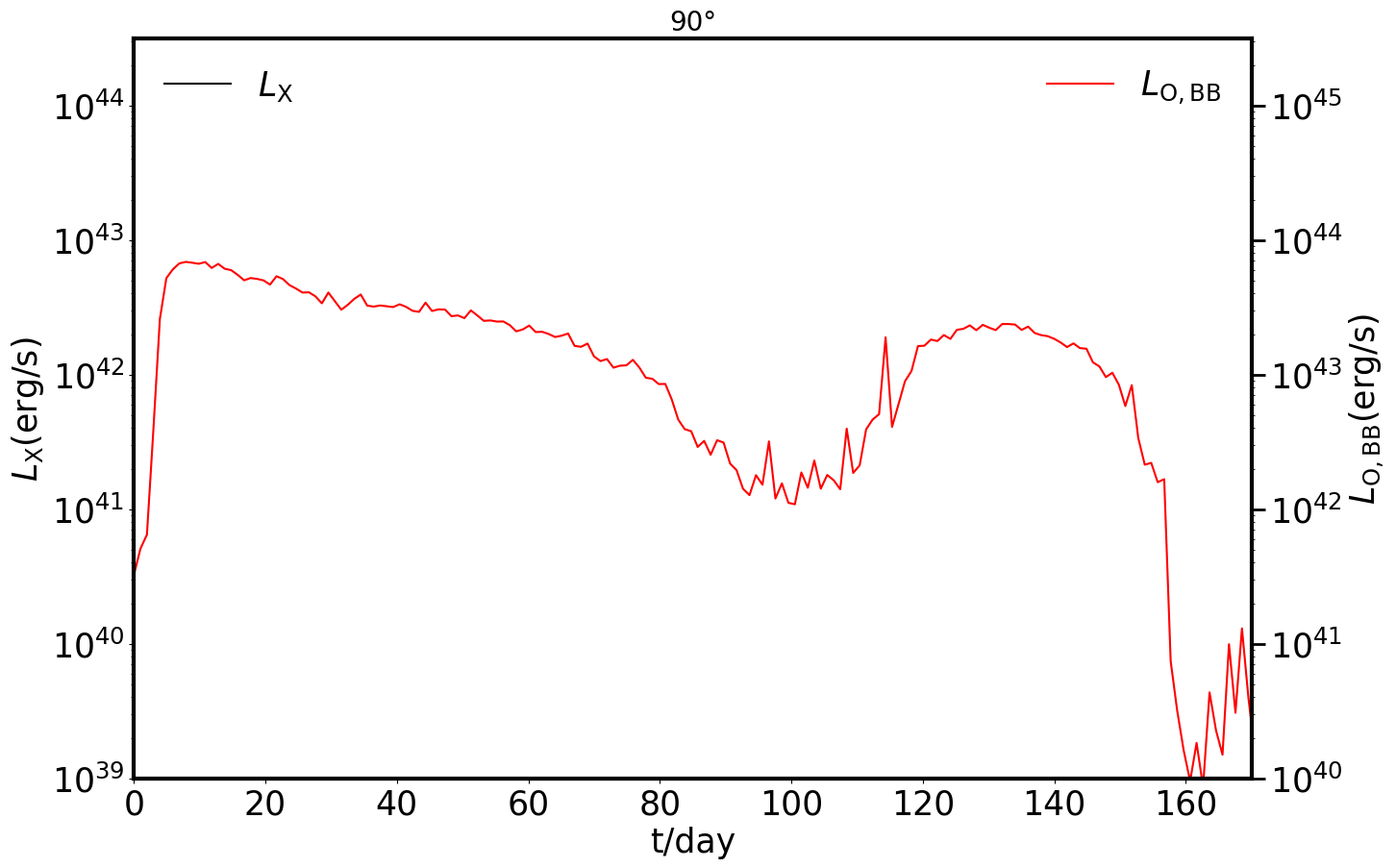}
    \caption{$L_{\rm X}$ and $L_{\rm O,BB}$ as a function of $t$ as seen from different viewing angles of $\theta=0^{\circ},30^{\circ},45^{\circ},60^{\circ}$ and $90^{\circ}$. The black line indicates $L_{\rm X}$ and the red line indicates $L_{\rm O,BB}$.}
    \label{fig:6}
\end{figure*}

In Fig. \ref{fig:6}, we plot $L_{\rm O,BB}$ and $L_{\rm X}$ as a function of $t$ as seen from different viewing angles of $\theta = 0^{\circ},30^{\circ},45^{\circ},60^{\circ}$ and $90^{\circ}$ in different panels, respectively. Black line and red line in each panel indicate $L_{\rm X}$ and $L_{\rm O,BB}$, respectively. 
We define the X-ray delay time as the time difference between the optical peak (i.e., the peak of $L_{\rm O,BB}$ after the rapid rise during the first $\sim 3$ days) and the peak of $L_{\rm X}$ for each viewing angle.
It can be seen that for $\theta = 0^{\circ}$ and $30^{\circ}$, the evolution of $L_{\rm X}$ is almost simultaneous with the evolution of $L_{\rm O,BB}$. There is nearly no time delay between $L_{\rm X}$ and $L_{\rm O,BB}$.
This is because the evolution of the X-ray and optical emissions is determined by the evolution of the radiation temperature and the size of the corresponding emitting regions on the photosphere.
The X-ray emission is from the inner hotter region on the photosphere, while the optical emission is from the outer cooler region on the photosphere.
It is clear that the region on the photosphere that produce the X-ray emission and optical emission can always be observed as seen from $\theta = 0^{\circ}$ and $30^{\circ}$ during the super-Eddington accretion phase.
Therefore, the evolution of the X-ray emission is nearly simultaneous with the optical emission, resulting in the absence of a significant X-ray delay.

For $\theta = 45^{\circ}$ and $60^{\circ}$, $L_{\rm X}$ shows a delayed evolution compared with $L_{\rm O,BB}$. It can be seen that after the rapid rise during the first $\sim 3$ days, $L_{\rm X}$ exhibit a rapid decrease and a gradual re-brightening to the peak, while $L_{\rm O,BB}$ remains nearly constant.
Therefore, a significant X-ray delay emerges. 
Specifically, for $\theta = 45^{\circ}$, the X-ray delay time is about $\sim 70$ days, and for $\theta = 60^{\circ}$, the X-ray delay time is about $\sim 90$ days.
The reason of the appearance of the X-ray delay can be understood as the different evolution of the photosphere compared with that for $\theta = 0^{\circ}$ and $30^{\circ}$.

It can be seen that for $\theta = 45^{\circ}$ and $60^{\circ}$ the outflow becomes stronger at the early time of the super-Eddington accretion phase after the the first $\sim 3$ days, i.e., from $t\sim 3$ day to $t\sim 14$ day, which will make the 
photosphere expand, leading to a systematically decrease of the radiation temperature on the photosphere. 
This decrease of the radiation temperature will make a significant fraction of the previous strong X-ray emission on the photosphere be shifted to UV band, resulting in an obvious decrease of $L_{\rm X}$. After $t\sim 14$ day, the outflow begins to shrink, leading to a corresponding systematically increase of the radiation temperature on the photosphere. Therefore, $L_{\rm X}$ increases until a peak value is achieved. The following evolution of $L_{\rm X}$ is similarly determined by the corresponding evolution of the photosphere with the evolution of outflow.
This X-ray delay can also be understood as follows. When the outflow is strong, the X-ray emission from the inner hot region of the accretion flow is obscured by the optically thick outflow. When the outflow becomes weak until optically thin, the X-ray emission increases gradually until a peak value is achieved.
We note that there is a early peak of $L_{\rm X}$ around $t\sim 4$ day for $\theta = 45^{\circ}$ and $60^{\circ}$, which is caused by the time lag between the onset of the super-Eddington accretion and the formation of an optically thick outflow. During this short interval, the inner X-ray emitting region remains visible before being obscured by the growing outflow.
For $\theta=90^\circ$, $L_{\rm X}$ remains below $10^{39}\,\rm erg\,s^{-1}$ from $t=0$ day to $t=170$ day, indicating that the X-ray emission from the inner hot region of the accretion flow is strongly obscured by the dense outflow as seen from $\theta=90^\circ$.

In summary, for $\theta=0^\circ$ and $30^\circ$, there are nearly no obvious X-ray delay. 
For $\theta=45^\circ$, there is X-ray delay, and the delay time is about $\sim 70$ days, while for $\theta=60^\circ$ it increases to $\sim 90$ days.
For $\theta=90^\circ$, the X-ray luminosity remains below $10^{39}\,\rm erg\,s^{-1}$ from $t=0$ day to $t=170$ day. This suggests that the $\theta=90^\circ$ case may correspond to a class of TDEs for which no X-ray emission is observationally detected. However, in this case we can still define the X-ray time delay, which is $\sim 100$ days (one can see the panel for $\theta=90^\circ$ in Fig. \ref{fig:7} for clarity).
In general, the predicted X-ray delay times increases with increasing $\theta$, i.e. from $\sim 0$ to $\sim 100$ days for viewing angles from $\theta=0^\circ$ to $90^\circ$.

\subsubsection{Comparison with the observations} \label{subsubsec:3.2.3}

In \citet{Guolo2024}, the authors compiled a sample for the seventeen TDEs, i.e. ASASSN-14li, ASASSN-15oi, AT2018fyk, AT2018hyz, AT2018zr, AT2019azh, AT2019dsg, AT2019ehz, AT2019qiz, AT2019teq, AT2019vcb, AT2020ddv, AT2020ksf, AT2020ocn, AT2021ehb, AT2021yzv and OGLE16aaa.
These TDEs are optically selected and X-ray detected, and are discovered between 2014 and 2021.
It is found that at early times ($\leq50$ days after the UV/optical peak), $L_{\rm X}/L_{\rm O,BB}$ is as large as $2$ and as low as $3 \times 10^{-4}$, and most sources show $L_{\rm X}/L_{\rm O,BB} \leq 0.1$. With the time increasing from the optical peak ($150-250$ days after the UV/optical peak), the range of $L_{\rm X}/L_{\rm O,BB}$ shrinks, and at very late times ($400-800$ days after the UV/optical peak) the range of $L_{\rm X}/L_{\rm O,BB}$ converges to $0.1 \leq L_{\rm X}/L_{\rm O,BB} \leq 2$ (one can see the Figure 14 in \citet{Guolo2024} for details \footnote{In \citet{Guolo2024} the authors calculated $L_{\rm O,BB}/L_{\rm X}$ for measuring the relative luminosity between $L_{\rm O,BB}$ and $L_{\rm X}$.
In this paper, in order to more clearly show the X-ray time delay as shown in Fig. \ref{fig:6}, we calculate $L_{\rm X}/L_{\rm O,BB}$ for clarity.}).

\begin{figure*}
    \centering
    \includegraphics[width=0.45\textwidth]{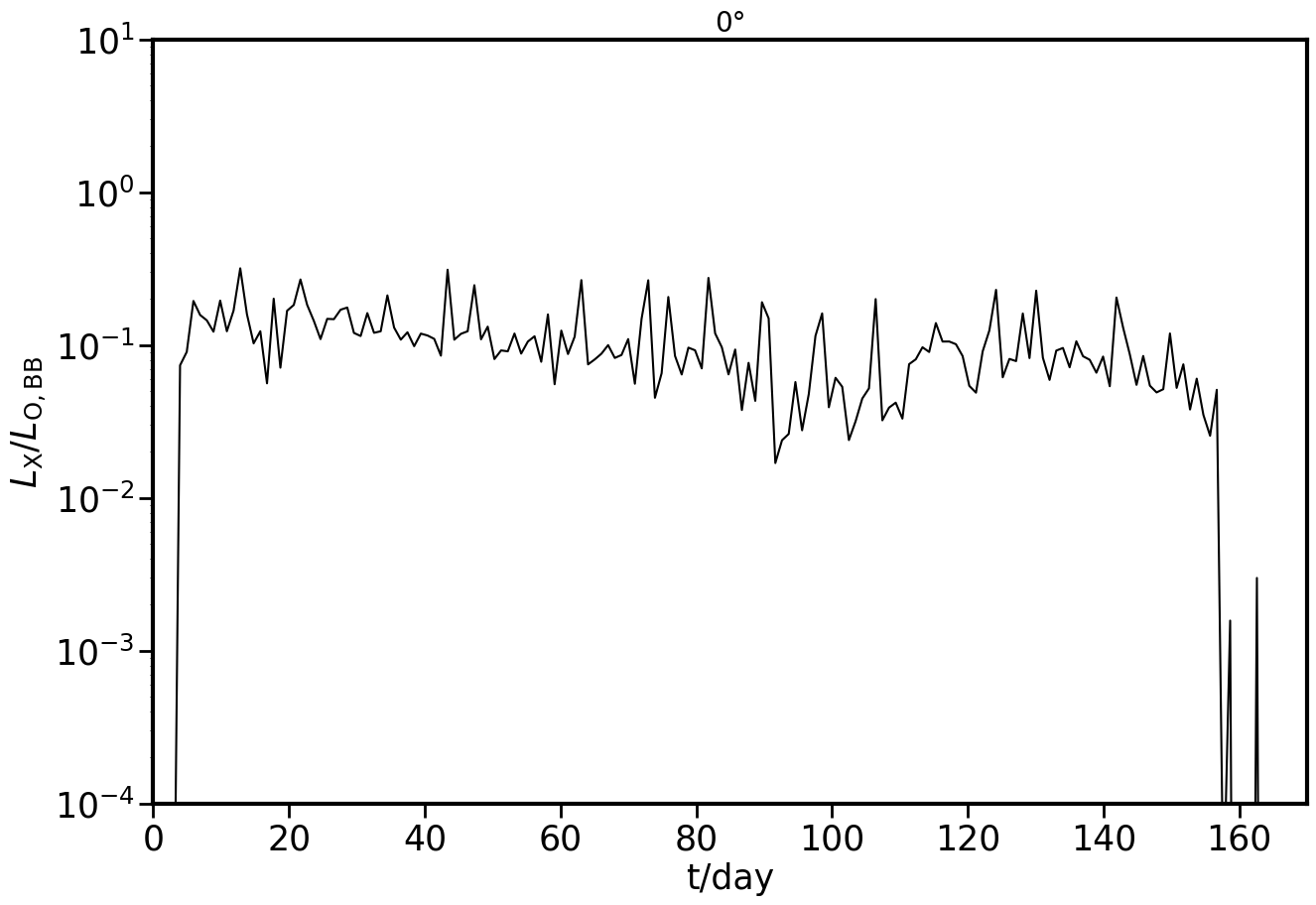}
    \hspace{0.001\textwidth}
    \includegraphics[width=0.45\textwidth]{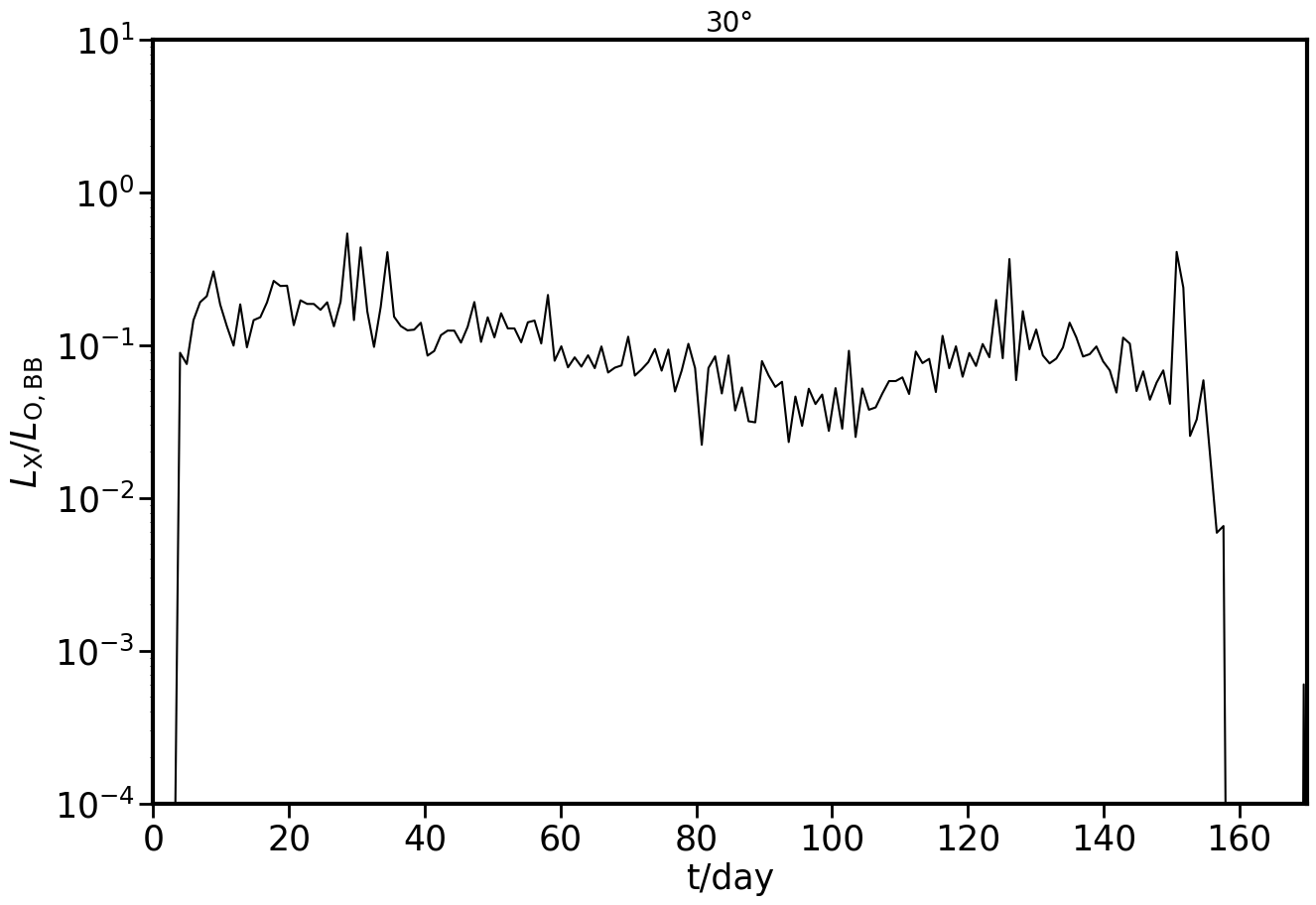}
    \hfill
    \includegraphics[width=0.45\textwidth]{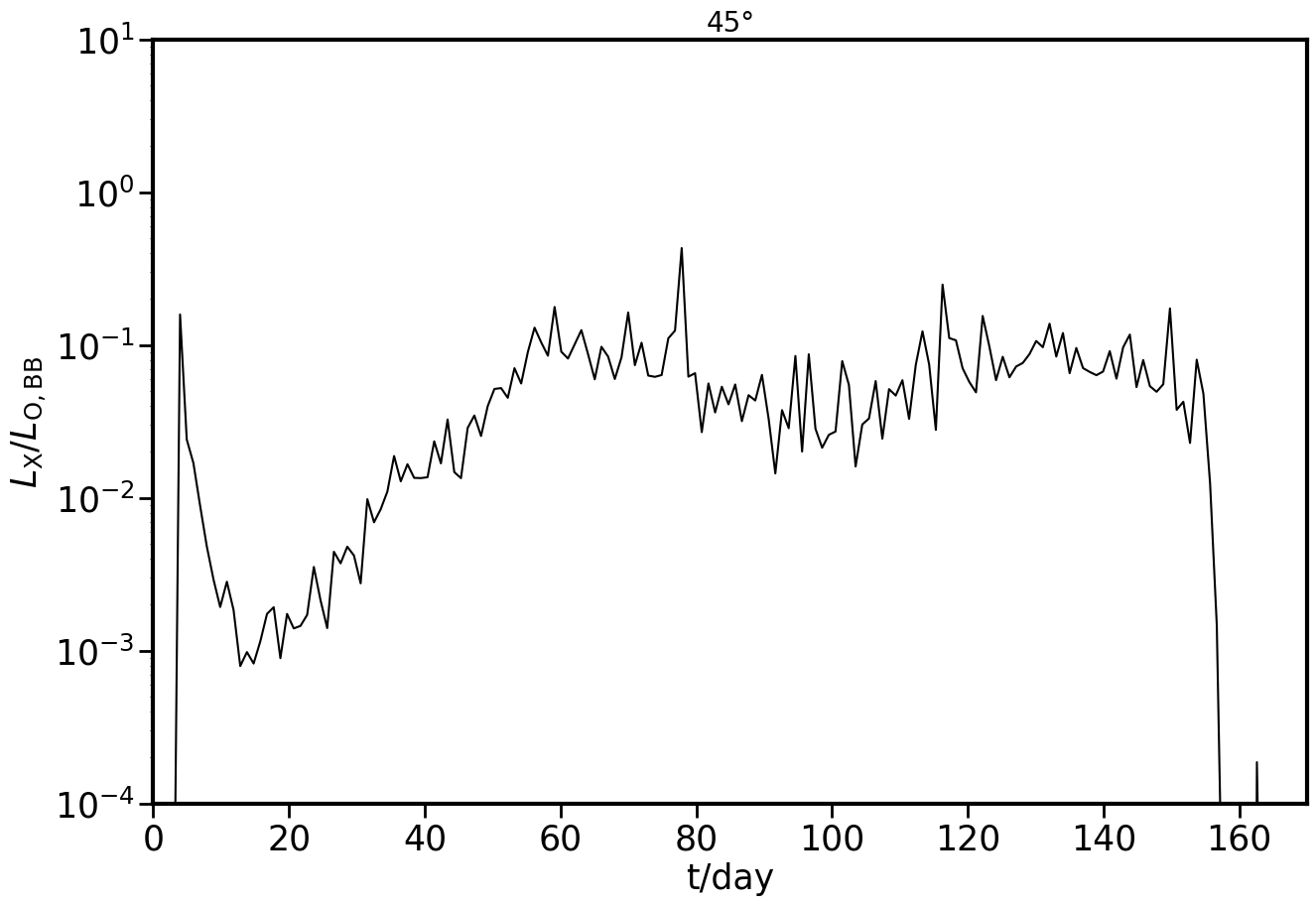}
    \hspace{0.001\textwidth}
    \includegraphics[width=0.45\textwidth]{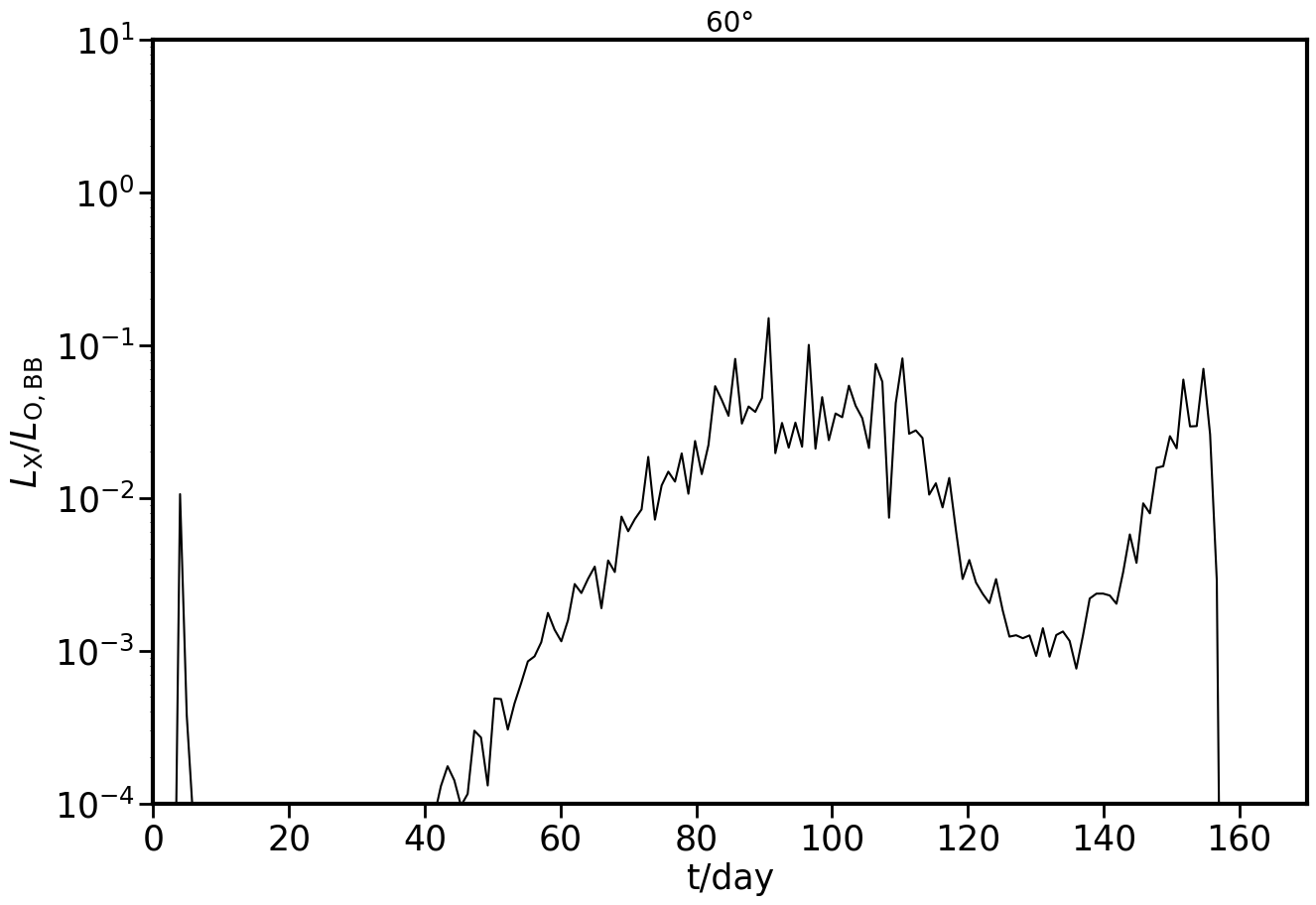}
    \hfill
    \includegraphics[width=0.45\textwidth]{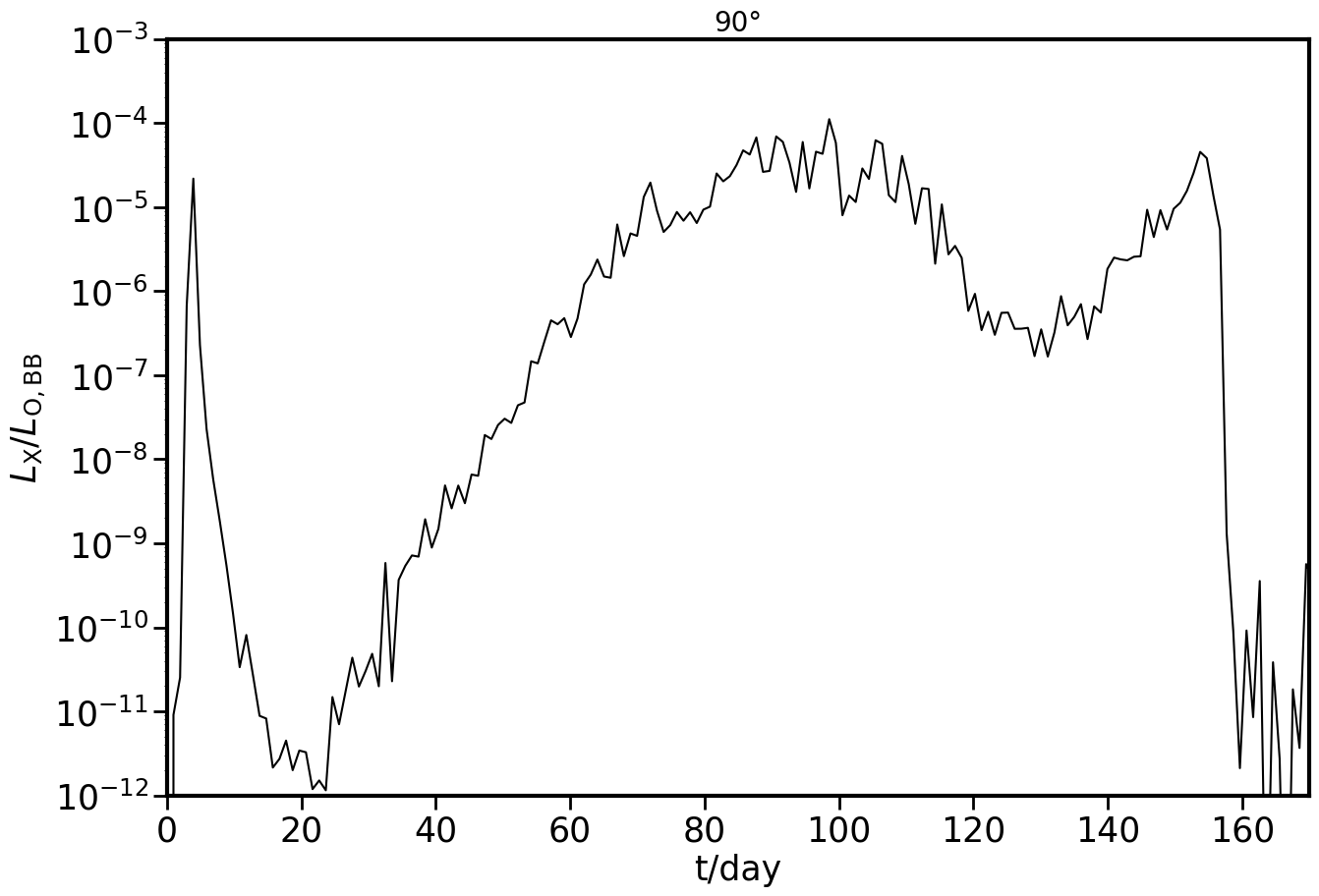}
    \caption{$L_{\rm X}/L_{\rm O,BB}$ as a function of $t$ as seen from different viewing angles of $\theta=0^{\circ},30^{\circ},45^{\circ},60^{\circ}$ and $90^{\circ}$.}
    \label{fig:7}
\end{figure*}

As a comparison, in Fig. \ref{fig:7}, we show the evolution of $L_{\rm X}/L_{\rm O,BB}$ for different viewing angles of $\theta = 0^{\circ},30^{\circ},45^{\circ},60^{\circ}$ and $90^{\circ}$ in different panels, respectively.
For viewing angles of $\theta = 0^{\circ},30^{\circ},45^{\circ}$ and $60^{\circ}$, at early times (from $t=0$ day to $t\sim80$ day), $L_{\rm X}/L_{\rm O,BB}$ spans several orders of magnitude depending on viewing angle, ranging from $\sim2\times10^{-6}-1$.
As the outflow weakens (from $t\sim80$ day to $t\sim157$ day), the range gradually narrows and converges toward values between $\sim0.01-1$ before the radiation pressure instability occurs (except for $t\sim 110-140$ day for $\theta=60^{\circ}$, during which the enhancement of the outflow makes $L_{\rm X}/L_{\rm O,BB}$ decrease to a range of $\sim 10^{-3}$ again).
For $\theta=90^{\circ}$, as $L_{\rm X}$ is extremely low, $L_{\rm X}/L_{\rm O,BB}$ shows a significantly lower range compared to that of $\theta = 0^{\circ},30^{\circ},45^{\circ}$ and $60^{\circ}$. Nevertheless, the evolutionary trend of $L_{\rm X}/L_{\rm O,BB}$ for $\theta=90^{\circ}$ is similar to that of $\theta = 60^{\circ}$.
It can be seen that although the precise evolutionary timescales of $L_{\rm X}/L_{\rm O,BB}$ in our simulation are not identical with the observations, the evolutionary trend in the range of $L_{\rm X}/L_{\rm O,BB}$ predicted by the present simulation is nearly consistent with the observations. The detailed discussion of the model parameters on the evolutionary timescale can be seen in Section \ref{subsec:4.1}.

The observed timescale of the X-ray time delay of the seventeen TDEs in \citet{Guolo2024}, together with ASASSN-14ko \citep{Payne2021,Payne2022}, AT2022fpx \citep{Koljonen2024} and eRASSt J074426.3+291606 \citep{Malyali2023}, are summarized in Table \ref{tab:1}. 
For each source, the delay time is estimated from the published optical and X-ray light curves.
The observed X-ray delay times span a wide range from several days to several hundreds of days. 
It can be seen that there are ten sources with X-ray delay times that can be covered in our simulation result considering different viewing angles of $\theta=0^{\circ},30^{\circ},45^{\circ},60^{\circ}$ and $90^{\circ}$, i.e. from $0$ to $\sim 100$ days. The other ten sources show X-ray delay times longer than $\sim 100$ days, in which the longest is about $\sim 577$ days.
It shows that the range of X-ray delay time given by our simulation is consistent with part of the observations, while the longer delays ($>100$ days) in a substantial fraction of TDEs can not be reproduced by our current results.
This difference is probably caused by the effects of different parameters in the simulation. For example, we suggest that systems with lower BH mass and more massive stars are likely to produce longer X-ray delay times, especially in larger viewing angles. One can see Section \ref{subsec:4.2} for detailed discussions.

In Fig. \ref{fig:8}, we show the X-ray delay times versus $M_{\rm BH}$ for the twenty observed TDEs. For each source, the BH mass is taken from the corresponding literature. The detailed values are given in Table \ref{tab:1}.
A notable feature in Fig. \ref{fig:8} is that there is no simple correlation between the X-ray delay time and the BH mass, implying a complex dependence of the X-ray delay time on the model parameters.

\section{Summary and discussions} \label{sec:4}

In this paper, we show that the X-ray time delay in TDEs can be explained by the evolution of the optically thick outflow produced by the super-Eddington accretion. Although X-ray emission is generated in the inner hot accretion region from an early stage, it is not immediately visible at all viewing angles because the X-ray emitting region is obscured by the surrounding optically thick gas in the line of sight.
Because the evolution of the outflow is anisotropic, the time required for the outflow to become transparent for the X-ray emission is strongly dependent on the viewing angle. For observers at small viewing angles, the outflow remains optically thin throughout most of the super-Eddington phase, and the X-ray delay time is minimal. For intermediate and large viewing angles, a longer time for the contraction of the outflow is required before the inner hot region becomes visible, leading to the X-ray time delay to reach $\sim 100$ days for $\theta=90^{\circ}$.

\subsection{On the calculation of the light curve}\label{subsec:4.1}

In this paper, the emergent spectrum is calculated by integrating the local blackbody emission from the photosphere, which is determined by searching for the location where the electron-scattering optical depth equals unity from the distant observer.
This approximation can capture the main radiative features of the accretion flow. More importantly, this method can calculate the light curves rapidly.
In \citet{Qiao2025}, we calculated the emergent spectrum of the super-Eddington accretion flow in TDE scenario with the method of precise Monte Carlo radiative transfer. 
This method can indeed get the accurate emergent spectrum at some fixed time. For example, we calculate the emergent spectra at $t=8,16,24$ and $32$ day separately. However, it is different to calculate the light curves with high time resolution since the huge computational cost.
With the method in this paper, we can calculate the emergent spectra with a higher time resolution of $\Delta t\sim1$ day (even shorter $\Delta t$), consequently getting the optical and X-ray light curves with a corresponding resolution, which is the most important aspect for the analysis of the behavior of the light curves.

Here we should note that although this method neglects the detailed radiative processes, such as the photon scattering, absorption, and the corresponding frequency redistribution for the emergent spectra, we can capture the major radiative features of the accretion flow.
%{\red Although the above comparison suggests that the opacity prescription has little effect on the location of the photosphere, our simplified method still neglects detailed radiative-transfer processes, such as photon scattering, absorption, and the corresponding frequency redistribution, which can affect the emergent spectrum.}
Some detailed comparison between the emergent spectra in the present paper and the emergent spectra calculated with the post-process Monte Carlo radiative transfer as shown in the middle panel of Figure 2 (emergent spectra at $t=16$ day) in \citet{Wu2026} are as follows. 
In order to compare with \citet{Wu2026}, we add a new figure for the emergent spectra at $t=16$ day in Fig. \ref{fig:4-2}. In the left panel, we show the emergent spectra calculated by the method used in this paper, and in the right panel, we show the emergent spectra calculated by \citet{Wu2026}.
As we can see from Fig. \ref{fig:4-2}, for smaller viewing angles (i.e., $\theta=0^\circ,30^\circ$), full radiative transfer calculation tends to slightly reduce $L_{\rm X}$ compared to the results in this paper, because absorption can partially reprocess X-ray photons into low energy band and scattering can change the direction of the X-ray photons to larger viewing angles.
For larger viewing angles (i.e., $\theta=45^\circ,60^\circ$ and $90^\circ$), it can be seen that the X-ray luminosity from the spectra in this paper is less than that shown in \citet{Wu2026}. This is because in this paper we neglect the X-ray photons that scattered from smaller viewing angles to larger viewing angles.
In particular, for $\theta=90^\circ$, the X-ray luminosity in this paper is significantly less than that of in \citet{Wu2026}.

These radiative transfer effects may affect the detailed shape of the X-ray light curves and shift the corresponding X-ray delay times quantitatively.
However, the main conclusion of the present paper are expected not to change much.
Anyway, it is very necessary to carry out frequency-dependent radiation hydrodynamic simulations for the multi-band light curves, which is a hard task but needed to be carefully considered in the future.

\subsection{The effect of different model parameters on X-ray time delay} \label{subsec:4.2}

As shown in Section \ref{subsubsec:3.2.3}, there are several sources with X-ray delay times longer than the range given by the simulation results.
We propose that this problem can be alleviated by setting different model parameters in the simulation.
The X-ray delay time found in the present simulation is mainly controlled by the evolution of the outflow from optically thick to optically thin for different viewing angles. This evolution is intrinsically determined by the evolution of the accretion flow during the super-Eddington accretion phase. In this paper, we inject gas at the circularization radius with the form of $\dot M_{\rm inject}$ as shown in Section \ref{sec:2}. One of the key parameters that control the evolution of the accretion flow around a BH is $\dot M_{\rm Edd}$ scaled mass accretion rate \citep[][]{Esin1997,2013ApJ...764....2Q,Chen2026,Su2026}.
For ease of analysis, we define $\dot m_{\rm inject}=\dot M_{\rm inject}/\dot M_{\rm Edd}=\dot m_{\rm ini,inject}{(1+\frac{t}{t_{\rm fb}})}^{-n}$, with $\dot m_{\rm ini,inject}=\frac{1}{3}\frac{M_*}{t_{\rm fb}}/\dot M_{\rm Edd}=(\frac{2G}{9\pi^2})^{1/2}M_{\rm BH}^{-1/2}M_*^2R_*^{-3/2}/\dot M_{\rm Edd}$.
In this paper, we set $n=5/3$, $M_{\rm BH}=10^{6.5}M_{\odot}$ and a solar-like star with $M_*=M_{\odot}$ and $R_*=R_{\odot}$.
It is clear that for a smaller BH mass and a more massive star, $\dot m_{\rm ini,inject}$ will have a larger value at the beginning of the simulation, so that the outflow will remain strong enough to obscure the X-ray emission for a longer time as seen from a larger viewing angle.
Meanwhile, a smaller $n$ (i.e., a flatter fallback rate curve) will also make the decrease of the outflow slow and increase the time for the accretion flow to be super-Eddington. These effects will make the X-ray delay time become longer.
Conversely, for a more massive BH, a less massive star and a larger $n$, the effects discussed above will make the X-ray delay time become shorter.
However, we should mention that no clear correlation between the observed X-ray delay time and $M_{\rm BH}$ is found, as shown in Fig. \ref{fig:8}. 
%This may be attributed to the combined effects of other physical parameters, which could obscure the dependence of the X-ray delay time on $M_{\rm BH}$.}
This may be attributed to the combined effects of other physical mechanisms, which are unclear currently.

In practice, we expect that the accurate X-ray delay time can be explained in the framework of our simulation by considering different BH mass, different types of the disrupted star and specific disruption processes for $n$.
Meanwhile, different simulation setups, such as the mass injecting radius (e.g., the circularization radius set as the injecting radius in the present simulation) and the penetration factor will also affect the simulation result, consequently changing the X-ray delay time. The study of these effects is very important in the future, which, however, is beyond the scope of the present paper.

\subsection{Physical origin of the X-ray time delay} \label{subsec:4.3}

Two main scenarios have been proposed to explain the observed delayed X-ray in TDEs, i.e., the delayed accretion model and the reprocessing model.
For example, ASASSN-15oi, AT2018cqh and AT2019azh have been explained by the delayed accretion model. 
Specifically, for ASASSN-15oi, \citet{Gezari2017} explained the delayed peak in soft X-rays relative to the UV/optical peak as the result of a delayed accretion through a newly forming debris disk and that the prompt UV/optical emission is from the prior circularization of the disk through stream–stream collisions. They exclude the reprocessing model due to the lack of spectral evolution during the X-ray brightening.
For AT2019azh, \citet{Liu2022} suggested that the drastically different temporal behaviors in X-rays and UV/opticals can be explained by the delayed accretion model, in which the two bands are physically from different locations. They suggested that the full data of AT2019azh can be best explained by a two-process scenario, in which the UV/optical peak is produced by the debris stream–stream collisions during the circularization phase and some shocked gas with low angular momentum forms an early accretion disk that emits the early X-rays. The major body of the disk is formed after the circularization finishes, whose enhanced accretion rate produces the late X-ray brightening.
For AT2018cqh, \citet{Wang2026} showed a long X-ray rising phase for $\sim 550$ days. They suggested that this rising time can be explained by the time required for the disk to form and circularize through self-collisions within the debris stream, assuming that AT2018cqh is an intermediate-mass black hole (IMBH) TDE.
In IMBH TDEs such as AT2018cqh, the X-ray delay time can be much longer, and can be explained by the inefficient debris circularization due to the weaker apsidal precession for IMBHs compared to that of more massive BHs, resulting in a much longer circularization timescale for the delayed formation of the accretion disk.
In \citet{Auchettl2017}, the authors performed a comprehensive study of the X-ray emission from seventy TDEs. They found that these emissions evolve significantly with time, and decay with power-law indices that are typically shallower than the canonical $t^{-5/3}$ decay law, implying that these X-ray TDEs are viscously delayed.

On the other hand, TDEs such as AT2018fyk, AT2019qiz and AT2022dsb are explained by the reprocessing model.
For example, for AT2018fyk, \citet{Wevers2019} suggested that the presence of low-ionization Fe II emission lines requires optically thick, high-density gas, and a strong source of ionizing photons. Taken together with the light-curve evolution, they suggested that the X-ray radiation from AT2018fyk is being absorbed and efficiently re-emitted in the optical/UV band. When the gas is sufficiently ionized, it becomes optically thin to the X-rays, leading to a decline in the optical/UV emission and the observed increase in X-ray luminosity.
For AT2019qiz, \citet{Nicholl2020} suggested that the early optical emission is dominated by an outflow, consistent with a photosphere expanding at a constant velocity $\sim 2000 \rm km/s$ by analyzing the comprehensive UV, optical, and X-ray data. They suggested that assuming that the X-rays are from prompt accretion, the size and mass of the outflow are consistent with the reprocessing layer needed to explain the large optical to X-ray ratio.
For AT2022dsb, \citet{Malyali2024} suggested that there is a hard ionizing source in the system obscured by an outflow using their analysis of the spectral lines. 
AT2022dsb has a detection of X-ray emissions earlier than the optical peak, and the observed X-rays decays after the initial detection as the optical luminosity increases.
They suggested that the joint evolution of this early-time X-ray emission and the outflow signatures indicates that the X-ray emitting disc formed promptly, is still present after optical peak. 
But it may have been enshrouded by optically thick debris, leading to the X-ray faintness in the months after the disruption.
In \citet{Velzen2021}, they found that for AT2019ehz, they observed three rapid X-ray flares. The peak luminosity of the X-ray flares is comparable with the optical/UV blackbody at the same time.
They suggested that these similar luminosities at different wavelengths can be explained if the optical light is due to reprocessing of X-ray emissions from the accretion disk in a region with a high covering factor, and some gaps that allow the central X-ray emissions to be briefly visible at the three flares.

As discussed above, it can be seen that neither of the two models alone is sufficient to explain the observations completely. 
In this paper, we do not consider the time of the circularization for the X-ray time delay. If this effect is considered, for a $M_{\rm BH}$ of $10^{6.5}M_{\odot}$, the circularization timescale is $\sim 87$ days \citep{Bonnerot2017}.
In this case, the X-ray delay time will be $\sim87 - 187$ days.
Several simulations have been performed to study the early circularization processes of the debris and the corresponding emissions \citep{Shiokawa2015,Sadowski2016,Bonnerot&Lu2020,Bonnerot&Stone2021,Andalman2022,Steinberg2024,Huang2025}.
However, we should note that the circularization processes are still highly uncertain. So we expect that if the circularization processes are considered, the X-ray delay time can changed significantly, which may help to explain the observed longer X-ray delay time in some TDEs. 
We think it is very necessary to perform full process simulations of TDE in detail, including the disruption of the star, the circularization process and the accretion process to study the basic dynamics and radiative processes, consequently determine the X-ray time delay.

\section*{Acknowledgements}
We thank the very useful discussions with Chenlei Guo from NAOC on writing the manuscript.
We thank Hongjun Zhong for technical support. 
We thank the participants of the TDE FORUM (Full-process Orbital to Radiative Unified Modeling) online seminar series for their inspiring discussions. 
This work is supported by the Strategic Priority Research Program of the Chinese Academy of Science (Grant No.XDB0550200), Shandong Provincial Key Research and Development Program (No.2022CXGC020106), National Super-computing Center in Jinan for computing resource, National Key R\&D Program of China (No.2023YFA1607903) and National Natural Science Foundation of China (Grant No. 12333004).

%%%%%%%%%%%%%%%%%%%%%%%%%%%%%%%%%%%%%%%%%%%%%%%%%%

\section*{Data availability}
The data underlying this article will be shared on reasonable request to the corresponding author.



\bibliographystyle{mnras}
\bibliography{example} % if your bibtex file is called example.bib

@ARTICLE{Qiao2025,
       author = {{Qiao}, Erlin and {Wu}, Yongxin and {Lin}, Yiyang and {Guo}, Meng and {Liu}, Jifeng and {Guo}, Chenlei and {Jin}, Chichuan and {Jiang}, Ning},
        title = "{Early evolution of super-Eddington accretion flow in tidal disruption events}",
      journal = {\mnras},
         year = 2025,
        month = jun,
       volume = {539},
       number = {4},
        pages = {3473-3488},
          doi = {10.1093/mnras/staf719},
archivePrefix = {arXiv},
       eprint = {2505.02434},
 primaryClass = {astro-ph.HE},
       adsurl = {https://ui.adsabs.harvard.edu/abs/2025MNRAS.539.3473Q}
}

@misc{athena21,
  author       = {Athena++ development team},
  title        = {{PrincetonUniversity/athena-public-version: 
                   Athena++ v21.0}},
  month        = jan,
  year         = 2021,
  publisher    = {Zenodo},
  version      = {21.0},
  doi          = {10.5281/zenodo.4455880},
  url          = {https://doi.org/10.5281/zenodo.4455880}
}

@ARTICLE{Stone2020,
       author = {{Stone}, James M. and {Tomida}, Kengo and {White}, Christopher J. and {Felker}, Kyle G.},
        title = "{The Athena++ Adaptive Mesh Refinement Framework: Design and Magnetohydrodynamic Solvers}",
      journal = {\apjs},
         year = 2020,
        month = jul,
       volume = {249},
       number = {1},
          eid = {4},
        pages = {4},
          doi = {10.3847/1538-4365/ab929b},
archivePrefix = {arXiv},
       eprint = {2005.06651},
 primaryClass = {astro-ph.IM},
       adsurl = {https://ui.adsabs.harvard.edu/abs/2020ApJS..249....4S}
}

@ARTICLE{Guolo2024,
       author = {{Guolo}, Muryel and {Gezari}, Suvi and {Yao}, Yuhan and {van Velzen}, Sjoert and {Hammerstein}, Erica and {Cenko}, S. Bradley and {Tokayer}, Yarone M.},
        title = "{A Systematic Analysis of the X-Ray Emission in Optically Selected Tidal Disruption Events: Observational Evidence for the Unification of the Optically and X-Ray-selected Populations}",
      journal = {\apj},
         year = 2024,
        month = may,
       volume = {966},
       number = {2},
          eid = {160},
        pages = {160},
          doi = {10.3847/1538-4357/ad2f9f},
archivePrefix = {arXiv},
       eprint = {2308.13019},
 primaryClass = {astro-ph.HE},
       adsurl = {https://ui.adsabs.harvard.edu/abs/2024ApJ...966..160G}
}

@ARTICLE{Payne2022,
       author = {{Payne}, Anna V. and {Shappee}, Benjamin J. and {Hinkle}, Jason T. and {Holoien}, Thomas W.-S. and {Auchettl}, Katie and {Kochanek}, Christopher S. and {Stanek}, K.~Z. and {Thompson}, Todd A. and {Tucker}, Michael A. and {Armstrong}, James D. and {Boyd}, Patricia T. and {Brimacombe}, Joseph and {Cornect}, Robert and {Huber}, Mark E. and {Jha}, Saurabh W. and {Lin}, Chien-Cheng},
        title = "{The Rapid X-Ray and UV Evolution of ASASSN-14ko}",
      journal = {\apj},
         year = 2022,
        month = feb,
       volume = {926},
       number = {2},
          eid = {142},
        pages = {142},
          doi = {10.3847/1538-4357/ac480c},
archivePrefix = {arXiv},
       eprint = {2104.06414},
 primaryClass = {astro-ph.HE},
       adsurl = {https://ui.adsabs.harvard.edu/abs/2022ApJ...926..142P}
}

@ARTICLE{Koljonen2024,
       author = {{Koljonen}, Karri I.~I. and {Liodakis}, Ioannis and {Lindfors}, Elina and {Nilsson}, Kari and {Reynolds}, Thomas M. and {Charalampopoulos}, Panos and {Kouroumpatzakis}, Konstantinos and {McCall}, Callum and {Jermak}, Helen E. and {Steele}, Iain A. and {Carbajo-Hijarrubia}, Juan},
        title = "{The extreme coronal line emitter AT 2022fpx: varying optical polarization properties and late-time X-ray flare}",
      journal = {\mnras},
         year = 2024,
        month = jul,
       volume = {532},
       number = {1},
        pages = {112-125},
          doi = {10.1093/mnras/stae1466},
archivePrefix = {arXiv},
       eprint = {2403.04877},
 primaryClass = {astro-ph.HE},
       adsurl = {https://ui.adsabs.harvard.edu/abs/2024MNRAS.532..112K}
}

@ARTICLE{Malyali2023,
       author = {{Malyali}, A. and {Liu}, Z. and {Merloni}, A. and {Rau}, A. and {Buchner}, J. and {Ciroi}, S. and {Di Mille}, F. and {Grotova}, I. and {Dwelly}, T. and {Nandra}, K. and {Salvato}, M. and {Homan}, D. and {Krumpe}, M.},
        title = "{eRASSt J074426.3 + 291606: prompt accretion disc formation in a 'faint and slow' tidal disruption event}",
      journal = {\mnras},
         year = 2023,
        month = apr,
       volume = {520},
       number = {3},
        pages = {4209-4225},
          doi = {10.1093/mnras/stad046},
archivePrefix = {arXiv},
       eprint = {2301.05484},
 primaryClass = {astro-ph.HE},
       adsurl = {https://ui.adsabs.harvard.edu/abs/2023MNRAS.520.4209M}
}

@ARTICLE{Payne2021,
       author = {{Payne}, Anna V. and {Shappee}, Benjamin J. and {Hinkle}, Jason T. and {Vallely}, Patrick J. and {Kochanek}, Christopher S. and {Holoien}, Thomas W.-S. and {Auchettl}, Katie and {Stanek}, K.~Z. and {Thompson}, Todd A. and {Neustadt}, Jack M.~M. and {Tucker}, Michael A. and {Armstrong}, James D. and {Brimacombe}, Joseph and {Cacella}, Paulo and {Cornect}, Robert and {Denneau}, Larry and {Fausnaugh}, Michael M. and {Flewelling}, Heather and {Grupe}, Dirk and {Heinze}, A.~N. and {Lopez}, Laura A. and {Monard}, Berto and {Prieto}, Jose L. and {Schneider}, Adam C. and {Sheppard}, Scott S. and {Tonry}, John L. and {Weiland}, Henry},
        title = "{ASASSN-14ko is a Periodic Nuclear Transient in ESO 253-G003}",
      journal = {\apj},
         year = 2021,
        month = apr,
       volume = {910},
       number = {2},
          eid = {125},
        pages = {125},
          doi = {10.3847/1538-4357/abe38d},
archivePrefix = {arXiv},
       eprint = {2009.03321},
 primaryClass = {astro-ph.HE},
       adsurl = {https://ui.adsabs.harvard.edu/abs/2021ApJ...910..125P}
}

@ARTICLE{Hills1975,
       author = {{Hills}, J.~G.},
        title = "{Possible power source of Seyfert galaxies and QSOs}",
      journal = {\nat},
         year = 1975,
        month = mar,
       volume = {254},
       number = {5498},
        pages = {295-298},
          doi = {10.1038/254295a0},
       adsurl = {https://ui.adsabs.harvard.edu/abs/1975Natur.254..295H}
}

@ARTICLE{Rees1988,
       author = {{Rees}, Martin J.},
        title = "{Tidal disruption of stars by black holes of {}10$^{6}$-{}10$^{8}$ solar masses in nearby galaxies}",
      journal = {\nat},
         year = 1988,
        month = jun,
       volume = {333},
       number = {6173},
        pages = {523-528},
          doi = {10.1038/333523a0},
       adsurl = {https://ui.adsabs.harvard.edu/abs/1988Natur.333..523R}
}

@ARTICLE{Evans&Kochanek1989,
       author = {{Evans}, Charles R. and {Kochanek}, Christopher S.},
        title = "{The Tidal Disruption of a Star by a Massive Black Hole}",
      journal = {\apjl},
         year = 1989,
        month = nov,
       volume = {346},
        pages = {L13},
          doi = {10.1086/185567},
       adsurl = {https://ui.adsabs.harvard.edu/abs/1989ApJ...346L..13E}
}

@ARTICLE{Gezari2021,
       author = {{Gezari}, Suvi},
        title = "{Tidal Disruption Events}",
      journal = {\araa},
         year = 2021,
        month = sep,
       volume = {59},
        pages = {21-58},
          doi = {10.1146/annurev-astro-111720-030029},
archivePrefix = {arXiv},
       eprint = {2104.14580},
 primaryClass = {astro-ph.HE},
       adsurl = {https://ui.adsabs.harvard.edu/abs/2021ARA&A..59...21G}
}

@ARTICLE{Metzger&Stone2016,
       author = {{Metzger}, Brian D. and {Stone}, Nicholas C.},
        title = "{A bright year for tidal disruptions}",
      journal = {\mnras},
         year = 2016,
        month = sep,
       volume = {461},
       number = {1},
        pages = {948-966},
          doi = {10.1093/mnras/stw1394},
archivePrefix = {arXiv},
       eprint = {1506.03453},
 primaryClass = {astro-ph.HE},
       adsurl = {https://ui.adsabs.harvard.edu/abs/2016MNRAS.461..948M}
}

@ARTICLE{Roth2016,
       author = {{Roth}, Nathaniel and {Kasen}, Daniel and {Guillochon}, James and {Ramirez-Ruiz}, Enrico},
        title = "{The X-Ray through Optical Fluxes and Line Strengths of Tidal Disruption Events}",
      journal = {\apj},
         year = 2016,
        month = aug,
       volume = {827},
       number = {1},
          eid = {3},
        pages = {3},
          doi = {10.3847/0004-637X/827/1/3},
archivePrefix = {arXiv},
       eprint = {1510.08454},
 primaryClass = {astro-ph.HE},
       adsurl = {https://ui.adsabs.harvard.edu/abs/2016ApJ...827....3R}
}

@ARTICLE{Guo2025,
       author = {{Guo}, Hengxiao and {Sun}, Jingbo and {Li}, Shuangliang and {Jiang}, Yan-Fei and {Wang}, Tinggui and {Bu}, Defu and {Jiang}, Ning and {Wang}, Yanan and {Yao}, Yuhan and {Shen}, Rongfeng and {Gu}, Minfeng and {Sun}, Mouyuan},
        title = "{Reverberation Evidence for Stream Collision and Delayed Disk Formation in Tidal Disruption Events}",
      journal = {\apj},
         year = 2025,
        month = feb,
       volume = {979},
       number = {2},
          eid = {235},
        pages = {235},
          doi = {10.3847/1538-4357/ada274},
archivePrefix = {arXiv},
       eprint = {2312.06771},
 primaryClass = {astro-ph.HE},
       adsurl = {https://ui.adsabs.harvard.edu/abs/2025ApJ...979..235G}
}

@ARTICLE{Hammerstein2023,
       author = {{Hammerstein}, Erica and {van Velzen}, Sjoert and {Gezari}, Suvi and {Cenko}, S. Bradley and {Yao}, Yuhan and {Ward}, Charlotte and {Frederick}, Sara and {Villanueva}, Natalia and {Somalwar}, Jean J. and {Graham}, Matthew J. and {Kulkarni}, Shrinivas R. and {Stern}, Daniel and {Andreoni}, Igor and {Bellm}, Eric C. and {Dekany}, Richard and {Dhawan}, Suhail and {Drake}, Andrew J. and {Fremling}, Christoffer and {Gatkine}, Pradip and {Groom}, Steven L. and {Ho}, Anna Y.~Q. and {Kasliwal}, Mansi M. and {Karambelkar}, Viraj and {Kool}, Erik C. and {Masci}, Frank J. and {Medford}, Michael S. and {Perley}, Daniel A. and {Purdum}, Josiah and {van Roestel}, Jan and {Sharma}, Yashvi and {Sollerman}, Jesper and {Taggart}, Kirsty and {Yan}, Lin},
        title = "{The Final Season Reimagined: 30 Tidal Disruption Events from the ZTF-I Survey}",
      journal = {\apj},
         year = 2023,
        month = jan,
       volume = {942},
       number = {1},
          eid = {9},
        pages = {9},
          doi = {10.3847/1538-4357/aca283},
archivePrefix = {arXiv},
       eprint = {2203.01461},
 primaryClass = {astro-ph.HE},
       adsurl = {https://ui.adsabs.harvard.edu/abs/2023ApJ...942....9H}
}

@ARTICLE{Velzen2020,
       author = {{van Velzen}, Sjoert and {Holoien}, Thomas W.-S. and {Onori}, Francesca and {Hung}, Tiara and {Arcavi}, Iair},
        title = "{Optical-Ultraviolet Tidal Disruption Events}",
      journal = {\ssr},
         year = 2020,
        month = oct,
       volume = {216},
       number = {8},
          eid = {124},
        pages = {124},
          doi = {10.1007/s11214-020-00753-z},
archivePrefix = {arXiv},
       eprint = {2008.05461},
 primaryClass = {astro-ph.HE},
       adsurl = {https://ui.adsabs.harvard.edu/abs/2020SSRv..216..124V}
}

@ARTICLE{Velzen2021,
       author = {{van Velzen}, Sjoert and {Gezari}, Suvi and {Hammerstein}, Erica and {Roth}, Nathaniel and {Frederick}, Sara and {Ward}, Charlotte and {Hung}, Tiara and {Cenko}, S. Bradley and {Stein}, Robert and {Perley}, Daniel A. and {Taggart}, Kirsty and {Foley}, Ryan J. and {Sollerman}, Jesper and {Blagorodnova}, Nadejda and {Andreoni}, Igor and {Bellm}, Eric C. and {Brinnel}, Valery and {De}, Kishalay and {Dekany}, Richard and {Feeney}, Michael and {Fremling}, Christoffer and {Giomi}, Matteo and {Golkhou}, V. Zach and {Graham}, Matthew J. and {Ho}, Anna. Y.~Q. and {Kasliwal}, Mansi M. and {Kilpatrick}, Charles D. and {Kulkarni}, Shrinivas R. and {Kupfer}, Thomas and {Laher}, Russ R. and {Mahabal}, Ashish and {Masci}, Frank J. and {Miller}, Adam A. and {Nordin}, Jakob and {Riddle}, Reed and {Rusholme}, Ben and {van Santen}, Jakob and {Sharma}, Yashvi and {Shupe}, David L. and {Soumagnac}, Maayane T.},
        title = "{Seventeen Tidal Disruption Events from the First Half of ZTF Survey Observations: Entering a New Era of Population Studies}",
      journal = {\apj},
         year = 2021,
        month = feb,
       volume = {908},
       number = {1},
          eid = {4},
        pages = {4},
          doi = {10.3847/1538-4357/abc258},
archivePrefix = {arXiv},
       eprint = {2001.01409},
 primaryClass = {astro-ph.HE},
       adsurl = {https://ui.adsabs.harvard.edu/abs/2021ApJ...908....4V}
}

@INCOLLECTION{Lu2022,
       author = {{Lu}, Wenbin},
        title = "{Accretion Disk Evolution in Tidal Disruption Events}",
    booktitle = {Handbook of X-ray and Gamma-ray Astrophysics},
         year = 2022,
       editor = {{Bambi}, Cosimo and {Sangangelo}, Andrea},
          eid = {3},
        pages = {3},
          doi = {10.1007/978-981-16-4544-0_127-1},
       adsurl = {https://ui.adsabs.harvard.edu/abs/2022hxga.book....3L}
}

@ARTICLE{Jonker2020,
       author = {{Jonker}, P.~G. and {Stone}, N.~C. and {Generozov}, A. and {van Velzen}, S. and {Metzger}, B.},
        title = "{Implications from Late-time X-Ray Detections of Optically Selected Tidal Disruption Events: State Changes, Unification, and Detection Rates}",
      journal = {\apj},
         year = 2020,
        month = feb,
       volume = {889},
       number = {2},
          eid = {166},
        pages = {166},
          doi = {10.3847/1538-4357/ab659c},
archivePrefix = {arXiv},
       eprint = {1906.12236},
 primaryClass = {astro-ph.HE},
       adsurl = {https://ui.adsabs.harvard.edu/abs/2020ApJ...889..166J}
}

@ARTICLE{Piran2015,
       author = {{Piran}, Tsvi and {Svirski}, Gilad and {Krolik}, Julian and {Cheng}, Roseanne M. and {Shiokawa}, Hotaka},
        title = "{‧Disk Formation Versus Disk Accretion{\textemdash}What Powers Tidal Disruption Events?}",
      journal = {\apj},
         year = 2015,
        month = jun,
       volume = {806},
       number = {2},
          eid = {164},
        pages = {164},
          doi = {10.1088/0004-637X/806/2/164},
archivePrefix = {arXiv},
       eprint = {1502.05792},
 primaryClass = {astro-ph.HE},
       adsurl = {https://ui.adsabs.harvard.edu/abs/2015ApJ...806..164P}
}

@ARTICLE{Shiokawa2015,
       author = {{Shiokawa}, Hotaka and {Krolik}, Julian H. and {Cheng}, Roseanne M. and {Piran}, Tsvi and {Noble}, Scott C.},
        title = "{General Relativistic Hydrodynamic Simulation of Accretion Flow from a Stellar Tidal Disruption}",
      journal = {\apj},
         year = 2015,
        month = may,
       volume = {804},
       number = {2},
          eid = {85},
        pages = {85},
          doi = {10.1088/0004-637X/804/2/85},
archivePrefix = {arXiv},
       eprint = {1501.04365},
 primaryClass = {astro-ph.HE},
       adsurl = {https://ui.adsabs.harvard.edu/abs/2015ApJ...804...85S}
}

@ARTICLE{Jiang2016,
       author = {{Jiang}, Yan-Fei and {Guillochon}, James and {Loeb}, Abraham},
        title = "{Prompt Radiation and Mass Outflows from the Stream-Stream Collisions of Tidal Disruption Events}",
      journal = {\apj},
         year = 2016,
        month = oct,
       volume = {830},
       number = {2},
          eid = {125},
        pages = {125},
          doi = {10.3847/0004-637X/830/2/125},
archivePrefix = {arXiv},
       eprint = {1603.07733},
 primaryClass = {astro-ph.HE},
       adsurl = {https://ui.adsabs.harvard.edu/abs/2016ApJ...830..125J}
}

@ARTICLE{Steinberg2024,
       author = {{Steinberg}, Elad and {Stone}, Nicholas C.},
        title = "{Stream-disk shocks as the origins of peak light in tidal disruption events}",
      journal = {\nat},
         year = 2024,
        month = jan,
       volume = {625},
       number = {7995},
        pages = {463-467},
          doi = {10.1038/s41586-023-06875-y},
archivePrefix = {arXiv},
       eprint = {2206.10641},
 primaryClass = {astro-ph.HE},
       adsurl = {https://ui.adsabs.harvard.edu/abs/2024Natur.625..463S}
}

@ARTICLE{Huang2025,
       author = {{Huang}, Xiaoshan and {Meza}, Maria Renee and {Yun}, Sol Bin and {Mockler}, Brenna and {Davis}, Shane W. and {Jiang}, Yan-fei},
        title = "{X-ray Variability and Photosphere Evolution during Accretion Disk Formation in Tidal Disruption Events}",
      journal = {arXiv e-prints},
         year = 2025,
        month = dec,
          eid = {arXiv:2512.12985},
        pages = {arXiv:2512.12985},
          doi = {10.48550/arXiv.2512.12985},
archivePrefix = {arXiv},
       eprint = {2512.12985},
 primaryClass = {astro-ph.HE},
       adsurl = {https://ui.adsabs.harvard.edu/abs/2025arXiv251212985H}
}

@ARTICLE{Dai2018,
       author = {{Dai}, Lixin and {McKinney}, Jonathan C. and {Roth}, Nathaniel and {Ramirez-Ruiz}, Enrico and {Miller}, M. Coleman},
        title = "{A Unified Model for Tidal Disruption Events}",
      journal = {\apjl},
         year = 2018,
        month = jun,
       volume = {859},
       number = {2},
          eid = {L20},
        pages = {L20},
          doi = {10.3847/2041-8213/aab429},
archivePrefix = {arXiv},
       eprint = {1803.03265},
 primaryClass = {astro-ph.HE},
       adsurl = {https://ui.adsabs.harvard.edu/abs/2018ApJ...859L..20D}
}

@ARTICLE{Thomsen2022,
       author = {{Thomsen}, Lars L. and {Kwan}, Tom M. and {Dai}, Lixin and {Wu}, Samantha C. and {Roth}, Nathaniel and {Ramirez-Ruiz}, Enrico},
        title = "{Dynamical Unification of Tidal Disruption Events}",
      journal = {\apjl},
         year = 2022,
        month = oct,
       volume = {937},
       number = {2},
          eid = {L28},
        pages = {L28},
          doi = {10.3847/2041-8213/ac911f},
archivePrefix = {arXiv},
       eprint = {2206.02804},
 primaryClass = {astro-ph.HE},
       adsurl = {https://ui.adsabs.harvard.edu/abs/2022ApJ...937L..28T}
}

@ARTICLE{Parkinson2025,
       author = {{Parkinson}, Edward J. and {Knigge}, Christian and {Dai}, Lixin and {Thomsen}, Lars Lund and {Matthews}, James H. and {Long}, Knox S.},
        title = "{A multidimensional view of a unified model for TDEs}",
      journal = {\mnras},
         year = 2025,
        month = jul,
       volume = {540},
       number = {4},
        pages = {3069-3085},
          doi = {10.1093/mnras/staf880},
archivePrefix = {arXiv},
       eprint = {2408.16371},
 primaryClass = {astro-ph.HE},
       adsurl = {https://ui.adsabs.harvard.edu/abs/2025MNRAS.540.3069P}
}

@ARTICLE{Wevers2019,
       author = {{Wevers}, T. and {Pasham}, D.~R. and {van Velzen}, S. and {Leloudas}, G. and {Schulze}, S. and {Miller-Jones}, J.~C.~A. and {Jonker}, P.~G. and {Gromadzki}, M. and {Kankare}, E. and {Hodgkin}, S.~T. and {Wyrzykowski}, {\L}. and {Kostrzewa-Rutkowska}, Z. and {Moran}, S. and {Berton}, M. and {Maguire}, K. and {Onori}, F. and {Mattila}, S. and {Nicholl}, M.},
        title = "{Evidence for rapid disc formation and reprocessing in the X-ray bright tidal disruption event candidate AT 2018fyk}",
      journal = {\mnras},
         year = 2019,
        month = oct,
       volume = {488},
       number = {4},
        pages = {4816-4830},
          doi = {10.1093/mnras/stz1976},
archivePrefix = {arXiv},
       eprint = {1903.12203},
 primaryClass = {astro-ph.HE},
       adsurl = {https://ui.adsabs.harvard.edu/abs/2019MNRAS.488.4816W}
}

@ARTICLE{Wang2026,
       author = {{Wang}, Jialai and {Huang}, Mengqiu and {Xue}, Yongquan and {Jiang}, Ning and {Huang}, Shifeng and {Wang}, Yibo and {Zhu}, Jiazheng and {Zhu}, Shifu and {Dai}, Lixin and {Jin}, Chichuan and {Luo}, Bin and {Shu}, Xinwen and {Sun}, Mouyuan and {Wang}, Tinggui and {Zou}, Fan},
        title = "{A tidal disruption event from an intermediate-mass black hole revealed by comprehensive multi-wavelength observations}",
      journal = {Nature Communications},
         year = 2026,
        month = jan,
       volume = {17},
       number = {1},
          eid = {2007},
        pages = {2007},
          doi = {10.1038/s41467-026-68670-3},
archivePrefix = {arXiv},
       eprint = {2512.16568},
 primaryClass = {astro-ph.HE},
       adsurl = {https://ui.adsabs.harvard.edu/abs/2026NatCo..17.2007W}
}

@ARTICLE{Bonnerot2017,
       author = {{Bonnerot}, Cl{\'e}ment and {Rossi}, Elena M. and {Lodato}, Giuseppe},
        title = "{Long-term stream evolution in tidal disruption events}",
      journal = {\mnras},
         year = 2017,
        month = jan,
       volume = {464},
       number = {3},
        pages = {2816-2830},
          doi = {10.1093/mnras/stw2547},
archivePrefix = {arXiv},
       eprint = {1608.00970},
 primaryClass = {astro-ph.HE},
       adsurl = {https://ui.adsabs.harvard.edu/abs/2017MNRAS.464.2816B}
}

@INPROCEEDINGS{Phinney1989,
       author = {{Phinney}, E.~S.},
        title = "{Manifestations of a Massive Black Hole in the Galactic Center}",
    booktitle = {The Center of the Galaxy},
         year = 1989,
       editor = {{Morris}, Mark},
       series = {IAU Symposium},
       volume = {136},
        month = jan,
        pages = {543},
       adsurl = {https://ui.adsabs.harvard.edu/abs/1989IAUS..136..543P}
}

@ARTICLE{Rossi2021,
       author = {{Rossi}, E.~M. and {Stone}, N.~C. and {Law-Smith}, J.~A.~P. and {Macleod}, M. and {Lodato}, G. and {Dai}, J.~L. and {Mandel}, I.},
        title = "{The Process of Stellar Tidal Disruption by Supermassive Black Holes}",
      journal = {\ssr},
         year = 2021,
        month = apr,
       volume = {217},
       number = {3},
          eid = {40},
        pages = {40},
          doi = {10.1007/s11214-021-00818-7},
archivePrefix = {arXiv},
       eprint = {2005.12528},
 primaryClass = {astro-ph.HE},
       adsurl = {https://ui.adsabs.harvard.edu/abs/2021SSRv..217...40R}
}

@ARTICLE{2013ApJ...764....2Q,
       author = {{Qiao}, Erlin and {Liu}, B.~F.},
        title = "{A Model for the Correlation of Hard X-Ray Index with Eddington Ratio in Black Hole X-Ray Binaries}",
      journal = {\apj},
         year = 2013,
        month = feb,
       volume = {764},
       number = {1},
          eid = {2},
        pages = {2},
          doi = {10.1088/0004-637X/764/1/2},
archivePrefix = {arXiv},
       eprint = {1212.1770},
 primaryClass = {astro-ph.HE},
       adsurl = {https://ui.adsabs.harvard.edu/abs/2013ApJ...764....2Q}
}

@ARTICLE{Esin1997,
       author = {{Esin}, Ann A. and {McClintock}, Jeffrey E. and {Narayan}, Ramesh},
        title = "{Advection-Dominated Accretion and the Spectral States of Black Hole X-Ray Binaries: Application to Nova Muscae 1991}",
      journal = {\apj},
         year = 1997,
        month = nov,
       volume = {489},
       number = {2},
        pages = {865-889},
          doi = {10.1086/304829},
archivePrefix = {arXiv},
       eprint = {astro-ph/9705237},
 primaryClass = {astro-ph},
       adsurl = {https://ui.adsabs.harvard.edu/abs/1997ApJ...489..865E}
}

@ARTICLE{Su2026,
       author = {{Su}, Tong and {Guo}, Qi and {Qiao}, Erlin and {Pei}, Wenxiang and {Ho}, Luis C. and {Lacey}, Cedric G.},
        title = "{Modeling the Spectral Energy Distribution of Active Galactic Nuclei: Implications for Cosmological Simulations of Galaxy Formation}",
      journal = {\apj},
         year = 2026,
        month = mar,
       volume = {999},
       number = {2},
          eid = {258},
        pages = {258},
          doi = {10.3847/1538-4357/ae41bd},
archivePrefix = {arXiv},
       eprint = {2501.10793},
 primaryClass = {astro-ph.GA},
       adsurl = {https://ui.adsabs.harvard.edu/abs/2026ApJ...999..258S}
}

@ARTICLE{Chen2026,
       author = {{Chen}, Wei and {Qiao}, Erlin},
        title = "{The evolution of X-ray spectra in tidal disruption events}",
      journal = {\mnras},
         year = 2026,
        month = apr,
       volume = {547},
       number = {4},
          eid = {stag496},
        pages = {stag496},
          doi = {10.1093/mnras/stag496},
archivePrefix = {arXiv},
       eprint = {2603.03021},
 primaryClass = {astro-ph.HE},
       adsurl = {https://ui.adsabs.harvard.edu/abs/2026MNRAS.547ag496C}
}

@ARTICLE{Ulmer1999,
       author = {{Ulmer}, Andrew},
        title = "{Flares from the Tidal Disruption of Stars by Massive Black Holes}",
      journal = {\apj},
         year = 1999,
        month = mar,
       volume = {514},
       number = {1},
        pages = {180-187},
          doi = {10.1086/306909},
       adsurl = {https://ui.adsabs.harvard.edu/abs/1999ApJ...514..180U}
}

@ARTICLE{Gezari2017,
       author = {{Gezari}, S. and {Cenko}, S.~B. and {Arcavi}, I.},
        title = "{X-Ray Brightening and UV Fading of Tidal Disruption Event ASASSN-15oi}",
      journal = {\apjl},
         year = 2017,
        month = dec,
       volume = {851},
       number = {2},
          eid = {L47},
        pages = {L47},
          doi = {10.3847/2041-8213/aaa0c2},
archivePrefix = {arXiv},
       eprint = {1712.03968},
 primaryClass = {astro-ph.HE},
       adsurl = {https://ui.adsabs.harvard.edu/abs/2017ApJ...851L..47G}
}

@ARTICLE{Liu2022,
       author = {{Liu}, Xiao-Long and {Dou}, Li-Ming and {Chen}, Jin-Hong and {Shen}, Rong-Feng},
        title = "{The UV/Optical Peak and X-Ray Brightening in TDE Candidate AT 2019azh: A Case of Stream-Stream Collision and Delayed Accretion}",
      journal = {\apj},
         year = 2022,
        month = jan,
       volume = {925},
       number = {1},
          eid = {67},
        pages = {67},
          doi = {10.3847/1538-4357/ac33a9},
archivePrefix = {arXiv},
       eprint = {1912.06081},
 primaryClass = {astro-ph.HE},
       adsurl = {https://ui.adsabs.harvard.edu/abs/2022ApJ...925...67L}
}

@ARTICLE{Auchettl2017,
       author = {{Auchettl}, Katie and {Guillochon}, James and {Ramirez-Ruiz}, Enrico},
        title = "{New Physical Insights about Tidal Disruption Events from a Comprehensive Observational Inventory at X-Ray Wavelengths}",
      journal = {\apj},
         year = 2017,
        month = apr,
       volume = {838},
       number = {2},
          eid = {149},
        pages = {149},
          doi = {10.3847/1538-4357/aa633b},
archivePrefix = {arXiv},
       eprint = {1611.02291},
 primaryClass = {astro-ph.HE},
       adsurl = {https://ui.adsabs.harvard.edu/abs/2017ApJ...838..149A}
}

@ARTICLE{Nicholl2020,
       author = {{Nicholl}, M. and {Wevers}, T. and {Oates}, S.~R. and {Alexander}, K.~D. and {Leloudas}, G. and {Onori}, F. and {Jerkstrand}, A. and {Gomez}, S. and {Campana}, S. and {Arcavi}, I. and {Charalampopoulos}, P. and {Gromadzki}, M. and {Ihanec}, N. and {Jonker}, P.~G. and {Lawrence}, A. and {Mandel}, I. and {Schulze}, S. and {Short}, P. and {Burke}, J. and {McCully}, C. and {Hiramatsu}, D. and {Howell}, D.~A. and {Pellegrino}, C. and {Abbot}, H. and {Anderson}, J.~P. and {Berger}, E. and {Blanchard}, P.~K. and {Cannizzaro}, G. and {Chen}, T.-W. and {Dennefeld}, M. and {Galbany}, L. and {Gonz{\'a}lez-Gait{\'a}n}, S. and {Hosseinzadeh}, G. and {Inserra}, C. and {Irani}, I. and {Kuin}, P. and {M{\"u}ller-Bravo}, T. and {Pineda}, J. and {Ross}, N.~P. and {Roy}, R. and {Smartt}, S.~J. and {Smith}, K.~W. and {Tucker}, B. and {Wyrzykowski}, {\L}. and {Young}, D.~R.},
        title = "{An outflow powers the optical rise of the nearby, fast-evolving tidal disruption event AT2019qiz}",
      journal = {\mnras},
         year = 2020,
        month = nov,
       volume = {499},
       number = {1},
        pages = {482-504},
          doi = {10.1093/mnras/staa2824},
archivePrefix = {arXiv},
       eprint = {2006.02454},
 primaryClass = {astro-ph.HE},
       adsurl = {https://ui.adsabs.harvard.edu/abs/2020MNRAS.499..482N}
}

@ARTICLE{Malyali2024,
       author = {{Malyali}, A. and {Rau}, A. and {Bonnerot}, C. and {Goodwin}, A.~J. and {Liu}, Z. and {Anderson}, G.~E. and {Brink}, J. and {Buckley}, D.~A.~H. and {Merloni}, A. and {Miller-Jones}, J.~C.~A. and {Grotova}, I. and {Kawka}, A.},
        title = "{Transient fading X-ray emission detected during the optical rise of a tidal disruption event}",
      journal = {\mnras},
         year = 2024,
        month = jun,
       volume = {531},
       number = {1},
        pages = {1256-1275},
          doi = {10.1093/mnras/stae927},
archivePrefix = {arXiv},
       eprint = {2309.16336},
 primaryClass = {astro-ph.HE},
       adsurl = {https://ui.adsabs.harvard.edu/abs/2024MNRAS.531.1256M}
}

@ARTICLE{Sadowski2016,
       author = {{S{\k{a}}dowski}, Aleksander and {Tejeda}, Emilio and {Gafton}, Emanuel and {Rosswog}, Stephan and {Abarca}, David},
        title = "{Magnetohydrodynamical simulations of a deep tidal disruption in general relativity}",
      journal = {\mnras},
         year = 2016,
        month = jun,
       volume = {458},
       number = {4},
        pages = {4250-4268},
          doi = {10.1093/mnras/stw589},
archivePrefix = {arXiv},
       eprint = {1512.04865},
 primaryClass = {astro-ph.HE},
       adsurl = {https://ui.adsabs.harvard.edu/abs/2016MNRAS.458.4250S}
}

@ARTICLE{Bonnerot&Lu2020,
       author = {{Bonnerot}, Cl{\'e}ment and {Lu}, Wenbin},
        title = "{Simulating disc formation in tidal disruption events}",
      journal = {\mnras},
         year = 2020,
        month = jun,
       volume = {495},
       number = {1},
        pages = {1374-1391},
          doi = {10.1093/mnras/staa1246},
archivePrefix = {arXiv},
       eprint = {1906.05865},
 primaryClass = {astro-ph.HE},
       adsurl = {https://ui.adsabs.harvard.edu/abs/2020MNRAS.495.1374B}
}

@ARTICLE{Andalman2022,
       author = {{Andalman}, Zachary L. and {Liska}, Matthew T.~P. and {Tchekhovskoy}, Alexander and {Coughlin}, Eric R. and {Stone}, Nicholas},
        title = "{Tidal disruption discs formed and fed by stream-stream and stream-disc interactions in global GRHD simulations}",
      journal = {\mnras},
         year = 2022,
        month = feb,
       volume = {510},
       number = {2},
        pages = {1627-1648},
          doi = {10.1093/mnras/stab3444},
archivePrefix = {arXiv},
       eprint = {2008.04922},
 primaryClass = {astro-ph.HE},
       adsurl = {https://ui.adsabs.harvard.edu/abs/2022MNRAS.510.1627A}
}

@ARTICLE{Bonnerot&Stone2021,
       author = {{Bonnerot}, C. and {Stone}, N.~C.},
        title = "{Formation of an Accretion Flow}",
      journal = {\ssr},
         year = 2021,
        month = feb,
       volume = {217},
       number = {1},
          eid = {16},
        pages = {16},
          doi = {10.1007/s11214-020-00789-1},
archivePrefix = {arXiv},
       eprint = {2008.11731},
 primaryClass = {astro-ph.HE},
       adsurl = {https://ui.adsabs.harvard.edu/abs/2021SSRv..217...16B}
}

@ARTICLE{Nayakshin2000,
       author = {{Nayakshin}, Sergei and {Rappaport}, Saul and {Melia}, Fulvio},
        title = "{Time-dependent Disk Models for the Microquasar GRS 1915+105}",
      journal = {\apj},
         year = 2000,
        month = jun,
       volume = {535},
       number = {2},
        pages = {798-814},
          doi = {10.1086/308860},
archivePrefix = {arXiv},
       eprint = {astro-ph/9905371},
 primaryClass = {astro-ph},
       adsurl = {https://ui.adsabs.harvard.edu/abs/2000ApJ...535..798N}
}

@ARTICLE{Janiuk2002,
       author = {{Janiuk}, Agnieszka and {Czerny}, Bo{\.z}ena and {Siemiginowska}, Aneta},
        title = "{Radiation Pressure Instability Driven Variability in the Accreting Black Holes}",
      journal = {\apj},
         year = 2002,
        month = sep,
       volume = {576},
       number = {2},
        pages = {908-922},
          doi = {10.1086/341804},
archivePrefix = {arXiv},
       eprint = {astro-ph/0205221},
 primaryClass = {astro-ph},
       adsurl = {https://ui.adsabs.harvard.edu/abs/2002ApJ...576..908J}
}

@ARTICLE{Shen2014,
       author = {{Shen}, Rong-Feng and {Matzner}, Christopher D.},
        title = "{Evolution of Accretion Disks in Tidal Disruption Events}",
      journal = {\apj},
         year = 2014,
        month = apr,
       volume = {784},
       number = {2},
          eid = {87},
        pages = {87},
          doi = {10.1088/0004-637X/784/2/87},
archivePrefix = {arXiv},
       eprint = {1305.5570},
 primaryClass = {astro-ph.HE},
       adsurl = {https://ui.adsabs.harvard.edu/abs/2014ApJ...784...87S}
}

@ARTICLE{Piro2025,
       author = {{Piro}, Anthony L. and {Mockler}, Brenna},
        title = "{Late-time Evolution and Instabilities of Tidal Disruption Disks}",
      journal = {\apj},
         year = 2025,
        month = may,
       volume = {985},
       number = {1},
          eid = {77},
        pages = {77},
          doi = {10.3847/1538-4357/adc729},
archivePrefix = {arXiv},
       eprint = {2412.01922},
 primaryClass = {astro-ph.HE},
       adsurl = {https://ui.adsabs.harvard.edu/abs/2025ApJ...985...77P}
}

@ARTICLE{Guo2026,
       author = {{Guo}, Chenlei and {Qiao}, Erlin},
        title = "{Light Curves of Time-dependent Accretion Disks in Tidal Disruption Events}",
      journal = {\apj},
         year = 2026,
        month = feb,
       volume = {998},
       number = {2},
          eid = {193},
        pages = {193},
          doi = {10.3847/1538-4357/ae3aa0},
archivePrefix = {arXiv},
       eprint = {2509.16544},
 primaryClass = {astro-ph.HE},
       adsurl = {https://ui.adsabs.harvard.edu/abs/2026ApJ...998..193G}
}

@misc{Wu2026,
      title={Bolometric correction factor and radiative efficiency for the super-Eddington accretion flow in tidal disruption events}, 
      author={Yongxin Wu and Erlin Qiao and Xuan Fang and Yiyang Lin and Jifeng Liu and Meng Guo},
      year={2026},
      eprint={2607.01604},
      archivePrefix={arXiv},
      primaryClass={astro-ph.HE},
      url={https://arxiv.org/abs/2607.01604}, 
}

@ARTICLE{Bu2022,
       author = {{Bu}, De-Fu and {Qiao}, Erlin and {Yang}, Xiao-Hong and {Liu}, Jifeng and {Chen}, Zhiwei and {Wu}, Yongxin},
        title = "{Radiative hydrodynamical simulations of super-Eddington accretion flow in tidal disruption event: the origin of optical/UV emission}",
      journal = {\mnras},
         year = 2022,
        month = oct,
       volume = {516},
       number = {2},
        pages = {2833-2839},
          doi = {10.1093/mnras/stac2399},
       adsurl = {https://ui.adsabs.harvard.edu/abs/2022MNRAS.516.2833B}
}
\newpage

%\begin{thebibliography}{99}
%\end{thebibliography}

%%%%%%%%%%%%%%%%%%%%%%%%%%%%%%%%%%%%%%%%%%%%%%%%%%

%%%%%%%%%%%%%%%%% APPENDICES %%%%%%%%%%%%%%%%%%%%%
\onecolumn
\appendix

\numberwithin{figure}{section}

\section{}\label{sec:Appendix A}

\noindent\begin{minipage}{\textwidth}
    \centering
    \includegraphics[width=0.45\textwidth]{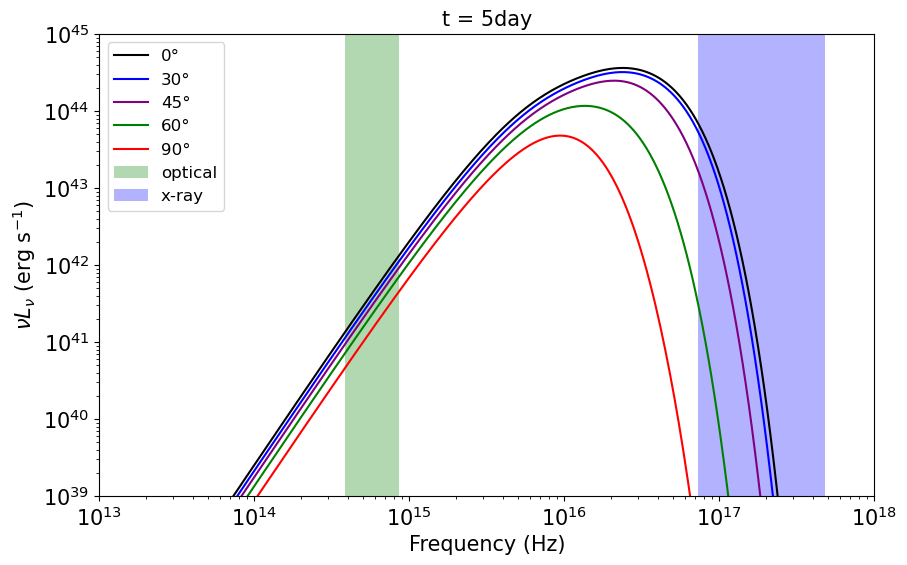}
    \hspace{0.001\textwidth}
    \includegraphics[width=0.45\textwidth]{figures/spectrum/30.png}
    \hfill
    \includegraphics[width=0.45\textwidth]{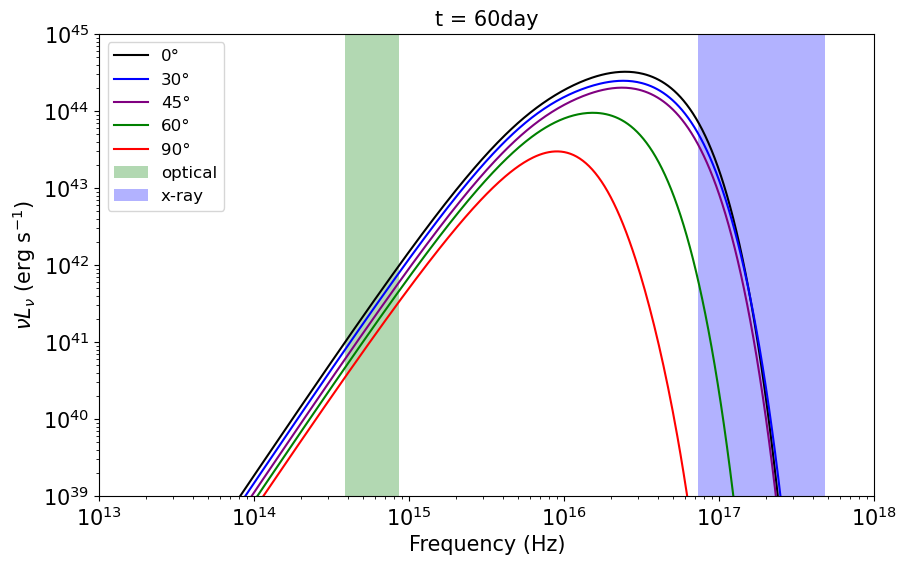}
    \hspace{0.001\textwidth}
    \includegraphics[width=0.45\textwidth]{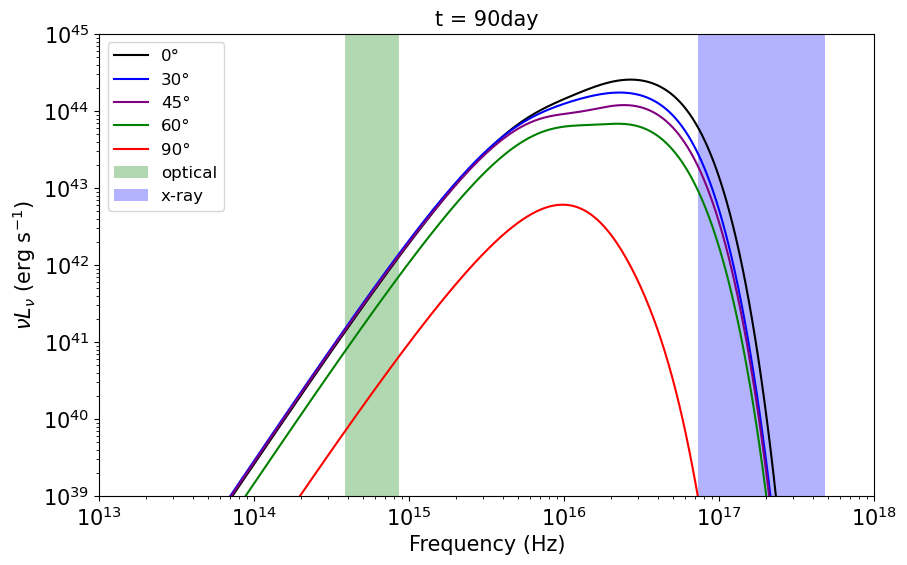}
    \hfill
    \includegraphics[width=0.45\textwidth]{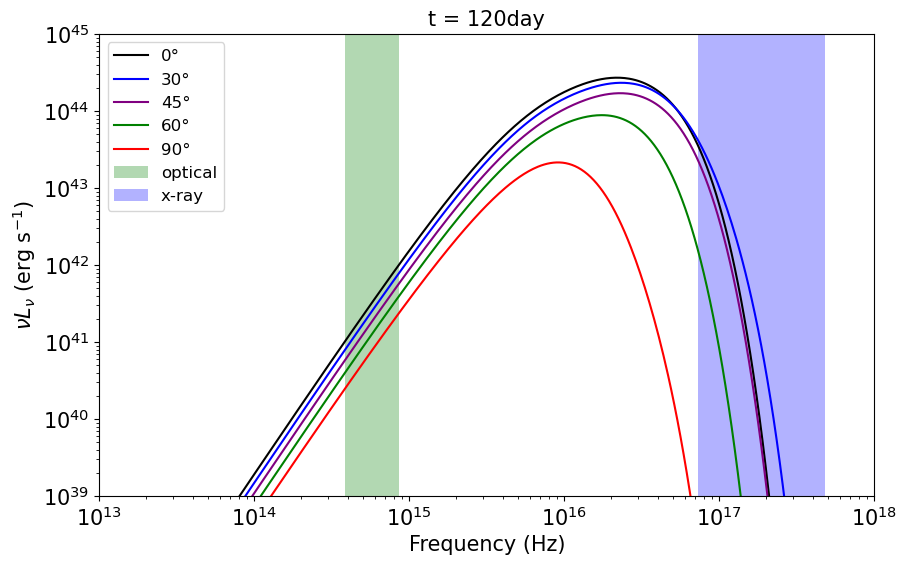}
    \hspace{0.001\textwidth}
    \includegraphics[width=0.45\textwidth]{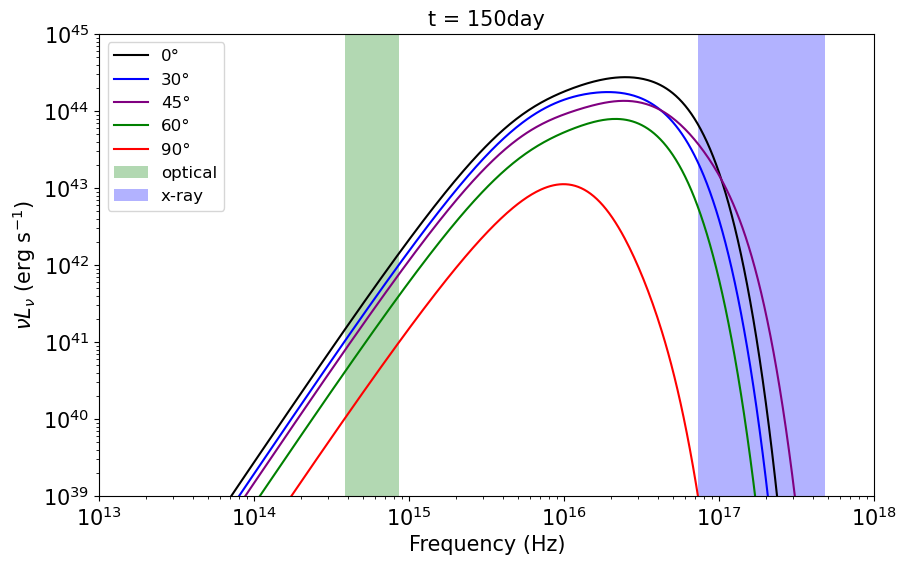}
    \appendixcaption{figure}{Emergent spectra as seen from different viewing angles of $\theta=0^{\circ},30^{\circ},45^{\circ},60^{\circ}$ and $90^{\circ}$, at $t=5,30,60,90,120,150$ day since the injection of matter at the circularization radius. The purple shaded region indicates X-ray band of $0.3-2\,{\rm keV}$ and the green shaded region indicates optical band of $3500-7800\mathring{\rm A}$.}
    \label{fig:4-1}
\end{minipage}\par

\medskip

\noindent\begin{minipage}{\textwidth}
    \centering
    \includegraphics[width=0.45\textwidth]{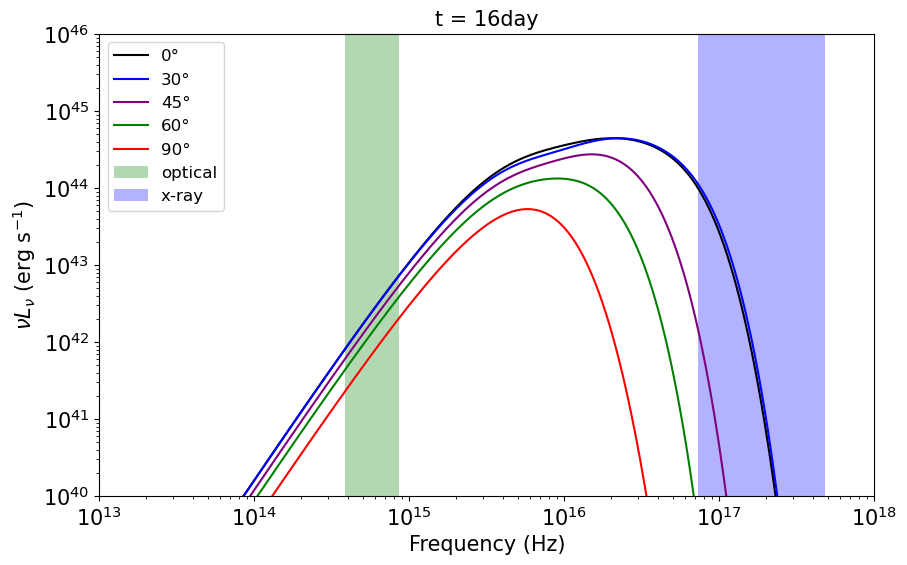}
    \hspace{0.001\textwidth}
    \includegraphics[width=0.45\textwidth]{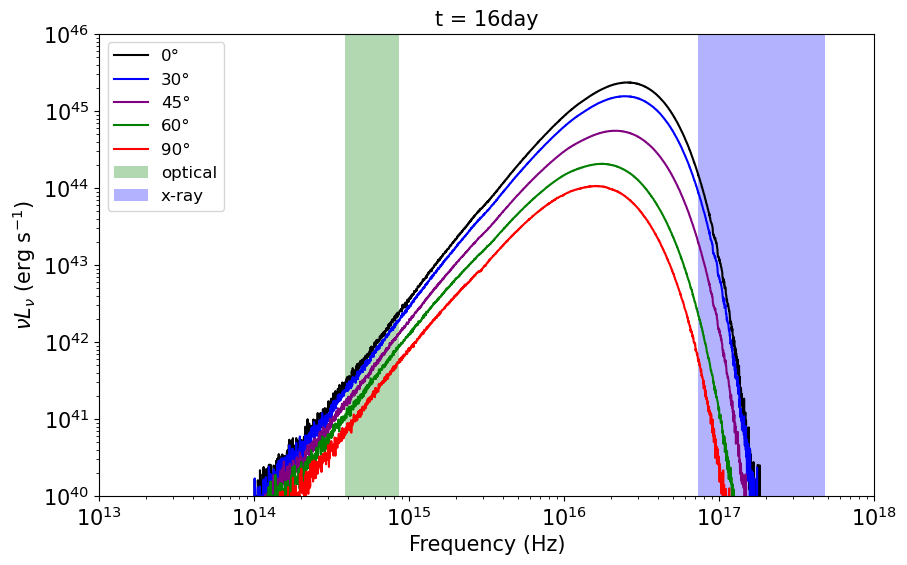}
    \appendixcaption{figure}{Emergent spectra as seen from different viewing angles of $\theta=0^{\circ},30^{\circ},45^{\circ},60^{\circ}$ and $90^{\circ}$, at $t=16$ day since the injection of matter at the circularization radius. The purple shaded region indicates X-ray band of $0.3-2\,{\rm keV}$ and the green shaded region indicates optical band of $3500-7800\mathring{\rm A}$. Left panel: emergent spectra calculated by the method used in this paper. Right panel: emergent spectra calculated by \citet{Wu2026}.}
    \label{fig:4-2}
\end{minipage}\par

\clearpage

\section{}\label{sec:Appendix B}

\noindent\begin{minipage}{\textwidth}
    \centering
    \includegraphics[width=0.75\textwidth]{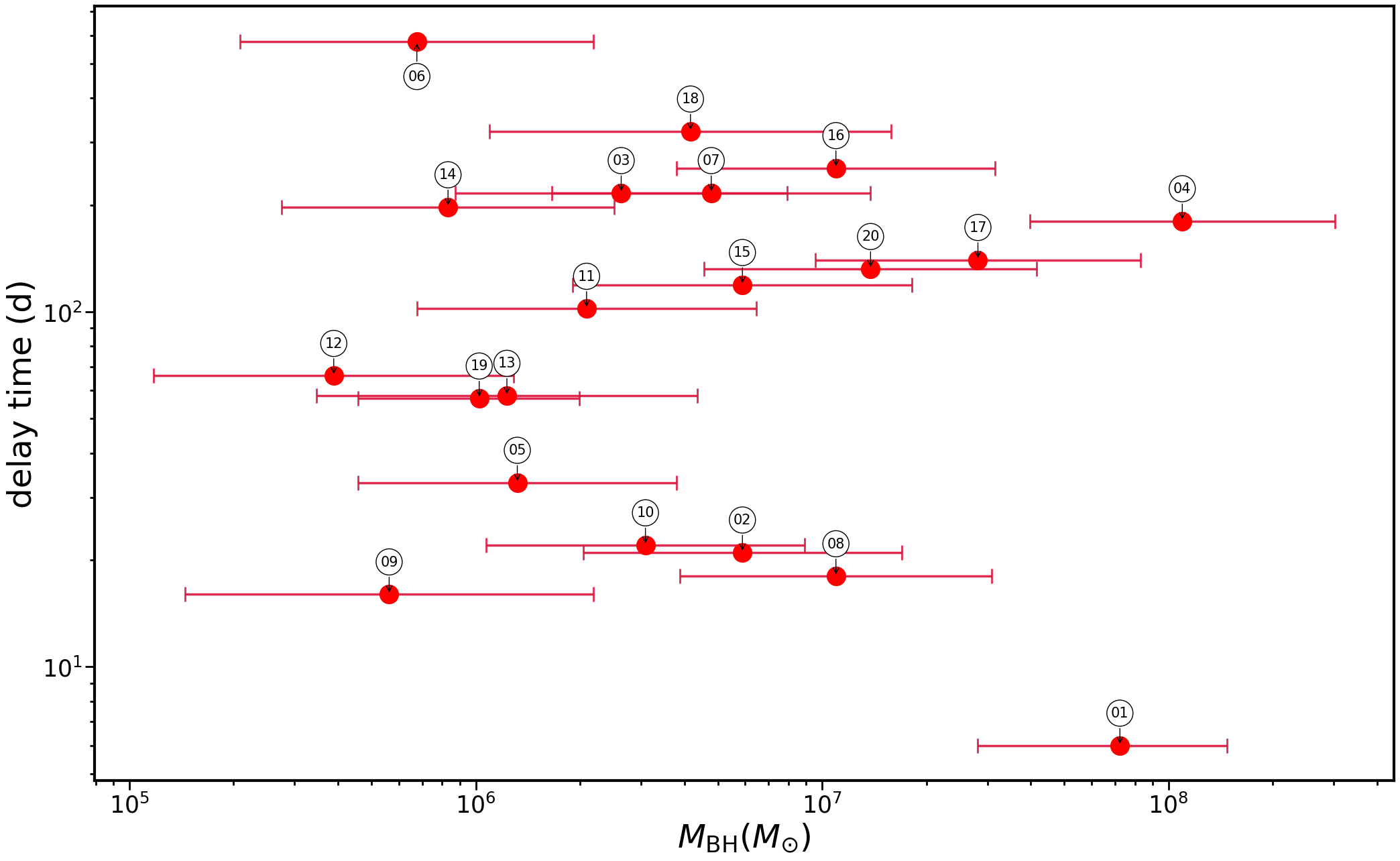}
    \appendixcaption{figure}{Relation between the observed X-ray delay time and $M_{\rm BH}$ for twenty TDEs. Circled numbers correspond to the serial number in the first column of Table. \ref{tab:1} for different TDEs.}
    \label{fig:8}
\end{minipage}\par

%\clearpage

\section{}\label{sec:Appendix C}

\noindent\begin{minipage}{\textwidth}
\centering
\appendixcaption{table}{Information for the selected TDEs.}
\label{tab:1}
\begin{tabular}{clccl}
\hline
No. & Source & Delay time (d) & $\log(M_{\rm BH}/M_{\odot})$ & Reference \\
\hline
1  & ASASSN-14ko & 6   & $7.86^{+0.31}_{-0.41}$ & \citet{Payne2021,Payne2022} \\
2  & ASASSN-14li & 21  & $6.77 \pm 0.46$ & \citet{Guolo2024} \\
3  & ASASSN-15oi & 216 & $6.42 \pm 0.48$ & \citet{Guolo2024} \\
4  & AT2018fyk & 180 & $8.04 \pm 0.44$ & \citet{Guolo2024} \\
5  & AT2018hyz & 33 & $6.12 \pm 0.46$ & \citet{Guolo2024} \\
6  & AT2018zr & 577 & $5.83 \pm 0.51$ & \citet{Guolo2024} \\
7  & AT2019azh & 216 & $6.68 \pm 0.46$ & \citet{Guolo2024} \\
8  & AT2019dsg & 18 & $7.04 \pm 0.45$ & \citet{Guolo2024} \\
9  & AT2019ehz & 16 & $5.75 \pm 0.59$ & \citet{Guolo2024} \\
10 & AT2019qiz & 22 & $6.49 \pm 0.46$ & \citet{Guolo2024} \\
11 & AT2019teq & 102 & $6.32 \pm 0.49$ & \citet{Guolo2024} \\
12 & AT2019vcb & 66 & $5.59 \pm 0.52$ & \citet{Guolo2024} \\
13 & AT2020ddv & 58 & $6.09 \pm 0.55$ & \citet{Guolo2024} \\
14 & AT2020ksf & 197 & $5.92 \pm 0.48$ & \citet{Guolo2024} \\
15 & AT2020ocn & 119 & $6.77 \pm 0.49$ & \citet{Guolo2024} \\
16 & AT2021ehb & 254 & $7.04 \pm 0.46$ & \citet{Guolo2024} \\
17 & AT2021yzv & 140 & $7.45 \pm 0.47$ & \citet{Guolo2024} \\
18 & AT2022fpx & 322 & $6.62 \pm 0.58$ & \citet{Koljonen2024} \\
19 & eRASSt J074426.3+291606 & 57 & $6.01^{+0.29}_{-0.35}$ & \citet{Malyali2023} \\
20 & OGLE16aaa & 132 & $7.14 \pm 0.48$ & \citet{Guolo2024} \\
\hline
\end{tabular}

\medskip
\parbox{\textwidth}{\small
\textit{Note.} Information for the selected TDEs. Serial numbers in column 1
correspond to the circled numbers in Fig.~\ref{fig:8}. The X-ray peak of
AT2018zr is not very obvious.
}
\end{minipage}\par

%\newpage

%\section{}\label{sec:Appendix D}

% \begin{figure}
%     \centering
%     \includegraphics[width=0.95\textwidth]{figures/spectrum/tau_test.png}
%     \caption{Comparison of the local optical-depth contributions calculated with different opacity prescriptions at $t=16$ day. From left to right, the panels show the electron-scattering optical-depth contribution $\Delta\tau_{\rm es}$, the optical-depth contribution calculated using the OPAL Rosseland-mean opacity $\Delta\tau_{\rm OPAL}$, the optical-depth contribution $\Delta\tau_{\rm Hybrid}$ calculated using the hybrid opacity prescription, and the gas density $\rho$, respectively. 
%     The white regions in the second panel indicate cells outside the parameter range covered by the OPAL tables. The red and black curves in the first and third panels represent the photospheres defined by an integrated optical depth of $\tau=1$ using the electron-scattering and hybrid opacity prescriptions, respectively.}
%     \label{fig:9}
% \end{figure}

%%%%%%%%%%%%%%%%%%%%%%%%%%%%%%%%%%%%%%%%%%%%%%%%%%

% Don't change these lines
\bsp	% typesetting comment
\label{lastpage}
\end{document}